%% file: main.tex
\documentclass[letterpaper,onecolumn]{IEEEtran}
\input{preamble}

\title{The Distortion-Rate-Perception Function of Spherical Sources with Limited Common Randomness}
\author{Jiayang Zou, Ali Hussein, Jun Chen\thanks{
Jiayang Zou is with the Department
of Electrical Engineering, Stanford University,
Stanford, CA 94305, USA
(e-mail: jyangzou@stanford.edu).
}\thanks{Ali Hussein and Jun Chen are with the Department  of Electrical and Computer Engineering, McMaster University, Hamilton, ON L8S 4K1, Canada (e-mail: hussea34@mcmaster.ca; chenjun@mcmaster.ca).}}

\begin{document}
\maketitle
\input{sections/00_abstract}
\input{sections/01_Introduction_ali}
\input{sections/02_oneshot}

\input{sections/03_asymptotic}
\input{sections/03_uniform_limit}
\input{sections/04_numerical}

\input{sections/05_conclusion}

\appendices
\crefalias{section}{appendix}
\input{appendices/oneshot_geometry_v2}
\input{appendices/spherical_analysis}
\input{appendices/cap_achievability}

\section*{Acknowledgment}
This work was supported in part by a grant providing access to OpenAI models through the ChatGPT for Academic Researchers program. GPT-6 Astra was used to assist with the one-shot analysis and manuscript editing. The authors take full responsibility for the problem formulation, the overall proof strategy, and the correctness of all results.

\bibliographystyle{IEEEtran}
\bibliography{references}
\end{document}

%% file: preamble.tex
\usepackage{amsmath,amssymb,amsthm,mathtools,bm}
\usepackage{tikz}
\usepackage{aliascnt}
\usepackage{xcolor}
\usepackage{graphicx}
\usepackage{placeins}
\usepackage{booktabs}
\usepackage{enumitem}
\usepackage{microtype}
\usepackage{cite}
\usepackage{hyperref}
\usepackage[nameinlink,noabbrev]{cleveref}
\hypersetup{hidelinks,pdftitle={Distortion--Rate--Perception Tradeoffs for Spherical Sources}}
\allowdisplaybreaks[2]

\newtheorem{theorem}{Theorem}
\newaliascnt{lemma}{theorem}
\newtheorem{lemma}[lemma]{Lemma}
\aliascntresetthe{lemma}
\newaliascnt{proposition}{theorem}
\newtheorem{proposition}[proposition]{Proposition}
\aliascntresetthe{proposition}
\newaliascnt{corollary}{theorem}
\newtheorem{corollary}[corollary]{Corollary}
\aliascntresetthe{corollary}
\theoremstyle{definition}
\newaliascnt{definition}{theorem}

\aliascntresetthe{definition}
\newaliascnt{remark}{theorem}

\aliascntresetthe{remark}
\crefname{theorem}{Theorem}{Theorems}
\crefname{lemma}{Lemma}{Lemmas}
\crefname{proposition}{Proposition}{Propositions}
\crefname{corollary}{Corollary}{Corollaries}
\crefname{definition}{Definition}{Definitions}
\crefname{remark}{Remark}{Remarks}
\crefname{appendix}{Appendix}{Appendices}

\newcommand{\R}{\mathbb R}
\newcommand{\cA}{\mathcal A}
\newcommand{\E}{\mathbb E}
\newcommand{\bS}{\mathbb S}
\newcommand{\dd}{\mathrm d}

\newcommand{\norm}[1]{\left\lVert#1\right\rVert}

\newcommand{\KL}[2]{\mathrm{KL}\!\left(#1\,\middle\|\,#2\right)}
\setlist[enumerate]{leftmargin=*,itemsep=2pt}

%% file: sections/00_abstract.tex
\begin{abstract}
We study the distortion–rate–perception tradeoff for uniformly distributed spherical sources under squared-error distortion and a squared Wasserstein-2 perception constraint, with limited communication and common randomness. For one-shot coding, we derive a geometric converse, characterize the exact tradeoff on the circle, and show that geometric incompatibility can prevent the converse from being attained in higher dimensions. Our achievability construction combines spherical geometry with exact marginal correction, ensuring feasibility even at perfect perception and allowing one encoder to serve all perception budgets. For block coding, we obtain an explicit characterization of the tradeoff in every dimension by exploiting rotational symmetry to construct compatible optimal couplings for estimation and perception. We further establish quantitative connections with Gaussian sources. After suitable normalization, the spherical block-coding distortion lies below its Gaussian counterpart, with an explicit gap bound that vanishes uniformly over all communication, common-randomness, and perception budgets as the dimension grows. Under appropriate scaling of the message and common-randomness alphabets, the one-shot tradeoff converges to the same Gaussian limit, uniformly over the perception budget.

\end{abstract}

\begin{IEEEkeywords}
Rate--distortion--perception theory, common randomness, spherical sources, quantization, optimal transport, maximal coupling.
\end{IEEEkeywords}

%% file: sections/01_Introduction_ali.tex
\section{Introduction}
\label{intro}
Small reconstruction error does not necessarily imply perceptual
fidelity.
Under squared-error distortion, the conditional mean minimizes
estimation error, but it may lie outside the support of the source
distribution.
For a source supported on the unit sphere, for example, a conditional
mean may lie strictly inside the sphere and thus fail to be a possible
source realization.
Classical rate--distortion theory~\cite{shannon1959coding,cover2006elements}
measures fidelity through an expected distortion between the source
and its reconstruction, without directly constraining the reconstruction
distribution.
Blau and Michaeli~\cite{blau2018perception} demonstrated the tension
between distortion and perceptual quality and subsequently introduced
the rate--distortion--perception framework~\cite{blau2019rdp}, which
supplements the distortion constraint with a constraint on the
discrepancy between the source and reconstruction distributions.
At perfect perception, these distributions must coincide, connecting
the framework to distribution-preserving
quantization~\cite{li2011distribution}.
Enforcing such distributional requirements can change both the
structure of optimal codes and the role of randomness in encoding
and decoding.
The role of randomness in perception-constrained compression depends
critically on the formulation of the perception constraint, particularly
whether it controls individual reconstruction marginals or the joint
distribution of the reconstructed block.
Under a symbol-level perception constraint, Theis and
Wagner~\cite{theis2021coding} established a coding theorem for the
information rate--distortion--perception function using variable-length
stochastic codes with unlimited common randomness.
Chen et al.~\cite{chen2022rdp} subsequently showed that, under suitable
regularity assumptions, the same function is achievable by deterministic
codes when both the distortion and perception budgets are strictly
positive.
This conclusion concerns the individual reconstruction marginals and
does not in general extend to sequence-level perception constraints,
which also restrict the dependence among reconstructed symbols.
Hamdi, Wagner, and G\"und\"uz~\cite{hamdi2024private} further investigated
the role of private randomness under symbol-level and sequence-level
near-perfect perception constraints, formulated through vanishing total
variation distance.
For formulations that prescribe the reconstruction law,
Saldi, Linder, and Y\"uksel developed a general theory of randomized
quantization with constrained output distributions~\cite{saldi2015randomized}
and characterized the communication--common-randomness tradeoff for
output-constrained source coding with a prescribed i.i.d.\ reconstruction
law~\cite{saldi2015common}.
Wagner~\cite{wagner2022common} characterized the tradeoff under perfect
sequence-level perception and limited common randomness, including an
explicit evaluation for the quadratic Gaussian case.
Xie et al.~\cite{xie2025output} obtained an explicit distortion--rate
characterization when both the source and the prescribed reconstruction
distributions are Gaussian.
Retaining the i.i.d.\ reconstruction requirement, they also derived
bounds for Gaussian rate--distortion--perception coding under
Kullback--Leibler divergence and squared Wasserstein-2 perception
measures. Under the same i.i.d.\ reconstruction requirement,
Xie et al.~\cite{xie2026scalar} strengthened the lower bound for
squared Wasserstein-2 perception and connected the problem to
entropy-constrained scalar quantization.
They showed that, with finite common randomness, restricting the
reconstruction distribution to be Gaussian can be strictly suboptimal
at low communication rates and under sufficiently weak perception
constraints, even when the source is Gaussian.
We adopt a sequence-level formulation that constrains the discrepancy
between the joint laws of the source and reconstruction blocks,
without imposing an additional i.i.d.\ reconstruction requirement.
Specifically, we consider squared-error distortion and squared
Wasserstein-2 perception, with both costs normalized by the blocklength.
In this setting, the conditional mean provides a characterization of
optimal decoding that applies beyond Gaussian sources.
Freirich, Michaeli, and Meir~\cite{freirich2021wasserstein} and,
independently, Zhang et al.~\cite{zhang2021universal} showed that,
for a fixed representation, the minimum distortion at any perception
budget equals the minimum mean squared estimation error plus a
transport penalty determined by the source distribution and the
distribution of its conditional mean.
For the sequence-level formulation with limited common randomness,
Qu, Chen, Yu, and Xu~\cite{qu2025wasserstein} established a single-letter
characterization of the distortion--rate--perception tradeoff and
evaluated it explicitly for Gaussian sources.
Their formula optimizes two couplings of the source with a common
auxiliary distribution: one, subject to a mutual-information constraint
of $R$ nats, determines the estimation error; the other, subject to a
constraint of $R+C$ nats, determines the transport cost associated with
perception, where $R$ and $C$ are the communication and
common-randomness rates.
This characterization is the starting point for our block-coding
results.
We also study the one-shot setting, in which a single source vector
is compressed using finite message and common-randomness alphabets.
The source vector may itself be high-dimensional; the distinction
from block coding is that independent source vectors are not encoded
jointly.
This setting is particularly relevant when delay, memory, or
implementation constraints require individual data objects, such
as images or feature vectors, to be compressed separately.
Although general one-shot bounds~\cite{theis2021coding} and
informative examples and quantizer constructions have been
developed~\cite{theis2021stochastic,zhou2024staggered,hussein2026constructive},
the optimal one-shot distortion--rate--perception tradeoff remains
less well understood than its block-coding counterpart, especially
with limited common randomness.
A block-coding characterization provides an asymptotic benchmark,
but does not determine the performance achievable with prescribed
finite message and shared-seed alphabets.
Studying both regimes is therefore important for understanding
which features of the asymptotic theory persist with finite coding
resources, what additional limitations arise, and under what
conditions one-shot codes can approach the asymptotic benchmark.

Analyzing these two coding regimes presents distinct obstacles.
In block coding, the two couplings in the formula of~\cite{qu2025wasserstein} must share their auxiliary distribution. Each alone resembles an ordinary rate--distortion problem, but for a non-Gaussian source their optimizers need not be compatible, and the rate--distortion function alone does not reveal whether they are. In one-shot coding, the asymptotic characterization
of~\cite{qu2025wasserstein} does not by itself determine the
finite-code optimum, and an explicit construction must meet the
perception constraint at the prescribed message and seed
cardinalities.
This is delicate because good estimation and good transport can conflict: a representation that estimates the source well need not allow a decoder to match the source distribution at little extra distortion. Random coding does not remove the difficulty, since a random code may achieve good distortion while matching the required distributions only approximately, and at perfect perception even a small distributional error is not allowed.

The uniform source on the unit sphere, already met in our opening example, is a natural setting in which to study both obstacles. Its constant norm and rotational symmetry make the block-coding problem tractable, while the geometry of partitioning a sphere into finitely many cells keeps the one-shot problem nontrivial. The model is also less special than it may seem. Every spherically symmetric source $X$ with $\Pr\{X=0\}=0$ can be written as $X=\|X\|\,S$, with $S$ uniform on $\bS^{n-1}$ and independent of $\|X\|$, so the sphere is exactly the shape component in gain--shape quantization. In high dimension, the sphere also connects to Gaussian sources: low-dimensional projections of the uniform distribution on $\sqrt n\,\bS^{n-1}$ are approximately Gaussian. 
Prior work has exploited spherical geometry in both block coding
and one-shot coding.
Without a perception constraint, Dytso and
Cardone~\cite{dytso2024sphere} computed the rate--distortion
function of the uniform spherical source and compared it with
the Gaussian one.
In the one-shot setting, Bhadane, Wagner, and
Ball\'e~\cite{bhadane2022manifolds} characterized the
entropy--distortion tradeoff for the uniform source on the unit
circle under squared-error distortion, providing a benchmark
for evaluating neural compressors.
With a perception constraint, Theis and
Agustsson~\cite{theis2021stochastic} used a uniform source on
the circle to demonstrate the benefit of common randomness
in one-shot coding.
Zhou and Tian~\cite{zhou2024staggered} analyzed staggered
quantizers at perfect perception, and Hussein
et al.~\cite{hussein2026constructive} developed constructive
guidelines that include interlaced quantizers on the circle,
whose cells rotate with the shared seed.
We study the uniform spherical source in every dimension
$n\ge2$, with both communication and common randomness limited.
The perception constraint applies to the distribution of the
whole reconstruction, measured by a squared Wasserstein-2 cost
normalized per source vector, and the encoder and decoder may
each use private randomness.

In both regimes, our analysis centers on one object: the conditional mean $T$ of the source given the message and the seed. By the result of Freirich et al.~\cite{freirich2021wasserstein} recalled above, $T$ determines both the estimation error and the best decoding cost for a fixed encoder. For the unit sphere, two numbers summarize it: its root-mean-square norm $a$, which fixes the estimation error at $1-a^2$, and a correlation level $b$ such that every coupling of $T$ with a source-distributed vector $X'$ satisfies $\E[X'^{\top}T]\le ab$, which limits how cheaply $T$ can be transported to the source distribution. Every decoder meeting a perception budget $P$ then has distortion at least $\Phi(a,b;P):=1-a^2+\bigl(\sqrt{1+a^2-2ab}-\sqrt P\bigr)_+^2$. Both numbers are limited by quantization~\cite{gray1998quantization,graf2000quantization}. For a code with $M$ messages and $N$ seeds, the encoder splits the sphere into at most $M$ cells for each seed, so $a$ is at most its value for an optimal $M$-point quantizer; across all seeds, $T$ takes at most $MN$ values, so the correlation condition holds with $b$ equal to the corresponding value for an optimal $MN$-point quantizer. More messages therefore raise both bounds, whereas more seeds raise only the bound on $b$: common randomness lowers the cost of perception without improving estimation. In block coding, mutual-information limits at rates $R$ and $R+C$ play the same two roles. The central question is which pairs $(a,b)$ a single code can realize, and in particular whether it can meet both bounds at once.

Our contributions answer this question in both regimes; we list them in the order of the paper. 
\begin{itemize}
\item \emph{A geometric one-shot converse and its exact cases.} Inserting the two quantization bounds into $\Phi$ gives a lower bound on the distortion of every one-shot code with $M$ messages and $N$ seeds. Without common randomness ($N=1$), an optimal $M$-point quantizer attains it in every dimension. On the circle, building on~\cite{theis2021stochastic,zhou2024staggered,hussein2026constructive}, we show that interlaced quantizers attain it for every $(M,N)$ and every perception budget, so they are optimal among all stochastic encoders and decoders. In higher dimensions, the bound is also attained whenever optimal quantizers at the two cardinalities are compatible: the conditional means of an optimal $MN$-point quantizer are scaled copies of those of $N$ optimal $M$-point quantizers, with matching probabilities.

\item \emph{A geometric obstruction created by finite common randomness.} Compatibility can fail. On $\bS^2$ with two messages and two seeds, the lower bound is not attained at perfect perception: attaining it would require optimal estimation for each seed, which forces the conditional means into two antipodal pairs, and such pairs cannot reach the correlation level of an optimal four-point quantizer. We also find the smallest perception budget, $P_*=5/4-1/\sqrt2$, at which the optimal distortion reaches $3/4$, the least that two messages allow even without a perception constraint. Finite common randomness can thus create a geometric limitation that neither quantization problem has on its own.

\item \emph{Exact marginal correction by maximal coupling.} Since compatibility fails in general, we construct, in every dimension, one-shot codes that approximate the geometry of the lower bound and then meet the distribution requirements exactly. 
The construction starts from $MN$ random cap centers on the sphere, arranged in $N$ groups of $M$. Mixtures of uniform distributions on spherical caps around these centers give two families, at cardinalities $M$ and $MN$, with explicit conditional means and correlations, but neither family generally has the source distribution. A maximal-coupling correction that keeps the message--seed label unchanged repairs this. Applied to the first family separately for each seed, it makes the source independent of the seed, as required; applied once to the second family, it gives the decoder a reference vector with exactly the source distribution, which the decoder interpolates with the codepoint according to the perception budget. 
The correction changes a sample with probability at most the total-variation distance between the family's mixture and the source distribution, so the resulting distortion penalty is controlled by these distances, uniformly in the perception budget. The correction thus separates designing a convenient joint distribution from enforcing the required distributions exactly. One codebook and encoder serve every perception budget, and the code attains perfect perception exactly in every finite dimension, before any limit is taken.

\item \emph{The exact block-coding tradeoff.} In block coding, by contrast, the compatibility required by the first obstacle holds: for independent spherical vectors, rotational symmetry lets the two couplings of~\cite{qu2025wasserstein} share their auxiliary distribution. 
The key quantity is $a_n(r)$, the largest root-mean-square norm of a conditional mean attainable with $r$ nats of mutual information; equivalently, $1-a_n(r)^2$ is the ordinary distortion--rate function of the sphere~\cite{dytso2024sphere}. Taking optimal posteriors at rates $R$ and $R+C$ around a common auxiliary direction, we obtain the exact distortion--rate--perception function $D_n(R,C,P)=\Phi\bigl(a_n(R),a_n(R+C);P\bigr)$ for every communication rate $R$, common-randomness rate $C$, and perception budget $P$. The optimal auxiliary distribution depends only on $R$, so the encoder is universal in the sense of~\cite{zhang2021universal}: changing the perception budget requires only a scalar interpolation at the decoder.

\item \emph{Two Gaussian limits.} The one-shot and block-coding results meet in high dimension. 
Let $D_{\mathrm G}$ denote the distortion--rate--perception function of a scalar standard Gaussian source. Combining the exact formula with the ordinary spherical bounds of~\cite[Proposition~1]{dytso2024sphere} gives
\begin{equation}\label{eq:intro-gaussian-gap}
 0\le D_{\mathrm G}(R,C,P)-D_n(nR,nC,P)\le\frac2n,
\end{equation}
uniformly in the communication, common-randomness, and perception budgets; here the rates $nR$ and $nC$ of the $n$-dimensional source correspond to $R$ and $C$ nats per coordinate. The cap construction shows that the one-shot optimum converges to the same Gaussian tradeoff, uniformly over $P\ge0$, whenever $\ln M_n/n\to R$ and $\ln N_n/n\to C$. This limit includes zero communication rate, zero common-randomness rate, and an infinite common-randomness rate. For a sphere of radius $\sqrt n\,\sigma$, the corresponding per-coordinate limit is the Gaussian tradeoff of variance $\sigma^2$.
\end{itemize}

The proofs develop two complementary arguments tailored to the
spherical source.
For block coding, we bound $a_n(r)$ by combining the entropy
variational characterization of the von Mises--Fisher
family~\cite{mardia2000directional,wainwright2008graphical}
with convexity of the minimum relative entropy in the squared
mean norm.
This convexity is the key step that allows the bound to be
averaged over arbitrary posteriors.
For one-shot coding, we construct two spherical-cap mixtures
at cardinalities $M$ and $MN$ to control estimation and transport
jointly.
The mixture-approximation step connects to channel
resolvability~\cite{han1993approximation}, distributed channel
synthesis~\cite{cuff2013synthesis}, and likelihood
encoding~\cite{song2016likelihood}, while spherical random
codebooks also appear in classical lossy coding and its refined
asymptotics~\cite{zhou2019refined}.
To enforce the required marginals exactly, we develop a correction
based on maximal coupling, which turns total-variation error
into a controlled probability of changing a
sample~\cite{thorisson2000coupling}.
This step is related to the shadow construction of Eckstein
and Nutz~\cite[Definition~3.1 and Lemma~3.2]{eckstein2022stability},
which adjusts the marginals of a joint distribution through
optimal-transport kernels applied coordinatewise.
Our correction uses maximal-coupling kernels, keeps the discrete
coding labels fixed, and operates separately for each seed
to preserve independence between the source and the seed.
The resulting construction simultaneously controls estimation
and transport, meets the perception constraint exactly, and
provides a distortion guarantee at every perception budget
using a single codebook and encoder.

The remainder of the paper is organized as follows. 
Section~\ref{sec:oneshot} develops the one-shot lower bound, its exact cases, the obstruction on $\bS^2$, and the cap construction. Section~\ref{sec:asymptotic} derives the exact block-coding tradeoff and both Gaussian limits. Section~\ref{sec:numerical} presents numerical evaluations, and Section~\ref{sec:conclusion} concludes the paper. Appendices~A, B, and~C contain the proofs for quantization, for the spherical conditional-mean bound, and for the cap construction, respectively.


%% file: sections/02_oneshot.tex
\section{The One-Shot Setting}\label{sec:oneshot}

Section \ref{sec:oneshot} develops the one-shot distortion–rate–perception tradeoff under finite message and common-randomness alphabets. We first derive a geometric converse in terms of spherical quantization errors and identify conditions under which it is attained. Equal-arc quantizers yield an exact characterization on the circle, whereas an example on the two-dimensional sphere shows that the converse can be strict. For general dimensions, we construct spherical-cap codes that satisfy the perception constraint exactly and provide an explicit achievability bound, using a common encoder for all perception budgets.


\subsection{Notation}

Let $n\ge2$ be the ambient dimension and let $\norm{\cdot}$ denote the Euclidean norm. We define the unit $(n-1)$-sphere
$\bS^{n-1}:=\{x\in\R^n:\|x\|=1\}$, and let $\mu_n$ be the uniform probability measure on $\bS^{n-1}$. Thus $X\sim\mu_n$ has mean zero, covariance $I_n/n$, and $\E\|X\|^2=1$. For $t\in\R$, write $t_+:=\max\{t,0\}$. 

For probability measures \(\alpha\) and \(\beta\) with finite second moments on the same Euclidean space, let \(\Pi(\alpha,\beta)\) denote the set of their couplings. Their squared Wasserstein distance of order two is~\cite{villani2009transport}
\begin{equation}\label{eq:wasserstein-definition}
 W_2^2(\alpha,\beta)
 :=\inf_{\pi\in\Pi(\alpha,\beta)}
       \int\|x-y\|^2\,\pi(dx,dy).
\end{equation}

We measure coding rates and information quantities in nats. Let 
$\KL{\alpha}{\beta}$ denote the relative entropy of $\alpha$ with respect to $\beta$, with value $+\infty$ when $\alpha \not\ll \beta$. In particular, the mutual information between $X$ and $Y$ is
\begin{equation}\label{eq:information-convention}
 I(X;Y)=\KL{P_{X,Y}}{P_X\otimes P_Y}.
\end{equation}
A block of length $L$ contains $L$ independent copies of the $n$-dimensional source vector. We report distortion and perception per source vector by default and state explicitly when we use per-coordinate quantities.


\subsection{Coding Model and a Geometric Converse}


A one-shot code has blocklength $L=1$. The encoder observes a single $n$-dimensional source vector $X$ and sends one message to the decoder. Let \(K\) be uniform on \(\{1,\ldots,N\}\) as a shared seed and independent of \(X\). Given \((X,K)\), the encoder draws the message \(J\in\{1,\ldots,M\}\) according to \(P_{J\mid X,K}\). Given \((J,K)\), the decoder draws \(Y\in\mathbb R^n\) according to \(P_{Y\mid J,K}\). The terminals may use independent private randomness, giving the joint law
\begin{equation}\label{eq:oneshot-law}
 P_{X,J,K,Y}=\mu_n P_K P_{J\mid X,K}P_{Y\mid J,K}.
\end{equation}

Both terminals know $K$ before any message is sent. For example, when $N=2$, the outcome of one shared fair coin can tell both terminals which of two codebooks to use. Only the message $J$ crosses the noiseless link. The encoder and decoder may also use private draws $U_{\rm e}$ and $U_{\rm d}$, respectively, which are independent of each other and jointly independent of $(X,K)$. For fixed $(x,k)$, the encoder can use $U_{\rm e}$ to sample a message from $P_{J\mid X=x,K=k}$. For fixed $(j,k)$, the decoder can use $U_{\rm d}$ to sample from $P_{Y\mid J=j,K=k}$, so repeated uses with the same message and seed can yield different reconstructions.
In particular, $X - (J,K) - Y$ is a Markov chain. For a perception budget $P\ge 0$, the infimum of the mean squared distortion over all such codes is
\begin{equation}\label{eq:oneshot-definition}
 D^{\mathrm{os}}_{n;M,N}(P)
 :=\inf_{\substack{P_{J\mid X,K},\,P_{Y\mid J,K}\\
           W_2^2(\mu_n,P_Y)\le P}}
       \E\|X-Y\|^2.
\end{equation}
The perception constraint uses the unconditional law $P_Y$, averaged over the source, the shared seed, and both terminals' private randomness. The notation $N=\infty$ permits an arbitrary shared seed independent of $X$.
\begin{center}
\begin{tikzpicture}[>=stealth,thick,font=\small,
   terminal/.style={draw,rounded corners=1pt,minimum width=21mm,minimum height=8mm}]
 \node[terminal] (enc) at (-2,0) {Encoder};
 \node[terminal] (dec) at (2,0) {Decoder};
 \node (source) at (-4,0) {$X$};
 \node (recon) at (4,0) {$Y$};
 \draw[->] (source) -- (enc);
 \draw[->] (enc) -- node[above] {$J$} (dec);
 \draw[->] (dec) -- (recon);
 \node (seed) at (0,1.55) {Shared seed $K$};
 \coordinate (fork) at (0,1.02);
 \draw (seed.south) -- (fork);
 \fill (fork) circle (1.2pt);
 \draw[->] (fork) -| (enc.north);
 \draw[->] (fork) -| (dec.north);
 \node (ue) at (-2,-1.13) {Private draw $U_{\rm e}$};
 \node (ud) at (2,-1.13) {Private draw $U_{\rm d}$};
 \draw[->] (ue.north) -- (enc.south);
 \draw[->] (ud.north) -- (dec.south);
\end{tikzpicture}
\end{center}

For a sphere of radius $s>0$, write $D^{\mathrm{os}}_{n,s;M,N}$ for the corresponding optimum. Encode the source divided by $s$ with a unit-sphere code and multiply its output by $s$. This preserves the alphabet sizes and multiplies both the squared-error distortion and the cost of every transport coupling by $s^2$. Applying the inverse rescaling gives
\begin{equation}\label{eq:oneshot-scaling}
 D^{\mathrm{os}}_{n,s;M,N}(P)
 =s^2D^{\mathrm{os}}_{n;M,N}(P/s^2),
\end{equation}
for both finite and unrestricted shared seeds. We therefore work with the unit sphere.

For $m\ge1$, let
\begin{equation}\label{eq:quantization-error}
 e_{n,m}:=\min_{P_{J\mid X}:\,|\mathcal J|\le m}
       \E\bigl\|X-\E[X\mid J]\bigr\|^2,
\end{equation}
and set
\begin{equation}\label{eq:quantization-correlation}
 \gamma_{n,m}:=\sqrt{1-e_{n,m}}.
\end{equation}
Conditional orthogonality gives the equivalent extremal characterization
\begin{equation}\label{os:maximal-mean-energy}
 \gamma_{n,m}^2
 =\max_{P_{J\mid X}:\,|\mathcal J|\le m}
       \E\|\E[X\mid J]\|^2.
\end{equation}
Thus $\gamma_{n,m}^2$ is the largest conditional-mean energy attainable with at most $m$ encoder labels.
The minimum in~\eqref{eq:quantization-error} equals the ordinary $m$-point quantization error and is attained by a deterministic encoder. Consequently, $\gamma_{n,m}$ is nondecreasing in $m$ and $\gamma_{n,1}=0$. A proof is included in Appendix~\ref{app:oneshot-geometry}.

The same scalar function will describe both the one-shot and asymptotic results:
\begin{equation}\label{eq:phi}
 \Phi(a,b;P)
 :=1-a^2+\left(\sqrt{1+a^2-2ab}-\sqrt P\right)_+^2,
 \qquad 0\le a\le b\le1.
\end{equation}
For fixed $P$, increasing $a$ toward $b$ decreases both $1-a^2$ and $1+a^2-2ab$, while increasing $b$ at fixed $a$ can only decrease the latter tem. Since $z\mapsto (\sqrt{z}-\sqrt{P})_+^2$ is nondecreasing, $\Phi$ is nonincreasing in each argument on $0\le a \le b \le 1$.

We use the following decoder optimization, which follows from the Wasserstein interpolation principle of Freirich, Michaeli, and Meir~\cite{freirich2021wasserstein}; see also~\cite{qu2025wasserstein} for its source-coding formulation.

\begin{lemma}[Optimal decoding of a fixed representation]\label{lem:decoder-interpolation}
For a squared-integrable $X$ and a representation $W$ of $X$, let $T= \E[X\mid W]$. Among reconstructions satisfying the Markov relation $X-W-Y$ and $W_2^2(P_X,P_Y)\le P$, the minimum distortion is
\begin{equation}\label{eq:decoder-optimum}
 \E\|X-T\|^2+
       \left(W_2(P_X,P_T)-\sqrt P\right)_+^2.
\end{equation}
\end{lemma}

\begin{proof}
The Markov property gives $\E[X\mid W,Y] = \E[X\mid W] = T$, so conditional orthogonality yields
\begin{equation}\label{os:decoder-orthogonality}
 \E\|X-Y\|^2
 =\E\|X-T\|^2+\E\|T-Y\|^2.
\end{equation}
Writing $w=W_2(P_X,P_T)$, the second term satisfies
\begin{align}
 \E\|T-Y\|^2
 &\ge W_2^2(P_T,P_Y)\notag\\
 &\ge\left(w-W_2(P_X,P_Y)\right)_+^2\notag\\
 &\ge(w-\sqrt P)_+^2.
 \label{os:decoder-transport-converse}
\end{align}
The middle inequality is the triangle inequality for $W_2$.

For equality, we choose an optimal coupling $\pi$ of $P_T$ and $P_X$, and set $\pi(\dd t, \dd x') = P_T(\dd t) Q(\dd x'| t)$. 
Given $W$, the decoder computes $T=\E[X\mid W]$ and draws $X'$ from $Q(\cdot|T)$. Thus $(T,X') \sim \pi$ and $X'$ is conditionally independent of $X$ given $W$. In particular, $X' \sim P_X$ and $\E\norm{T-X'}^2 = w^2$. If $w>0$, set
\[
 \alpha=\min\{\sqrt P/w,1\},\qquad
 Y=(1-\alpha)X'+\alpha T.
\]
The constructed law satisfies $X-W-Y$. The coupling $(X',Y)$ gives
\[
 W_2^2(P_X,P_Y)
 \le\E\|X'-Y\|^2=\alpha^2w^2\le P,
\]
and the contribution to distortion is
\[
 \E\|T-Y\|^2=(1-\alpha)^2w^2=(w-\sqrt P)_+^2.
\]
Substitution in~\eqref{os:decoder-orthogonality} attains the lower bound. If $w=0$, choose $Y=T$.
\end{proof}

The two terms in~\eqref{eq:decoder-optimum} lead to a converse involving the quantization coefficients at cardinalities $M$ and $MN$.

\begin{proposition}[Geometric one-shot converse]\label{prop:oneshot-converse}
For every $n\ge2$, positive integers $M,N$, and $P\ge0$,
\begin{equation}\label{eq:oneshot-general-bound}
 D^{\mathrm{os}}_{n;M,N}(P)
 \ge\Phi(\gamma_{n,M},\gamma_{n,MN};P).
\end{equation}
With unrestricted common randomness,
\begin{equation}\label{eq:oneshot-unlimited-bound}
 D^{\mathrm{os}}_{n;M,\infty}(P)
 \ge\Phi(\gamma_{n,M},1;P).
\end{equation}
\end{proposition}

\begin{proof}
For a feasible code, set $T=\E[X\mid J,K]$ and $q^2=\E\|T\|^2$. Since $K$ is independent of $X$, the source law conditional on each seed is $\mu_n$. Applying~\eqref{os:maximal-mean-energy} separately for each seed gives
\begin{equation}\label{os:encoding-energy}
 q\le\gamma_{n,M},\qquad
 \E\|X-T\|^2=1-q^2.
\end{equation}
Let $(X',T')$ be any transport coupling of $\mu_n$ and $P_T$. The support of $P_T$ contains at most $MN$ points. Applying~\eqref{os:maximal-mean-energy} to this coupling and then Cauchy--Schwarz gives
\begin{align}
 \E[(X')^\top T']
 &=\E\bigl[\E[X'\mid T']^\top T'\bigr]\notag\\
 &\le\gamma_{n,MN}q.
 \label{os:transport-correlation}
\end{align}
Consequently,
\begin{equation}\label{os:transport-distance-bound}
 W_2^2(\mu_n,P_T)
 \ge1+q^2-2q\gamma_{n,MN}.
\end{equation}
Lemma~\ref{lem:decoder-interpolation} bounds the distortion below by $\Phi(q,\gamma_{n,MN};P)$. Since $0\le q\le\gamma_{n,M}\le\gamma_{n,MN}$, the monotonicity following~\eqref{eq:phi} gives~\eqref{eq:oneshot-general-bound}.

For an arbitrary independent shared seed, the conditional source law $\text{Law}(X\mid K)$ is $\mu_n$, so \eqref{os:encoding-energy} still holds. The reverse triangle inequality in $L^2$ gives
\[
 W_2(\mu_n,P_T)\ge \sqrt{\E\norm{X}^2} -\sqrt{\E\norm{T}^2} =1-q.
\]
Applying Lemma~\ref{lem:decoder-interpolation} and the same monotonicity yields $\Phi(q,1;P)\ge\Phi(\gamma_{n,M},1;P)$.
\end{proof}

When $N=1$, a single optimal quantizer attains both geometric minima. The following identity is the finite-cardinality specialization of the no-common-randomness relation in~\cite{qu2025wasserstein}.

\begin{corollary}[No common randomness]\label{cor:oneshot-nocr}
For every $n\ge2$, $M\ge1$, and $P\ge0$,
\begin{equation}\label{eq:oneshot-nocr}
 D^{\mathrm{os}}_{n;M,1}(P)
 =e_{n,M}+\left(\sqrt{e_{n,M}}-\sqrt P\right)_+^2.
\end{equation}
An optimal $M$-point quantizer, followed by the decoder in Lemma~\ref{lem:decoder-interpolation}, attains this expression for every $P$.
\end{corollary}

\begin{proof}
Proposition~\ref{prop:oneshot-converse} gives the lower bound with both correlation parameters equal to $\gamma_{n,M}$. For achievability, take an optimal quantizer with conditional mean $T=\E[X\mid J]$. Its source coupling gives $W_2^2(\mu_n,P_T)\le\E\|X-T\|^2=e_{n,M}$. The reverse inequality follows from~\eqref{os:transport-distance-bound} with $q=\gamma_{n,M}$ and $N=1$. Thus $W_2^2(\mu_n,P_T)=e_{n,M}$, and Lemma~\ref{lem:decoder-interpolation} gives the claimed distortion.
\end{proof}

\subsection{Optimal Coding on the Circle}


On the circle, the quantization coefficients $\gamma_{2,M}, \gamma_{2, MN}$ in Proposition~\ref{prop:oneshot-converse} admit explicit expressions. Let $u(\varphi) = (\cos \varphi, \sin \varphi)$. For an integer $m\ge 1$, denote the arc of angular width $2\pi / m$ centered at $u(\varphi)$ by
$$\mathcal{A}_m (\varphi) = \{u(\varphi+v): -\pi/m \le v < \pi/m\}.$$
For $X \sim \mu_2$, rotational symmetry gives 
\begin{equation}\label{eq:circle-coefficient}
    \begin{aligned}
        \E[X\mid X\in \mathcal{A}_m(\varphi)]
        &= \frac{m}{2\pi} \int_{-\pi/m}^{\pi/m} u(\varphi + v) \dd v\\
        & = c_m u(\varphi), 
    \end{aligned}
\end{equation}
where $c_m := \frac{\sin(\pi/m)}{(\pi/m)}$. In particular, $c_1 =0$. 

Consider an equal-arc partition with arc centers \(u(\varphi_0),\ldots,u(\varphi_{m-1})\), and let \(J\) denote the index of the arc containing \(X\). For ordinary squared-error quantization, the decoder reconstructs \(X\) by its conditional mean given \(J\):
\[
T:=\mathbb E[X\mid J]=c_m u(\varphi_J).
\]
Each reconstruction point therefore lies at distance \(c_m\) from the origin. By the orthogonality property of conditional expectation, the resulting mean squared error is
\[
\mathbb E\|X-T\|^2
=\mathbb E\|X\|^2-\mathbb E\|T\|^2
=1-c_m^2.
\]
Appendix~\ref{app:oneshot-geometry} establishes the optimality of this quantizer over all stochastic encoders with at most \(m\) messages, yielding \(\gamma_{2,m}=c_m\). Hussein et al.~\cite[Eq.~(26)]{hussein2026constructive} computed the distortion attained by interlaced circle quantizers for finite $M,N$. The following theorem establishes that these iterlaced quantizers attain the minimum distoretion among all one-shot codes with the same message and seed cardinalities at every perception budget.

\begin{theorem}[Exact one-shot tradeoff on the circle]\label{thm:oneshot-circle}
For all positive integers $M,N$ and all $P\ge0$,
\begin{equation}\label{eq:circle-exact}
 D^{\mathrm{os}}_{2;M,N}(P)=\Phi(c_M,c_{MN};P).
\end{equation}
With unrestricted common randomness,
\begin{equation}\label{eq:circle-unlimited}
 D^{\mathrm{os}}_{2;M,\infty}(P)
 =1-c_M^2+\left(1-c_M-\sqrt P\right)_+^2.
\end{equation}
\end{theorem}

\begin{proof}
The lower bound follows from Proposition~\ref{prop:oneshot-converse} and the circle quantization identity $\gamma_{2,m}=c_m$. For achievability, we use the interlaced-quantizer construction of~\cite[Section~II-C]{hussein2026constructive} and identify the transport coupling that attains the bound.

Index the labels by $j=0,\ldots,M-1$ and $k=0,\ldots,N-1$, 
and define the center angles and directions by
\begin{equation}\label{eq:circle-directions}
 \varphi_{j,k}=\frac{2\pi(jN+k)}{MN}
 ,\qquad
 u_{j,k}= u(\varphi_{j,k})=(\cos\varphi_{j,k},\sin\varphi_{j,k}).
\end{equation}
Conditional on seed $K = k$, use the partition $\{\mathcal{A}_M (\varphi_{j,k})\}_{j = 0}^{M-1}$ and transmit the index of the cell containing $X$. Each cell has probability $1/M$, and its conditional mean is $c_M u_{j,k}$. Hence 
\[
 \Pr(J=j,K=k)=\frac1{MN},\qquad
 T=\E[X\mid J,K]=c_Mu_{J,K},\qquad
 \E\|X-T\|^2=1-c_M^2.
\]

The $MN$ directions in \eqref{eq:circle-directions} are equally spaced since $jN + k$ ranges over $\{0,\cdots, MN - 1\}$. Thus the arcs $\mathcal{A}_{MN}(\varphi_{j,k})$, indexed by all joint labels, also form a partition of the circle. Define the reference kernel by
\[
  P_{X'\mid J=j, K=k} = \mu_2(\cdot\mid  \cA_{MN}(\varphi_{j,k})),
\]
and sample $X'$ independently of $X$ conditional on $(J,K)$. The uniform label probabilities agree with the masses of these finer arcs, so averaging the kernel over $(J,K)$ yields
\[
  X' \sim \mu_2, \qquad \E[X' \mid J, K] = c_{MN} u_{J,K}.
\]
For each joint label, the encoder cell and the reference arc have the same center direction. The reference kernel uses only this label and private randomness, and its unconditional marginal is the source law. Fig.~\ref{fig:circle-seed-geometry} shows the two encoder partitions and the reference partition for $M=N=2$.

\begin{figure}[t]
 \centering
 \includegraphics[width=\linewidth]{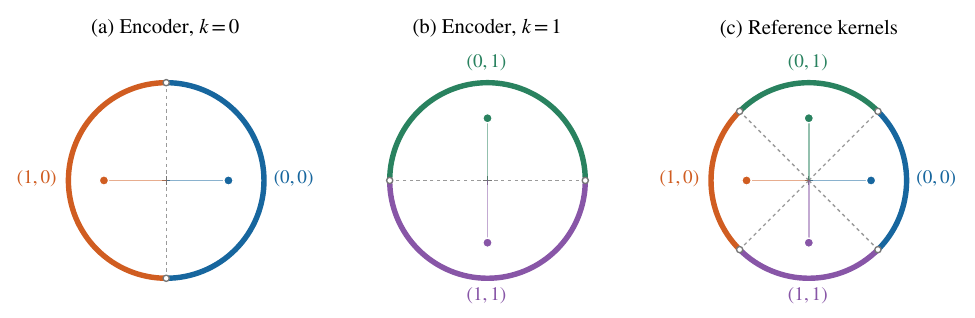}
 \caption{Optimal one-shot coding on the circle with $M=N=2$. (a), (b) Encoder cells conditional on the two seed values. (c) Supports of the reference kernels indexed by $(j,k)$. Matching colors indicate the same joint label, and filled dots denote $T=c_2u_{j,k}$. Conditional on a label, $X$ is uniform on its encoder cell and $X'$ is drawn independently from its reference arc. Averaging the four reference kernels with weights $1/4$ gives $\mu_2$.}
 \label{fig:circle-seed-geometry}
\end{figure}

The source and reference conditional means are aligned, so
\[
 \E[(X')^\top T]
 =\E\bigl[\E[X'\mid J,K]^\top T\bigr]
 =c_Mc_{MN},
\]
and
\begin{equation}\label{eq:circle-reference-cost}
 w^2:=\E\|X'-T\|^2=1+c_M^2-2c_Mc_{MN}.
\end{equation}
Since~\eqref{os:transport-distance-bound} gives the same lower bound, $(X',T)$ therefore constructs an optimal transport coupling between $\mu_2$ and $P_T$. The decoder in Lemma~\ref{lem:decoder-interpolation} therefore takes the form
\begin{equation}\label{eq:circle-interpolation}
 Y=(1-\alpha)X'+\alpha T,
 \qquad \alpha=\min\{\sqrt P/w,1\}.
\end{equation}
Since $c_{MN} \le 1$ and $c_M < 1$ for finite $M$, we have $w^2\ge (1-c_M)^2>0$. The conditional independence used to generate $X'$ ensures $X-(J,K)-Y$, and the coupling $(X',Y)$ gives $W_2^2(\mu_2,P_Y)\le\alpha^2w^2\le P$. By conditional orthogonality,
\[
 \begin{aligned}
 \E\|X-Y\|^2
 &=1-c_M^2+(1-\alpha)^2w^2\\
 &=\Phi(c_M,c_{MN};P).
 \end{aligned}
\]

For unrestricted common randomness, let \(K\) be uniform on \([0,2\pi)\) and independent of \(X\). Given \(K=k\), the encoder sends \(J=j\) when
\[
X\in\mathcal A_M\!\left(k+\frac{2\pi j}{M}\right),
\qquad j=0,\ldots,M-1.
\]
These arcs partition the circle, and each has probability \(1/M\). Thus \(\Pr(J=j\mid K=k)=1/M\), so \(J\) and \(K\) are independent. Define the center direction of the selected arc by
\[
V:=u\!\left(K+\frac{2\pi J}{M}\right).
\]
Conditional on each value of \(J\), the uniform shared angle makes \(V\) uniform on the unit circle. Hence \(V\sim\mu_2\), and the conditional mean associated with the received message and shared angle is
\[
T=\mathbb E[X\mid J,K]=c_MV.
\]

For any \(r\in[0,1]\), the coupling \((V,rV)\) between \(\mu_2\) and \(P_{rV}\) has squared transport cost \((1-r)^2\). Conversely, every coupling \((Z_1,Z_2)\) of these marginals satisfies
\[
\|Z_1-Z_2\|
\ge\bigl|\|Z_1\|-\|Z_2\|\bigr|
=1-r
\]
almost surely. Consequently,
\[
W_2^2(\mu_2,P_{rV})=(1-r)^2.
\]
In particular, \(W_2(\mu_2,P_T)=1-c_M\).

Set
\[
r_P:=\max\{c_M,1-\sqrt P\},
\qquad
Y=r_PV.
\]
This reconstruction is a function of \((J,K)\), and its perception cost satisfies
\[
W_2^2(\mu_2,P_Y)=(1-r_P)^2\le P.
\]
Moreover, the conditional-mean identity gives
\(\mathbb E[X^\top V]=\mathbb E[T^\top V]=c_M\). Therefore,
\[
\begin{aligned}
\mathbb E\|X-Y\|^2
&=1+r_P^2-2r_Pc_M\\
&=1-c_M^2+(r_P-c_M)^2\\
&=1-c_M^2+\left(1-c_M-\sqrt P\right)_+^2.
\end{aligned}
\]
This achieves \(\Phi(c_M,1;P)\), which matches the converse for unrestricted common randomness through \(\gamma_{2,M}=c_M\).

\end{proof}


\subsection{Coding on Higher-Dimensional Spheres}

The circle construction attains both the conditional-mean bound~\eqref{os:encoding-energy} and the transport correlation bound~\eqref{os:transport-correlation}. In higher dimensions, simultaneous equality depends on the geometry of the conditional means, and the lower bound~\eqref{eq:oneshot-general-bound} need not be tight. We first give sufficient conditions for equality. With $N$ seed values, each fixed-seed encoder has at most $M$ message labels, whereas the reference coupling is indexed by all $MN$ message--seed pairs. Optimal quantizers with these respective cardinalities yield an equality construction when their cell probabilities agree with the joint label probabilities and their conditional means satisfy a common proportionality relation.

\begin{proposition}[Compatible optimal quantizers]\label{prop:compatible-quantizers}
Let $a=\gamma_{n,M}>0$ and $b=\gamma_{n,MN}$. Suppose that, for each $k=1,\ldots,N$, an optimal $M$-cell quantizer has cell probabilities $p_{j\mid k}$ and conditional means $t_{j,k}$, that is, $\sum_j p_{j\mid k}\norm{t_{j,k}}^2 = a^2$. Suppose an optimal quantizer with at most $MN$ cells has corresponding cell probabilities $p_{j\mid k}/N$ and conditional means
\begin{equation}\label{eq:compatible-centroids}
 z_{j,k}=(b/a)t_{j,k}
\end{equation}
for all positive-probability labels. Then
\begin{equation}\label{eq:compatible-exact}
 D^{\mathrm{os}}_{n;M,N}(P)=\Phi(a,b;P),\qquad P\ge0.
\end{equation}
\end{proposition}

\begin{proof}
Use seed $k$ to select the corresponding optimal $M$-cell quantizer and denote the resulting conditional mean by $T=t_{J,K}$. Since every seed selects an optimal quantizer, $\E\|T\|^2=a^2$ and the estimation error is $1-a^2$. Let $B_{j,k}$ be the cells of the optimal quantizer with at most $MN$ cells. Given $(J,K)=(j,k)$, sample $X'$ from $\mu_n(\cdot\mid B_{j,k})$, independently of $X$ conditional on the label. The hypothesis gives
\[
 \Pr(J=j,K=k)=\frac{p_{j\mid k}}{N}=\mu_n(B_{j,k}),
\]
so the mixture of these conditional laws is $\mu_n$. Thus the construction preserves the law of $T$ and gives $X'\sim\mu_n$. By~\eqref{eq:compatible-centroids},
\begin{equation}\label{os:compatible-correlation}
 \E[(X')^\top T]
 =\sum_{j,k}\frac{p_{j\mid k}}{N}\,z_{j,k}^\top t_{j,k}
 =\frac ba\E\|T\|^2=ab.
\end{equation} 
Thus this coupling has cost $1+a^2-2ab$ and attains~\eqref{os:transport-distance-bound}. Since the estimation error is $1-a^2$, Lemma~\ref{lem:decoder-interpolation} yields a decoder with distortion $\Phi(a,b;P)$ for every $P\ge0$, and Proposition~\ref{prop:oneshot-converse} supplies the matching lower bound.

\end{proof}


For unrestricted common randomness, consider an optimal quantizer
whose cell conditional means $t_j$ satisfy $\|t_j\|=a$ for every
cell of positive probability. Applying a shared random orthogonal
transformation to the entire quantizer makes the conditional mean
given the message and seed uniformly distributed on the sphere
of radius $a$. The following proposition uses this construction
to attain the bound in~\eqref{eq:oneshot-unlimited-bound}.

\begin{proposition}[Constant-radius quantizers]\label{prop:constant-radius}
Suppose an optimal $M$-point quantizer has all positive-probability conditional means at the common radius $a=\gamma_{n,M}>0$. Then
\begin{equation}\label{eq:constant-radius-exact}
 D^{\mathrm{os}}_{n;M,\infty}(P)
 =1-a^2+\left(1-a-\sqrt P\right)_+^2,
 \qquad P\ge0.
\end{equation}
\end{proposition}

\begin{proof}
Let $A_j$ denote the cells of the optimal quantizer, and write
\[
 p_j=\mu_n(A_j),\qquad
 t_j=\E[X\mid X\in A_j]
\]
for each cell of positive probability. By hypothesis,
$\|t_j\|=a$ for every such cell.

We first construct the shared random orthogonal transformation.
Let $G_1,\ldots,G_n$ be independent $\mathcal N(0,I_n)$ vectors,
independent of $X$, and form an orthogonal matrix $Q$ by applying
Gram--Schmidt orthonormalization to these vectors; see
\cite{mezzadri2006generate}. The construction is well defined almost
surely because the Gaussian vectors are linearly independent.
For any fixed orthogonal matrix $O$, applying the same procedure
to $OG_1,\ldots,OG_n$ produces $OQ$. Since
$(OG_1,\ldots,OG_n)$ has the same distribution as
$(G_1,\ldots,G_n)$, we have $OQ\stackrel{\mathrm d}=Q$.
Consequently, for every fixed $u\in \bS^{n-1}$, the vector $Qu$
has an orthogonally invariant distribution on $\bS^{n-1}$ and hence
has law $\mu_n$. Both terminals use $Q$ as their shared seed.

Given $(X,Q)$, the encoder sends $J=j$ when $Q^\top X\in A_j$.
Equivalently, the encoder uses the transformed partition
$\{QA_j\}_j$. Conditional on $Q$, the vector $Q^\top X$ has law
$\mu_n$, so
\[
 \Pr(J=j\mid Q)=p_j,\qquad
 \E[X\mid J=j,Q]=Qt_j.
\]
The first identity shows that $J$ and $Q$ are independent,
and the second gives
\[
 T:=\E[X\mid J,Q]=Qt_J.
\]
For any Borel set $B\subseteq \bS^{n-1}$, independence yields
\[
 \Pr(T/a\in B)
 =\sum_{j:p_j>0}p_j\Pr(Qt_j/a\in B)
 =\sum_{j:p_j>0}p_j \mu_n(B) = \mu_n(B),
\]
where the last equality uses $\|t_j/a\|=1$ and the defining
property of $Q$. Thus $T/a\sim\mu_n$, and $T$ is uniformly
distributed on the sphere of radius $a$. In particular,
\[
 \E\|X-T\|^2
 =\E\|X\|^2-\E\|T\|^2
 =1-a^2.
\]

We next determine the transport distance from $\mu_n$ to $P_T$.
Every coupling of these distributions pairs a vector of norm
one with a vector of norm $a$. The reverse triangle inequality
therefore gives
\[
 W_2^2(\mu_n,P_T)\ge(1-a)^2.
\]
On the other hand, the reference vector $X':=T/a$ has law
$\mu_n$ and satisfies
\[
 \E\|X'-T\|^2=(1-a)^2.
\]
Hence
\[
 W_2(\mu_n,P_T)=1-a.
\]

For a perception budget $P\ge0$, choose the reconstruction radius
\[
 r_P:=\max\{a,1-\sqrt P\}
\]
and let the decoder output
\[
 Y=r_PX'=\frac{r_P}{a}\,T.
\]
This reconstruction depends only on $(J,Q)$. Since
$a\le r_P\le1$, the coupling $(X',Y)$ gives
\[
 W_2^2(\mu_n,P_Y)
 \le\E\|X'-Y\|^2
 =(1-r_P)^2
 \le P.
\]
By conditional-mean orthogonality,
\[
 \begin{aligned}
 \E\|X-Y\|^2
 &=\E\|X-T\|^2+\E\|T-Y\|^2\\
 &=1-a^2+(r_P-a)^2\\
 &=1-a^2+\left(1-a-\sqrt P\right)_+^2.
 \end{aligned}
\]
This attains the lower bound
in~\eqref{eq:oneshot-unlimited-bound}, since
$a=\gamma_{n,M}$.
\end{proof}

The binary quantizer on $\bS^2$ gives an explicit application. For any unit vector $u$, the projection $u^\top X$ of $X\sim\mu_3$ is uniform on $[-1,1]$. Rotational symmetry about $u$ therefore gives
\[
 \E[X\mid u^\top X\ge0]
 =\left(\int_0^1 z\,\dd z\right)u=\frac u2,
 \qquad
 \E[X\mid u^\top X<0]=-\frac u2.
\]
The two hemispheres have probability $1/2$, so their conditional-mean energy is $1/4$ and their estimation error is $3/4$. Lemma~\ref{lem:binary-sphere} in Appendix~\ref{app:binary-sphere} proves optimality over all stochastic binary encoders and characterizes equality. In particular, $\gamma_{3,2}=1/2$ and $e_{3,2}=3/4$. Substituting this value of $e_{3,2}$ into Corollary~\ref{cor:oneshot-nocr} yields
\begin{equation}
 D^{\mathrm{os}}_{3;2,1}(P)
 =\frac34+\left(\frac{\sqrt3}{2}-\sqrt P\right)_+^2.
 \label{eq:sphere-binary-nocr}
\end{equation}
Both conditional means have norm $1/2$, so Proposition~\ref{prop:constant-radius} applies with $a=1/2$ and gives
\begin{equation}
 D^{\mathrm{os}}_{3;2,\infty}(P)
 =\frac34+\left(\frac12-\sqrt P\right)_+^2.
 \label{eq:sphere-binary-unlimited}
\end{equation}

However, for a binary message and a binary shared seed ($M=N=2$), the inequality in~\eqref{eq:oneshot-general-bound} is strict at perfect perception. Maximizing the conditional-mean energy forces each fixed-seed encoder to use a hemisphere partition. The resulting conditional-mean law is supported on two antipodal pairs, which restricts its transport correlation with $\mu_3$. The following proposition quantifies this restriction and determines the exact perception threshold for attaining the minimum estimation error $3/4$.

\begin{proposition}[Two messages and two seeds on $\bS^2$]\label{prop:strictness}
Let $b=\gamma_{3,4}$ and
\begin{equation}\label{eq:strict-threshold}
 P_*:=\frac54-\frac1{\sqrt2}.
\end{equation}
Then
\begin{equation}\label{eq:strictness-gap}
 D^{\mathrm{os}}_{3;2,2}(0)>2-b
 =\Phi(1/2,b;0).
\end{equation}
For every $P\ge0$,
\begin{equation}\label{eq:strict-threshold-iff}
 D^{\mathrm{os}}_{3;2,2}(P)=\frac34
 \quad\Longleftrightarrow\quad P\ge P_*.
\end{equation}
Furthermore,
\begin{equation}\label{eq:orthogonal-upper}
 D^{\mathrm{os}}_{3;2,2}(P)
 \le\frac34+\left(\sqrt{P_*}-\sqrt P\right)_+^2.
\end{equation}
The right-hand side of~\eqref{eq:orthogonal-upper} is the distortion of two orthogonal hemisphere encoders followed by an optimal decoder.
\end{proposition}

The proof in Appendix~\ref{os:strictness-proof} uses Lemma~\ref{lem:binary-sphere} to identify the two antipodal pairs and then bounds their transport correlation. At distortion $3/4$, conditional orthogonality forces the decoder output to equal the conditional mean. Minimizing its transport cost over the two hemisphere axes gives $P_*$, attained by orthogonal axes. A tetrahedral four-cell quantizer provides the strict comparison $b>1/\sqrt2$ used to establish~\eqref{eq:strictness-gap}.

The gap persists over an  interval of positive perception budgets. The converse value $\Phi(1/2,b;P)$ first reaches $3/4$ at $P\ge5/4-b$. By~\eqref{eq:strict-threshold-iff}, the optimum first reaches $3/4$ at $P=P_*$. Since $b>1/\sqrt2$,
\[
 D^{\mathrm{os}}_{3;2,2}(P)
 >\Phi(1/2,b;P)=\frac34,
 \qquad \frac54-b\le P<P_*.
\]
Thus the geometric converse need not be tight for finite-cardinality coding on higher-dimensional spheres. The orthogonal-hemisphere construction supplies the upper bound~\eqref{eq:orthogonal-upper} for all $P$ and attains the optimal value $3/4$ for $P\ge P_*$.

For general dimensions and finite alphabet sizes, we complement the converse with an achievable upper bound based on spherical caps. The construction prescribes two families of conditional distributions around common cap centers, one for the source and one for the reference vector. Their cap widths control the corresponding conditional means, while marginal corrections ensure that the source law is exactly $\mu_n$ for every seed and that the reference vector has unconditional law $\mu_n$. Explicit error terms bound the distortion cost of these corrections.

For $U\sim\mu_n$ and $0\le t<1$, define the cap probability and conditional mean
\begin{equation}\label{eq:cap-parameters}
 v_n(t):=\Pr\{U_1\ge t\},\qquad
 m_n(t):=\E[U_1\mid U_1\ge t].
\end{equation}
Here $U_1=e_1^\top U$ is the first coordinate of $U$.
The uniform distribution on a cap with center $u\in \bS^{n-1}$ has the kernel
\begin{equation}\label{eq:cap-kernel}
 Q_{n,t}(\dd x\mid u)
 =\frac{\mathbf 1_{\{u^\top x\ge t\}}}{v_n(t)}\,\mu_n(\dd x),
 \qquad
 \E_{Q_{n,t}(\cdot\mid u)}X=m_n(t)u.
\end{equation}
The function $m_n$ is nondecreasing. A pair of thresholds $t_1\le t_2$ will specify the cap distributions used to construct the encoder and the reference kernel.

\begin{theorem}[Spherical-cap achievability]\label{prop:cap-achievability}
For an integer $n\ge 2$, positive integers $M,N$, and thresholds $0 \le t_1 \le t_2 <1$, let $h = m_n(t_1)$ and $ \ell = m_n(t_2)$. Then for every perception budget $P\ge 0$,
\begin{equation}\label{eq:cap-finite-bound}
 D^{\mathrm{os}}_{n;M,N}(P)
 \le \Phi(h,\ell;P)
 +2\sqrt{\frac{v_n(t_1)^{-1}-1}{M}}
 +2h\sqrt{\frac{v_n(t_2)^{-1}-1}{MN}}.
\end{equation}
One codebook, encoder, and reference kernel can be selected so that this bound holds simultaneously for all $P\ge0$. The final decoder interpolates between the reference vector and the codepoint using a coefficient determined by $P$.
\end{theorem}

The proof in Appendix~\ref{app:cap-achievability} uses $MN$ cap centers in $N$ groups of $M$. For each seed, correcting the mixture of source caps in its group gives conditional law $\mu_n$ and hence makes the source independent of the seed. The second family is averaged over all $MN$ labels and corrected to give a reference vector with law $\mu_n$. Maximal coupling preserves the labels and bounds the probability of changing a sample by the corresponding total variation discrepancy.

To bound the distortion, we evaluate the distortion using the uncorrected source and then use the probabilities of replacing a source sample and a reference sample to bound the distortion penalty from the two marginal corrections. These estimates allow us to fix the cap centers, the encoder, and the conditional law of the reference vector \(X'\) given the message \(J\) and the shared seed \(K\) once for all perception budgets. Given \(J=j\) and \(K=k\), the decoder draws \(X'\) from this conditional law and interpolates between \(X'\) and the scaled cap center for \((j,k)\). Only the interpolation weight depends on \(P\). For every \(P\geq 0\), the resulting reconstruction meets the perception constraint and its mean squared distortion is at most the right-hand side of (38). At \(P=0\), the decoder returns \(X'\), whose unconditional law is exactly $\mu_n$ by the reference correction.

For fixed dimension and thresholds, the two error terms vanish as $M$ and $MN$ grow, respectively. In the high-dimensional limit, cap probabilities also decay. Appendix~\ref{app:cap-achievability} determines their exponents; the strict gaps between coding rates and these exponents make the correction errors vanish in Section~\ref{sec:oneshot-high-dimensional}. The construction thus connects finite-cardinality feasibility to the Gaussian limiting tradeoff without requiring exact compatibility at each dimension.

%% file: sections/03_asymptotic.tex
\section{Asymptotic Coding and Gaussian Limits}\label{sec:asymptotic}


Building on the conditional-mean formulation in Section~\ref{sec:oneshot}, we characterize the distortion-rate-perception function for block coding with fixed ambient dimension $n$ as the blocklength $L$ tends to infinity. We replace the alphabet-size constraint in the definition of $\gamma_{n,m}$ by a mutual-information constraint and bound the resulting conditional-mean energy. Spherical symmetry allows the resulting estimation and transport bounds to be attained simultaneously, yielding an exact distortion--rate--perception formula. We then compare this formula with the Gaussian tradeoff as $n\to\infty$. Combining the Gaussian comparison with the spherical-cap construction, we establish convergence of the one-shot tradeoff to the same Gaussian limit uniformly over the perception budget, when the logarithms of the message and seed alphabet sizes, divided by $n$, converge to their respective rates.
\subsection{Operational Formulation}

For fixed $n \ge 2$, let $X^L = (X_1, \cdots, X_L)\sim \mu_n^{\otimes L}$ be a block of $L$ independent source vectors. The encoder observes $X^L$ and a shared seed $K$, uniform on a finite set $\mathcal{K}$ and independent of $X^L$, and sends a message $J \in \mathcal{J}$. Given $(J,K)$, the decoder produces $Y^L \in (\R^n)^L$. With independent private randomness at the two terminals, the joint law factors as
\begin{equation}\label{eq:block-code-law}
 P_{X^L,J,K,Y^L}
 =\mu_n^{\otimes L}P_K P_{J\mid X^L,K}P_{Y^L\mid J,K}.
\end{equation}
For finite $R,C\ge0$ and $P\ge0$, define $D_n(R,C,P)$ as the infimum of
$L^{-1}\E\|X^L-Y^L\|^2$ over all positive integers $L$ and all codes satisfying
\begin{equation}\label{eq:operational-budgets}
 \frac{\ln|\mathcal J|}{L}\le R,\qquad
 \frac{\ln|\mathcal K|}{L}\le C,\qquad
 \frac{W_2^2(\mu_n^{\otimes L},P_{Y^L})}{L}\le P.
\end{equation}
Here $\|X^L-Y^L\|^2=\sum_{i=1}^L\|X_i-Y_i\|^2$.
Thus $R$ and $C$ are measured in nats per $n$-dimensional source vector, and $P$ is a squared-Wasserstein budget per vector.


Let $d_{n,L} = d_{n,L}(R,C,P)$ denote the infimum of the per-vector distortion $L^{-1} \E\norm{X^L-Y^L}^2$ over length-$L$ codes satisfying \eqref{eq:operational-budgets}.
At any blocklength, a code with singleton alphabets, where $J,K$ are constant, achieves perfect perception by drawing $Y^L \sim \mu_n^{\otimes L}$ independently of $X^L$ at the decoder. Since each source vector is centered and has unit norm, the distortion is $2$ per vector:
\[
 \E\|X^L-Y^L\|^2
 =\E\|X^L\|^2+\E\|Y^L\|^2=2L.
\]
Consequently, the admissible class is nonempty and
$0\le d_{n,L}\le2$ for every $L\ge1$.

To concatenate two admissible codes of lengths $L_1$ and $L_2$, run them independently and pair their messages and seeds. The product seed is uniform and independent of the source. The log cardinalities and the expected squared errors add across the two blocks. The output law is also a product, so the perception costs add by the identity

\begin{equation}\label{eq:product-wasserstein}
 W_2^2(\alpha_1\otimes\alpha_2,\beta_1\otimes\beta_2)
 =W_2^2(\alpha_1,\beta_1)+W_2^2(\alpha_2,\beta_2),
\end{equation}
valid for probability laws with finite second moments on the
corresponding Euclidean spaces. 
Writing $Y^{(i)}$ for the reconstruction in block $i$, independence gives 
$P_{Y^{L_1+L_2}}=P_{Y^{(1)}}\otimes P_{Y^{(2)}}$.
Hence \eqref{eq:product-wasserstein} yields
\[
 \begin{aligned}
 W_2^2\!\left(\mu_n^{\otimes(L_1+L_2)},P_{Y^{L_1+L_2}}\right)
 =\sum_{i=1}^2W_2^2\!\left(\mu_n^{\otimes L_i},P_{Y^{(i)}}\right)
 \le(L_1+L_2)P.
 \end{aligned}
\]
Concatenation thus preserves all three per-vector budgets. Taking the infimum over the two component codes yields
\begin{equation}\label{eq:blocklength-subadditivity}
 (L_1+L_2)d_{n,L_1+L_2}
 \le L_1d_{n,L_1}+L_2d_{n,L_2}.
\end{equation}
Since $(L d_{n,L})_{L\ge 1}$ is nonnegative and subadditive, Fekete's lemma gives
\begin{equation}\label{eq:blocklength-limit}
 \lim_{L\to\infty}d_{n,L}(R,C,P)
 =\inf_{L\ge1}d_{n,L}(R,C,P)=D_n(R,C,P).
\end{equation}

Unlimited common randomness is represented by
\begin{equation}\label{eq:unlimited-convention}
 D_n(R,\infty,P):=\inf_{0\le C'<\infty}D_n(R,C',P).
\end{equation}
At $P=0$, the perception constraint requires the reconstruction law $P_{Y^L}$ to equal $\mu_n^{\otimes L}$. 
For finite $R$ and $C$, the coding theorem of Qu et al.~\cite[Theorem~1]{qu2025wasserstein} expresses $D_n(R,C,P)$ in terms of two couplings. The source coupling $P_{X,T}$ pairs $X$ with an estimate $T\in\R^n$ satisfying $E[X \mid T] = T$. The reference coupling $P_{Y,T}$ pairs $T$ with a vector $Y$ of law $\mu_n$. Since $\mu_n$ has finite second moment, the minimum is attained~\cite[Proposition~1]{qu2025wasserstein}, and the coding theorem gives
\begin{equation}\label{eq:variational}
 D_n(R,C,P)=
 \min_{P_{X,T}, P_{Y,T}}
 \left\{
 \E\|X-T\|^2+
 \left(\sqrt{\E\|Y-T\|^2}-\sqrt P\right)_+^2
 \right\},
\end{equation}
where $(X,T)$ and $(Y,T)$ have the same marginal law for $T$ and satisfy
\begin{equation}\label{eq:rdpc-certificate-constraints}
 X,Y\sim\mu_n,\qquad \E[X\mid T]=T,\qquad
 I(X;T)\le R,\quad I(Y;T)\le R+C.
\end{equation}
The first term in \eqref{eq:variational} is the mean squared error of estimating $X$ by $T$ under the rate constraint $I(X;T) \le R$. The second coupling uses the combined budget $R+C$ to match $T$ to the source law. If $\E\norm{Y-T}^2 \le P$, the reference coupling contributes no additional distortion. For $C=\infty$, we drop the constraint on $I(Y;T)$.

\subsection{A Sharp Bound on Spherical Conditional Means}
To evaluate~\eqref{eq:variational}, we need to control conditional-mean energy under an information constraint. For $X\sim\mu_n$ and finite $r\ge0$, define
\begin{equation}\label{eq:mean-energy-definition}
 a_n(r):=\sqrt{\sup_{P_{V\mid X}:\,I(X;V)\le r}
       \E\bigl\|\E[X\mid V]\bigr\|^2},
\end{equation}
where $V$ takes values in a standard Borel space. We also set $a_n(\infty)=1$.
This optimization has the same conditional-mean objective as the definition of $\gamma_{n,m}$, with an information budget in place of the alphabet constraint. In particular, an $m$-valued label satisfies $I(X;J)\le H(J)\le\ln m$, so
\begin{equation}\label{cap:quantization-information-bound}
 \gamma_{n,m}\le a_n(\ln m),\qquad m\ge1.
\end{equation}
This inequality will connect the block-coding analysis to one-shot coding. We next evaluate~\eqref{eq:mean-energy-definition} using the spherical exponential family.

For $\kappa\ge0$, define the normalized partition function and its logarithmic derivative by
\begin{equation}\label{eq:partition-mean}
 Z_n(\kappa):=\int_{\bS^{n-1}}e^{\kappa u_1}\,\mu_n(\dd u),
 \qquad
 A_n(\kappa):=\frac{\dd}{\dd\kappa}\ln Z_n(\kappa),
\end{equation}
where $u_1=e_1^\top u$ is the first coordinate of $u$.
Rotational invariance permits any fixed unit direction in place of $e_1$.
For $\kappa>0$, these functions have the modified-Bessel representations
\begin{equation}\label{eq:bessel}
 Z_n(\kappa)=\Gamma(n/2)\left(\frac{2}{\kappa}\right)^{n/2-1}
 I_{n/2-1}(\kappa),\qquad
 A_n(\kappa)=\frac{I_{n/2}(\kappa)}{I_{n/2-1}(\kappa)},
\end{equation}
with $Z_n(0)=1$ and $A_n(0)=0$ by continuity.
Here $I_\alpha$ is the modified Bessel function of the first kind. Appendix~\ref{app:spherical} derives~\eqref{eq:bessel} by expanding the exponential and integrating the coordinate moments.

Under the probability measure $Z_n(\kappa)^{-1}e^{\kappa u_1}\mu_n(du)$, differentiation of the normalizing integral gives
\[
 A_n(\kappa)=\E_\kappa[U_1],\qquad
 A_n'(\kappa)=\operatorname{Var}_\kappa(U_1)>0,
\]
where the subscript refers to the tilted law. Its relative entropy with respect to $\mu_n$ is $\kappa A_n(\kappa)-\ln Z_n(\kappa)$, whose derivative is $\kappa A_n'(\kappa)>0$ for $\kappa>0$.
For each finite $r\ge0$, let $\kappa_n(r)$ be the unique solution $\kappa\ge0$ of
\begin{equation}\label{eq:rate-param}
 \kappa A_n(\kappa)-\ln Z_n(\kappa)=r.
\end{equation}
The left side is zero at $\kappa=0$ and diverges as $\kappa\to\infty$, hence this solution exists for every finite rate.  Appendix~\ref{app:spherical} establishes this property along with the following evaluation.

\begin{lemma}[Evaluation and attainment of the spherical correlation parameter]\label{sph:conditional-mean}
For every finite $r\ge0$,
\begin{equation}\label{eq:mean-param}
 a_n(r)=A_n(\kappa_n(r)).
\end{equation}
Consequently, for any $X\sim\mu_n$ and any standard Borel representation $V$,
\begin{equation}\label{sph:conditional-mean-bound}
 I(X;V)\le r
 \quad\Longrightarrow\quad
 \E\bigl\|\E[X\mid V]\bigr\|^2
 \le A_n(\kappa_n(r))^2=a_n(r)^2.
\end{equation}
The supremum in~\eqref{eq:mean-energy-definition} is attained by $U\sim\mu_n$ with the posterior kernel
\begin{equation}\label{sph:attaining-posterior}
 \frac{dP_{X\mid U=u}}{d\mu_n}(x)
 =\frac{\exp(\kappa_n(r)u^\top x)}{Z_n(\kappa_n(r))}.
\end{equation}
This joint law has $I(X;U)=r$, and $\E[X\mid U]=a_n(r)U$.
The function $a_n$ is continuous and strictly increasing from zero to one as $r$ ranges from zero to infinity.
\end{lemma}

The proof in Appendix~\ref{app:spherical} bounds the relative entropy of a spherical law by a function of its mean norm. Convexity of that bound in the squared norm then permits averaging over the conditional laws of $X$ given $V$.
In~\eqref{sph:attaining-posterior}, each posterior is an exponential tilt and its mean has the same norm $a_n(r)$, so both inequalities are attained. Averaging the posterior direction uniformly preserves the source marginal $\mu_n$.

\subsection{The Exact Distortion-Rate-Perception Tradeoff on the Sphere}

Lemma~\ref{sph:conditional-mean} provides the bounds and the
attaining kernels needed to evaluate~\eqref{eq:variational}.
For $0<R<\infty$ and $C<\infty$, we first fix a common auxiliary
marginal by taking $U\sim\mu_n$ and setting $T=a_n(R)U$.
We then construct the pairs $(X,T)$ and $(Y,T)$ by specifying
the conditional distributions of $X$ and $Y$ given $U$
through~\eqref{sph:attaining-posterior} at rates $R$ and
$R+C$, respectively.
The lemma ensures that both $X$ and $Y$ have marginal law
$\mu_n$.
Since $a_n(R)>0$, the variables $U$ and $T$ determine each other,
and hence
$I(X;T)=R$ and $I(Y;T)=R+C$.
The corresponding conditional means are
$\E[X\mid T]=a_n(R)U=T$ and
$\E[Y\mid T]=a_n(R+C)U$.
Thus the two couplings share the same auxiliary marginal,
satisfy~\eqref{eq:rdpc-certificate-constraints}, and attain
the two cost bounds simultaneously, yielding the scalar
function $\Phi$ in~\eqref{eq:phi}.

\begin{theorem}[Spherical distortion--rate--perception function]\label{thm:asymptotic}
For every $n\ge2$, finite $R\ge0$, $C\in[0,\infty]$, and $P\ge0$,
\begin{equation}\label{eq:asymptotic-formula}
 D_n(R,C,P)=\Phi\bigl(a_n(R),a_n(R+C);P\bigr).
\end{equation}
Writing $a=a_n(R)$ and $b=a_n(R+C)$, the perception threshold is
\begin{equation}\label{eq:perception-threshold}
 D_n(R,C,P)=1-a^2
 \quad\Longleftrightarrow\quad
 P\ge1+a^2-2ab.
\end{equation}
At fixed $n$ and $R$, one unified source coupling $P_{X,T}$ suffices for all $C$ and $P$ in \eqref{eq:variational}. For each $C \in [0,\infty]$, there is a reference coupling $P_{Y,T}$ with the same auxiliary marginal $P_T$ such that this pair attains the minimum for every $P \ge 0$.
\end{theorem}

\begin{proof}
Set $a=a_n(R)$ and $b=a_n(R+C)$, with $b=1$ for $C=\infty$.
For any feasible pair of couplings $(X,T)$ and $(Y,T)$ in \eqref{eq:variational}, let $q = (\E \norm{T}^2)^{1/2}$ under their common marginal $P_T$.
The conditional-mean constraint and Lemma~\ref{sph:conditional-mean} give
\begin{equation}\label{sph:first-coupling-converse}
 q^2\le a^2,\qquad
 \E\|X-T\|^2=1-q^2.
\end{equation}
The second identity uses $\E[X^\top T]=\E\|T\|^2$.
For the reference coupling $(Y,T)$, write $m(T)=\E[Y\mid T]$.
When $C$ is finite, the same lemma applied at rate $R+C$ yields $\E\|m(T)\|^2\le b^2$.
When $C=\infty$, conditional Jensen's inequality gives the same bound with $b=1$.
It follows that
\begin{align}
 \E[Y^\top T]
 &=\E[m(T)^\top T]\le bq,\notag\\
 \E\|Y-T\|^2&\ge1+q^2-2bq.
 \label{sph:second-coupling-converse}
\end{align}
Since $s\mapsto(\sqrt s-\sqrt P)_+^2$ is nondecreasing, the objective in~\eqref{eq:variational} is at least $\Phi(q,b;P)$.
For $0\le q\le b$, both $1-q^2$ and $1+q^2-2bq$ are nonincreasing in $q$, and hence so is $\Phi(q,b;P)$.
The inequality $q\le a\le b$ proves the lower bound $\Phi(a,b;P)$.

For achievability, first suppose that $R>0$ and $C<\infty$.
Let $U\sim\mu_n$ and $T=aU$. 
Conditional on $U=u$, sample $X$ and $Y$ independently from~\eqref{sph:attaining-posterior} at rate $R$ and $R+C$, respectively. This gives the joint law
\begin{equation}\label{sph:common-direction-law}
 P_{U,X,Y}(\dd u,\dd x,\dd y)
 =\mu_n(\dd u)P_{X\mid U=u}(\dd x)P_{Y\mid U=u}(\dd y),
 \qquad T=aU.
\end{equation}
Each posterior family averages to $\mu_n$, so $X,Y\sim\mu_n$. Both induced couplings have auxiliary marginal uniform on the sphere of radius $a$.
Since $a>0$, $T$ determines $U$, and Lemma~\ref{sph:conditional-mean} gives
\begin{align}
 \E[X\mid T]&=aU=T,& I(X;T)&=R,\notag\\
 \E[Y\mid T]&=bU,& I(Y;T)&=R+C.
 \label{sph:attaining-couplings}
\end{align}
The two costs are
\begin{equation}\label{sph:attaining-costs}
 \E\|X-T\|^2=1-a^2,
 \qquad
 \E\|Y-T\|^2=1+a^2-2ab.
\end{equation}
The second cost follows from $\E[Y^\top T]=\E[(bU)^\top(aU)]=ab$. 
These costs attain both lower bounds, so \eqref{eq:variational} gives $D_n(R,C,P) = \Phi(a,b;P)$.

For $R  > 0$ and $C = \infty$, retain the source coupling with $T = aU$ and take $Y = U$ in the unrestricted reference coupling.
The reference cost is then $\E\norm{U-aU}^2=(1-a)^2$, as required by $b=1$.
The operational identity also follows directly from~\eqref{eq:unlimited-convention}: let $C'\to\infty$ in the finite-$C'$ formula and use $a_n(R+C')\to1$ and continuity of $\Phi$.
When $R=0$, we obtain $a_n(0)=0$, and we take $T=0$ in both couplings. Both information costs are zero, and both quadratic costs are one, giving $1+(1-\sqrt P)_+^2=\Phi(0,b;P)$.
In each construction the source coupling depends only on $n$ and $R$. Once $C$ is fixed, both coupling laws stay fixed as $P$ varies in \eqref{eq:variational}.
Finally, the positive-part term in~\eqref{eq:asymptotic-formula} vanishes exactly when $P\ge1+a^2-2ab$, proving~\eqref{eq:perception-threshold}.
\end{proof}

For the uniform unit-circle source ($n=2$), Tian~\cite[Sec.~4.1]{tian2026squarewrapped}
studied lattice quantizers for pairs of independent samples and raised
the question of how small the distortion can be when arbitrarily many
samples are encoded jointly. Theorem~\ref{thm:asymptotic} answers his question, which
gives the exact distortion--rate--perception tradeoff as the blocklength
tends to infinity.

In every dimension $n\ge2$, the block-coding formula also yields a
direct comparison with the one-shot converse. Specifically, for all
positive integers $M$ and $N$, \eqref{cap:quantization-information-bound}
and Proposition~\ref{prop:oneshot-converse} give

\begin{equation}\label{eq:oneshot-asymptotic-chain}
 D_n(\ln M,\ln N,P)
 \le\Phi(\gamma_{n,M},\gamma_{n,MN};P)
 \le D^{\mathrm{os}}_{n;M,N}(P).
\end{equation}
Indeed, substituting the two bounds in~\eqref{cap:quantization-information-bound} into the nonincreasing function $\Phi$ proves the first inequality; Proposition~\ref{prop:oneshot-converse} gives the second. Thus the conditional-mean coefficients provide a direct comparison between finite-alphabet coding and its blocklength limit.

For a source sphere of radius $s>0$, let $D_{n,s}$ denote the corresponding function.
Scaling each source and reconstruction vector gives
\begin{equation}\label{eq:scaling}
 D_{n,s}(R,C,P)=s^2D_n(R,C,P/s^2).
\end{equation}
For measures $\alpha,\beta$ with finite second moments, write $s_{\#}\alpha$ for the law obtained by scaling a draw from $\alpha$ by $s$. Multiplication by $s$ maps couplings of $\alpha, \beta$ bijectively onto couplings of $s_{\#} \alpha, s_{\#} \beta$ and multiplies every squared distance by $s^2$, which yields
\begin{equation}\label{eq:transport-scaling}
 W_2^2(s_{\#}\alpha,s_{\#}\beta)=s^2W_2^2(\alpha,\beta).
\end{equation}

At each blocklength the same rescaling gives a bijection between codes for the two source radii, which preserves the message and seed cardinalities and multiplies both distortion and perception costs by $s^2$. Taking the infimum over blocklengths yields \eqref{eq:scaling} for finite $C$. Additionally, the infimum over finite seed rates in \eqref{eq:unlimited-convention} gives the same result for $C=\infty$.


\subsection{Gaussian Comparison and Asymptotic Coding on the Sphere}

For the Gaussian comparison, we express the communication and seed rates $R$, $C$ in nats per coordinate.
A spherical source vector then has budgets $nR$ and $nC$.
The scalar Gaussian formula has the same form as~\eqref{eq:asymptotic-formula}, with its correlation parameter given by
\begin{equation}\label{eq:gaussian-correlation}
 g(r):=\sqrt{1-e^{-2r}},\qquad 0\le r<\infty,
 \qquad g(\infty):=1.
\end{equation}
For a standard Gaussian source, Qu et al.~\cite[Theorem~2]{qu2025wasserstein} obtained
\begin{equation}\label{eq:gaussian-formula}
 D_{\mathrm G}(R,C,P)=\Phi\bigl(g(R),g(R+C);P\bigr).
\end{equation}

Since the uniform source on $\bS^{n-1}$ has mean zero and covariance
$I_n/n$, Gaussian extremality~\cite[Theorem~11]{zou2026selfcoupling}
bounds its block-coding distortion from above by the distortion of
$\mathcal N(0,I_n/n)$ at the same budgets. Scaling the Gaussian source
and its reconstruction by $\sqrt n$ gives $n$ independent standard
Gaussian source samples per vector and multiplies both quadratic costs
by $n$. The resulting costs per scalar therefore equal the original
costs per vector, so the Gaussian upper bound at budgets $(nR,nC,P)$
is $D_{\mathrm G}(R,C,P)$. Combining the exact spherical formula in
Theorem~\ref{thm:asymptotic} with the rate--distortion bounds of Dytso
and Cardone~\cite[Proposition~1]{dytso2024sphere}, we show that the
gap is at most $2/n$ uniformly over both rates and the perception budget.



\begin{theorem}[Finite-dimensional Gaussian comparison]\label{cor:gaussian}
Let $n\ge2$, $\lambda_n=n/(n-1)$, finite $R\ge0$, $C\in[0,\infty]$, and $P\ge0$.
Then
\begin{equation}\label{eq:gaussian-sandwich}
 D_{\mathrm G}(\lambda_nR,\lambda_nC,P)
 \le D_n(nR,nC,P)
 \le D_{\mathrm G}(R,C,P),
\end{equation}
and
\begin{equation}\label{eq:gaussian-gap}
 0\le D_{\mathrm G}(R,C,P)-D_n(nR,nC,P)\le\frac2n.
\end{equation}
Here positive finite multiples of $C=\infty$ are interpreted as $\infty$.
Consequently,
\begin{equation}\label{eq:gaussian-limit}
 \lim_{n\to\infty}D_n(nR,nC,P)=D_{\mathrm G}(R,C,P),
\end{equation}
uniformly over the displayed rate and perception parameters.
For a sphere of radius $\sqrt n\,\sigma$, where $\sigma>0$,
\begin{equation}\label{eq:gaussian-scaled-gap}
 0\le
 \sigma^2D_{\mathrm G}\!\left(R,C,\frac{P}{\sigma^2}\right)
 -\frac1nD_{n,\sqrt n\,\sigma}(nR,nC,nP)
 \le\frac{2\sigma^2}{n}.
\end{equation}
\end{theorem}

\begin{proof}
Let $\mathcal R_n(d)$ and $d_n(u)$ denote the ordinary rate--distortion and distortion--rate functions of $X\sim\mu_n$, with reproduction alphabet $\R^n$ and no perception constraint.
For finite $u\ge0$ and any $T$ with $I(X;T)\le u$, the conditional-mean identity and Lemma~\ref{sph:conditional-mean} give
\[
 \E\|X-T\|^2
 =1-\E\|\E[X\mid T]\|^2+\E\|T-\E[X\mid T]\|^2
 \ge1-a_n(u)^2.
\]
The reconstruction $T=a_n(u)U$ from~\eqref{sph:attaining-posterior} attains this bound, including $T=0$ at $u=0$. Consequently,
\begin{equation}\label{gcmp:ordinary-distortion}
 d_n(u)=1-a_n(u)^2,\qquad
 \mathcal R_n\bigl(1-a_n(u)^2\bigr)=u.
\end{equation}
The second identity follows since $d_n$ is continuous and strictly decreasing: a reconstruction with information $v<u$ has distortion at least $d_n(v)>d_n(u)$, while the preceding construction attains $d_n(u)$ at rate at most $u$.

Dytso and Cardone~\cite[Proposition~1]{dytso2024sphere}, 
specialized to radius one, give
\begin{equation}\label{gcmp:published-bound}
 \frac{n-1}{2}\ln\frac1d
 \le\mathcal R_n(d)
 \le\frac n2\ln\frac1d,\qquad 0<d\le1.
\end{equation}
The comparison Gaussian vector has covariance $I_n/n$ and total variance one.
Substituting $d=1-a_n(u)^2$ and using~\eqref{gcmp:ordinary-distortion} yields
\[
 e^{-2u/(n-1)}\le1-a_n(u)^2\le e^{-2u/n}.
\]
Equivalently,
\begin{equation}\label{gcmp:correlation-bracket}
 g\!\left(\frac un\right)\le a_n(u)
 \le g\!\left(\frac{u}{n-1}\right),\qquad 0\le u\le\infty,
\end{equation}
where the endpoint at infinity follows by continuity. Substituting $u = nR$ and $u = n(R+C)$ into \eqref{gcmp:correlation-bracket} yields
\begin{equation}
    \begin{aligned}
        g(R) &\le  a_n(nR) \le g(\lambda_n R), \\
        g(R+C) &\le  a_n(n(R+C)) \le g(\lambda_n (R+C)).
    \end{aligned}
\end{equation}
By Theorem \ref{thm:asymptotic}, the spherical distortion is $\Phi (a_n(nR), a_n(n(R+C)); P)$. Since $\Phi(a,b; P)$ is nonincreasing in each argument on $0\le a \le b \le 1$, substituting the two upper bounds gives a lower bound on the spherical distortion, and vice versa. The Gaussian distortion formula therefore yields
\[
D_{\mathrm G}(\lambda_n R,\lambda_n C,P)
\le D_n(nR,nC,P)
\le D_{\mathrm G}(R,C,P),
\]
which proves \eqref{eq:gaussian-sandwich}.


To obtain a bound uniform in $P$, we estimate the difference between the two Gaussian curves in~\eqref{eq:gaussian-sandwich}. Set $F_P(q)=(\sqrt q-\sqrt P)_+^2$ for $q\ge0$.
This function is nondecreasing and $1$-Lipschitz: for $P>0$ its derivative is zero below $P$ and equals $1-\sqrt{P/q}\in[0,1]$ above $P$, while $F_0(q)=q$.
Consider any two pairs $(a,b)$ and $(A,B)$ with
$0\le a\le b\le1$, $0\le A\le B\le1$, $a\le A$, and $b\le B$.
Write $Q_0=1+a^2-2ab$ and $Q_1=1+A^2-2AB$.
Since
\[
 AB-ab=(A-a)B+a(B-b)\ge(A-a)B
 \ge\frac{A^2-a^2}{2},
\]
we have $Q_0\ge Q_1$. The Lipschitz bound therefore implies the general estimate
\begin{align}
 0\le\Phi(a,b;P)-\Phi(A,B;P)
 &=A^2-a^2+F_P(Q_0)-F_P(Q_1)\notag\\
 &\le A^2-a^2+Q_0-Q_1
 =2(AB-ab).
 \label{gcmp:product-gap}
\end{align}

Now take $a=g(R)$, $b=g(R+C)$, $A=g(\lambda_nR)$, and $B=g(\lambda_n(R+C))$.
The sandwich just proved bounds $D_{\mathrm G}(R,C,P)-D_n(nR,nC,P)$ above by the difference on the left of~\eqref{gcmp:product-gap}.
Concavity of $h(x)=1-e^{-x}$ and $h(0)=0$ give $h(\lambda x)\le\lambda h(x)$ for $\lambda\ge1$ and $x\ge0$.
Applying this inequality with $x=2r$ gives
\begin{equation}\label{gcmp:g-rate-dilation}
 g(\lambda r)^2\le\lambda g(r)^2,\qquad 0\le r\le\infty,
\end{equation}
including the limiting inequality $1\le\lambda$ at $r=\infty$.
It follows that $AB\le\lambda_n ab$, and also $AB\le1$. With $p=ab\in[0,1]$,
\begin{equation}\label{gcmp:uniform-product-bound}
 AB-ab\le\min\{(\lambda_n-1)p,1-p\}
 \le\frac{\lambda_n-1}{\lambda_n}=\frac1n.
\end{equation}
The last bound uses the first term when $p\le1/\lambda_n$ and the second when $p\ge1/\lambda_n$.
Together with~\eqref{gcmp:product-gap}, this proves~\eqref{eq:gaussian-gap}, uniformly over $R,C,P$, including $R=0$ and $C=\infty$.
Finally, the radius identity~\eqref{eq:scaling} yields
\begin{equation}\label{eq:normalized-scaling}
 \frac1nD_{n,\sqrt n\,\sigma}(nR,nC,nP)
 =\sigma^2D_n\!\left(nR,nC,\frac{P}{\sigma^2}\right).
\end{equation}
Applying~\eqref{eq:gaussian-gap} at perception budget $P/\sigma^2$ and multiplying by $\sigma^2$ proves~\eqref{eq:gaussian-scaled-gap}.
\end{proof}

The normalization in~\eqref{eq:gaussian-scaled-gap} gives the spherical source covariance $\sigma^2I_n$ and measures the two rates, distortion, and perception per coordinate.
Thus the optimal normalized tradeoff approaches that of a scalar Gaussian source of variance $\sigma^2$, with an explicit error bound for every ambient dimension.

%% file: sections/03_uniform_limit.tex
\subsection{High-Dimensional Asymptotic One-Shot Coding}\label{sec:oneshot-high-dimensional}

We now keep the blocklength at one and let the ambient dimension grow, with message and seed cardinalities $M_n$ and $N_n$. Equation~\eqref{eq:oneshot-asymptotic-chain} bounds the one-shot distortion from below by the block-coding distortion. For theupper bound we use the code in Theorem~\ref{prop:cap-achievability}, whose performance dependes on the cap means and the cost of correcting the source the reference marginals.



For each fixed $0\le t<1$, the cap parameters satisfy
\begin{equation}\label{eq:cap-asymptotics-main}
 -\frac1n\ln v_n(t)\longrightarrow
 -\frac12\ln (1-t^2),\qquad
 m_n(t)\longrightarrow t.
\end{equation}
Appendix~\ref{app:cap-achievability} derives these limits from the density of one coordinate of a point drawn uniformly from \(\mathbb S^{n-1}\). Since \(1-g(r)^2=e^{-2r}\), the first limit gives \(v_n(g(r))=e^{-nr+o(n)}\) for each fixed \(r>0\). Thus \(g(r)\) is the cap threshold that gives decay rate \(r\).

Let \(R>0\) and \(C\) be the limiting message and seed rates per coordinate. Choose fixed cap thresholds \(0\le t_1\le t_2<1\) with \(t_1<g(R)\) and \(t_2<g(R+C)\). Then \(M_n v_n(t_1)\) and \(M_nN_n v_n(t_2)\) both tend to infinity, so the two correction terms in \eqref{eq:cap-finite-bound} vanish. At the same time, the cap means \(m_n(t_1)\) and \(m_n(t_2)\) converge to \(t_1\) and \(t_2\). After taking the limit in \(n\), we let the thresholds approach \(g(R)\) and \(g(R+C)\) from below.

To bound the resulting change in distortion uniformly over \(P\ge0\), we use the \(1\)-Lipschitz property of \(F_P(q)=(\sqrt q-\sqrt P)_+^2\). For \(0\le a\le b\le1\) and \(0\le\bar a\le\bar b\le1\), this gives



\begin{align}
 \sup_{P\ge0}|\Phi(a,b;P)-\Phi(\bar a,\bar b;P)|
 &\le2|a^2-\bar a^2|+2|ab-\bar a\bar b|\notag\\
 &\le6|a-\bar a|+2|b-\bar b|.
 \label{cap:uniform-modulus}
\end{align}
Indeed, the first term of $\Phi$ contributes $|a^2-\bar a^2|$, and the difference between the two arguments of $F_P$ is bounded by $|a^2-\bar a^2|+2|ab-\bar a\bar b|$. The last line follows from $|a^2-\bar a^2|\le2|a-\bar a|$ and $|ab-\bar a\bar b|\le|a-\bar a|+|b-\bar b|$.

\begin{theorem}[Uniform one-shot Gaussian limit]\label{thm:oneshot-uniform}
Let $M_n,N_n$ be positive integers such that
\begin{equation}\label{eq:oneshot-rate-scaling}
 \frac{\ln M_n}{n}\longrightarrow R,\qquad
 \frac{\ln N_n}{n}\longrightarrow C,
 \qquad 0\le R<\infty,\quad 0\le C\le\infty.
\end{equation}
Then
\begin{equation}\label{eq:oneshot-uniform-limit}
 \lim_{n\to\infty}\sup_{P\ge0}
 \left|D^{\mathrm{os}}_{n;M_n,N_n}(P)-D_{\mathrm G}(R,C,P)\right|=0.
\end{equation}
With unrestricted shared randomness and $\ln M_n/n\to R<\infty$,
\begin{equation}\label{eq:oneshot-uniform-unrestricted}
 \lim_{n\to\infty}\sup_{P\ge0}
 \left|D^{\mathrm{os}}_{n;M_n,\infty}(P)-D_{\mathrm G}(R,\infty,P)\right|=0.
\end{equation}
The ordinary quantization error consequently satisfies
\begin{equation}\label{eq:quantization-limit}
 e_{n,M_n}\longrightarrow e^{-2R},\qquad
 \gamma_{n,M_n}\longrightarrow g(R).
\end{equation}
\end{theorem}

\begin{proof}
Write
\[
 \Delta_n(P)=D^{\mathrm{os}}_{n;M_n,N_n}(P),\qquad
 \alpha_n=a_n(\ln M_n),\qquad
 \beta_n=a_n(\ln (M_nN_n)),
\]
and let $a=g(R)$ and $b=g(R+C)$, with $b=1$ when $C=\infty$.

The comparison in~\eqref{eq:oneshot-asymptotic-chain} and Theorem~\ref{thm:asymptotic} give
\begin{equation}\label{cap:information-converse}
 \Delta_n(P)\ge\Phi(\alpha_n,\beta_n;P).
\end{equation}
The correlation bounds~\eqref{gcmp:correlation-bracket} show that, for any nonnegative sequence $u_n$ with $u_n/n\to r<\infty$,
\[
 g(u_n/n)\le a_n(u_n)\le g(u_n/(n-1)),
\]
and therefore $a_n(u_n)\to g(r)$ by continuity. If $u_n/n\to\infty$, the lower bound tends to one and $a_n(u_n)\le1$, giving the same conclusion with $g(\infty)=1$. Consequently $\alpha_n\to a$ and $\beta_n\to b$ under~\eqref{eq:oneshot-rate-scaling}. Equations~\eqref{cap:information-converse} and~\eqref{cap:uniform-modulus} now imply
\begin{equation}\label{cap:uniform-converse}
 \sup_{P\ge0}\bigl(D_{\mathrm G}(R,C,P)-\Delta_n(P)\bigr)_+
 \longrightarrow0.
\end{equation}

For the upper bound with $R>0$ and finite $C$, we reserve a positive rate margin before taking the dimension limit. Fix $0<r<R$ and choose
\[
 s=r+C,\qquad t_1=g(r),\qquad t_2=g(s).
\]
Then $0<t_1\le t_2<1$, and~\eqref{eq:cap-asymptotics-main} gives 
\begin{equation}\label{cap:rate-margins}
 \frac1n\ln \bigl(M_nv_n(t_1)\bigr)\longrightarrow R-r>0,
 \qquad
 \frac1n\ln \bigl(M_nN_nv_n(t_2)\bigr)\longrightarrow R-r>0.
\end{equation}
Thus both error terms in Theorem~\ref{prop:cap-achievability} 
vanish. Since $m_n(t_1)\to t_1$ and $m_n(t_2)\to t_2$, the theorem
and~\eqref{cap:uniform-modulus} imply
\begin{equation}\label{cap:upper-limit-finite}
 \limsup_{n\to\infty}\sup_{P\ge0}
 \bigl(\Delta_n(P)-D_{\mathrm G}(R,C,P)\bigr)_+
 \le6|g(r)-g(R)|+2|g(r+C)-g(R+C)|.
\end{equation}
With $0 < r < R$ fixed, the correction errors vanish as $n \to \infty$. Letting $r \nearrow R$ in~\eqref{cap:upper-limit-finite} now sends the right-hand side to zero, including when $C=0$ and $t_2=t_1$.

If $R>0$ and $\ln N_n/n\to\infty$, fix $0<r<R$ and any finite $s\ge r$. Choose $t_1=g(r)$ and $t_2=g(s)$. The first limit in~\eqref{cap:rate-margins} is unchanged, while the second tends to $+\infty$. The same argument yields
\begin{equation}\label{cap:upper-limit-diverging-seed}
 \limsup_{n\to\infty}\sup_{P\ge0}
 \bigl(\Delta_n(P)-D_{\mathrm G}(R,\infty,P)\bigr)_+
 \le6|g(r)-g(R)|+2(1-g(s)).
\end{equation}
Sending $r\uparrow R$ and $s\to\infty$ proves the upper limit in this case.

For $R=0$, use a constant message and let the decoder output
$Y=(1-\sqrt P)_+U$, where $U\sim\mu_n$ is generated by private randomness independently of the source and seed. Radial matching gives perception cost at most $P$, and the distortion is
\begin{equation}\label{cap:zero-rate-construction}
 \E\|X-Y\|^2=1+(1-\sqrt P)_+^2=D_{\mathrm G}(0,C,P).
\end{equation}
This construction gives $\Delta_n(P) \le D_{\mathrm{G}}(0,C,P)$  for every $n$ and every $P$, completing the zero-rate case in view of \eqref{cap:uniform-converse}. Together with the positive-rate bounds, we prove \eqref{eq:oneshot-uniform-limit}.


We have proved convergence for finite $N_n$ at every dimension, including sequences with $\ln N_n / n \to \infty$. We next an arbitrary shared seed independent of the source at each dimension.
Equations~\eqref{eq:oneshot-unlimited-bound} and~\eqref{cap:quantization-information-bound}, together with monotonicity of $\Phi$, give
\begin{equation}\label{cap:unrestricted-converse}
 D^{\mathrm{os}}_{n;M_n,\infty}(P)
 \ge\Phi(\gamma_{n,M_n},1;P)
 \ge\Phi(\alpha_n,1;P).
\end{equation}
The right-hand side converges uniformly in $P$ to $D_{\mathrm G}(R,\infty,P)$ by~\eqref{cap:uniform-modulus}.
For the upper bound, fix any finite $C_1\ge0$ and set $\widetilde N_n=\lceil e^{nC_1}\rceil$. An unrestricted shared seed can realize a uniform seed of this cardinality, so
\[
 D^{\mathrm{os}}_{n;M_n,\infty}(P)
 \le D^{\mathrm{os}}_{n;M_n,\widetilde N_n}(P).
\]
The finite-$C$ conclusion just proved makes the right-hand side uniformly close to $D_{\mathrm G}(R,C_1,P)$. Furthermore, the first line of~\eqref{cap:uniform-modulus}, applied with the same first argument, gives
\[
 \sup_{P\ge0}|D_{\mathrm G}(R,C_1,P)-D_{\mathrm G}(R,\infty,P)|
 \le2g(R)\bigl(1-g(R+C_1)\bigr).
\]
Taking $n\to\infty$ and then $C_1\to\infty$ proves~\eqref{eq:oneshot-uniform-unrestricted}.

Finally, $0\le e_{n,M_n}\le1$ because the constant reconstruction at zero has distortion one. Corollary~\ref{cor:oneshot-nocr} therefore gives
\[
 D^{\mathrm{os}}_{n;M_n,1}(1)=e_{n,M_n}.
\]
Taking $N_n=1$ and $P=1$ in~\eqref{eq:oneshot-uniform-limit} yields
$e_{n,M_n}\to D_{\mathrm G}(R,0,1)=e^{-2R}$.
The definition $\gamma_{n,M_n}=\sqrt{1-e_{n,M_n}}$ then proves the second limit in~\eqref{eq:quantization-limit}.
\end{proof}

For a sphere of radius $\sqrt n\,\sigma$, where $\sigma>0$, the scaling identity~\eqref{eq:oneshot-scaling} gives the equivalent per-coordinate statement
\begin{equation}\label{eq:oneshot-uniform-scaled}
 \lim_{n\to\infty}\sup_{P\ge0}
 \left|
 \frac1nD^{\mathrm{os}}_{n,\sqrt n\,\sigma;M_n,N_n}(nP)
 -\sigma^2D_{\mathrm G}\!\left(R,C,\frac{P}{\sigma^2}\right)
 \right|=0.
\end{equation}
Indeed, the supremum in~\eqref{eq:oneshot-uniform-scaled} is $\sigma^2$ times that in~\eqref{eq:oneshot-uniform-limit}, after the change of variable $P\mapsto P/\sigma^2$. 
Theorems~\ref{cor:gaussian} and~\ref{thm:oneshot-uniform} therefore identify the same Gaussian tradeoff in two regimes: first taking the blocklength limit at fixed dimension and then increasing the dimension, or increasing the dimension with blocklength one. The one-shot convergence is uniform over $P$ for each sequence of message and seed cardinalities satisfying~\eqref{eq:oneshot-rate-scaling}.

%% file: sections/04_numerical.tex
\section{Numerical Results}\label{sec:numerical}

In this section, we evaluate the block-coding formula and compare the finite-code bounds with the Gaussian tradeoff. The circle and $\mathbb{S}^2$ examples show how a finite message alphabet and a finite seed alphabet affect distortion.
All spherical sources in this section have unit radius. In the dimension-dependent comparisons, $R$ and $C$ are in nats per coordinate, so the corresponding arguments of $D_n$ are $nR$ and $nC$.

The spherical parameter $a_n(r)$ is evaluated by solving~\eqref{eq:rate-param} for $\kappa_n(r)$ and using the Bessel ratio in~\eqref{eq:bessel}. Exponentially scaled Bessel functions keep this evaluation stable for large $\kappa$. The cap probabilities and means are evaluated from
\begin{align}
 v_n(t)&=\frac12 I_{1-t^2}\!\left(\frac{n-1}{2},\frac12\right),\label{eq:numerical-cap-volume}\\
 m_n(t)&=\frac{c_n(1-t^2)^{(n-1)/2}}{(n-1)v_n(t)},\qquad
 c_n=\frac{\Gamma(n/2)}{\sqrt\pi\,\Gamma((n-1)/2)},\label{eq:numerical-cap-mean}
\end{align}
for $0\le t<1$, where $I_x(a,b)$ is the regularized incomplete beta function. These identities follow by integrating the coordinate density in Appendix~\ref{app:spherical}. At $n=3$, they reduce to $v_3(t)=(1-t)/2$ and $m_3(t)=(1+t)/2$. For $\kappa>0$, the closed forms $Z_3(\kappa)=\sinh(\kappa)/\kappa$ and $A_3(\kappa)=\coth(\kappa)-1/\kappa$, with their continuous limits at $\kappa=0$, provide an additional check of the numerical evaluation. 

\subsection{Common Randomness and the Gaussian Comparison}

\begin{figure}[t]
 \centering
 \includegraphics[width=\linewidth]{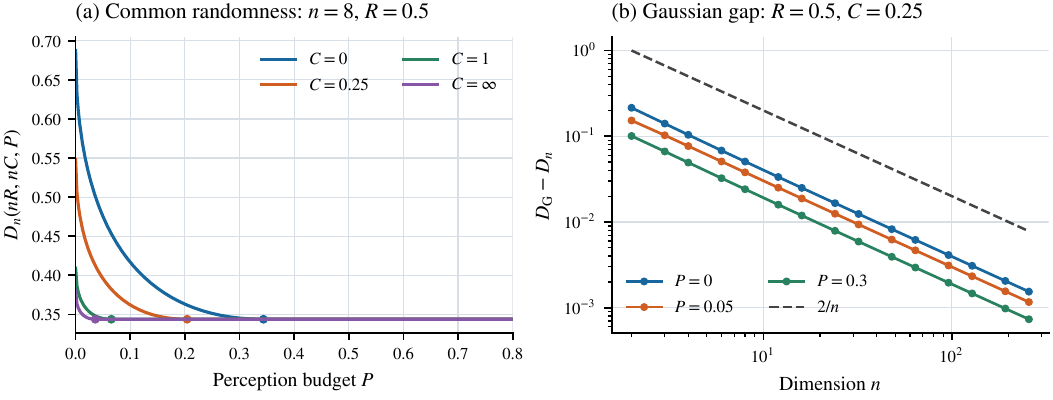}
 \caption{Block coding on the unit sphere. Rates are in nats per coordinate. (a) Exact distortion--perception curves at $n=8$ and $R=0.5$; markers indicate the perception thresholds. (b) The difference $D_{\mathrm G}(R,C,P)-D_n(nR,nC,P)$ at $R=0.5$, $C=0.25$, together with the uniform upper bound $2/n$.}
 \label{fig:asymptotic-comparison}
\end{figure}

Fig.~\ref{fig:asymptotic-comparison}(a) plots $D_8(8R,8C,P)$ at $R=0.5$ for several common-randomness rates. Each curve reaches the same ordinary distortion--rate value once its perception threshold is met. Increasing $C$ lowers this threshold, in accordance with~\eqref{eq:perception-threshold}, while the fixed communication rate determines the distortion floor. The marked points show the exact thresholds, including $(1-a_8(4))^2$ for unlimited common randomness.

Fig.~\ref{fig:asymptotic-comparison}(b) compares the exact spherical and Gaussian expressions at $R=0.5$ and $C=0.25$ for  three perception budgets. The bound~\eqref{eq:gaussian-gap} places all three curves between $0$ and $2/n$ at every dimension. The curve for $P = 0$ represents the difference under perfect perception.


\subsection{Finite-Cardinality Geometry}

\begin{figure}[t]
 \centering
 \includegraphics[width=\linewidth]{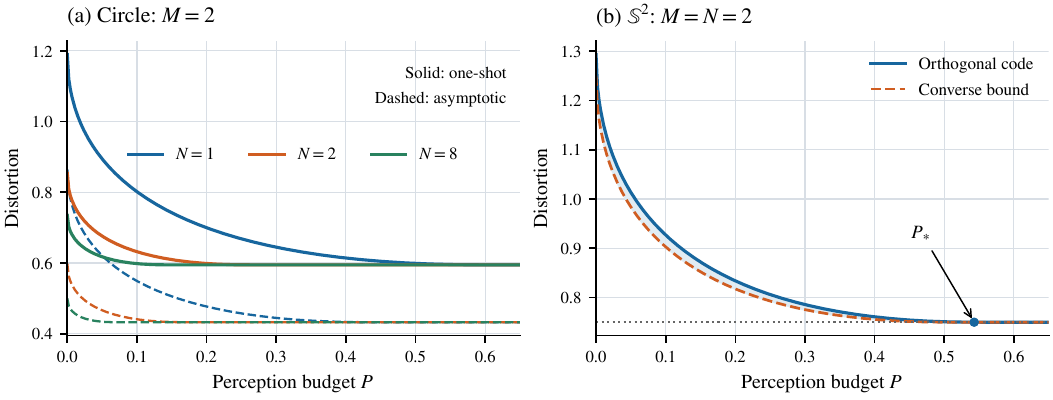}
 \caption{Finite-cardinality effects. (a) Exact one-shot and block-coding tradeoffs on the circle at $M=2$ and $N=1,2,8$. Each dashed curve uses rates $R=\ln M$ and $C=\ln N$ nats per spherical vector. (b) On $\bS^2$ with $M=N=2$, the orthogonal-hemisphere upper bound and the lower bound~\eqref{eq:numerical-three-dimensional-bound} enclose the optimum. The marker gives the exact threshold $P_*$ for distortion $3/4$.}
 \label{fig:finite-code-comparison}
\end{figure}

Fig.~\ref{fig:finite-code-comparison}(a) compares the exact one-shot circle formula with the block-coding formula at the same message and seed rates, measured here in nats per spherical vector. The solid curves are $D^{\mathrm{os}}_{2;2,N}(P)$ for $N=1,2,8$, and the dashed curves are $D_2(\ln 2,\ln N,P)$. Increasing $N$ lowers the perception budget at which each curve reaches its distortion floor. With $M=2$, the floors are $1- c_2^2$ for one-shot coding and $1- a_2(\ln 2)^2$ for block coding.


For the three-dimensional example in Proposition~\ref{prop:strictness}, Fig.~\ref{fig:finite-code-comparison}(b) plots the orthogonal-hemisphere achievable curve in~\eqref{eq:orthogonal-upper}. The lower curve follows from $\gamma_{3,2}=1/2$, the bound $\gamma_{3,4}\le3/4$ in Appendix~\ref{app:binary-sphere}, and the monotonicity of $\Phi$ in its second argument. These give
\begin{equation}\label{eq:numerical-three-dimensional-bound}
 D^{\mathrm{os}}_{3;2,2}(P)\ge\Phi(1/2,3/4;P)=\tfrac34+\bigl(1/\sqrt2-\sqrt P\bigr)_+^2.
\end{equation}
At perfect perception, the strict converse~\eqref{eq:strictness-gap} and the orthogonal-hemisphere construction give $5/4<D^{\mathrm{os}}_{3;2,2}(0)\le2-1/\sqrt2$. The lower curve reaches $3/4$ at $P=1/2$, while Proposition~\ref{prop:strictness} shows that the optimum first reaches $3/4$ at the marked budget $P_*=5/4-1/\sqrt2$.

\subsection{Finite-Code Comparison with the Gaussian Limit}

The cap bound gives a quantitative estimate of the error in approximating the complete one-shot curve by its Gaussian limit.

For finite rates $R,C\ge0$, let $M=\lfloor e^{nR}\rfloor$ and $N=\lfloor e^{nC}\rfloor$ be the alphabet sizes and $a=g(R)$ and $b=g(R+C)$ the corresponding Gaussian coefficients. Suppose the thresholds $0\le t_1\le t_2<1$ satisfy $h=m_n(t_1)\le a$ and $\ell=m_n(t_2)\le b$. Denote the sum of the two square-root error terms in~\eqref{eq:cap-finite-bound}, evaluated at these integer cardinalities, by $\varepsilon_n$. The product estimate in~\eqref{gcmp:product-gap} gives
\begin{equation}\label{eq:numerical-product-gap}
 0\le\Phi(h,\ell;P)-\Phi(a,b;P)\le2(ab-h\ell),\qquad P\ge0.
\end{equation}
Write $U_n(P):=\Phi(h,\ell;P)+\varepsilon_n$ for the cap achievability bound. At perfect perception, $\Phi(h,\ell;0)=2-2h\ell$ and $D_{\mathrm G}(R,C,0)=2-2ab$. The upper bound in~\eqref{eq:numerical-product-gap} is therefore attained at $P=0$, and the largest gap between the two curves is
\begin{equation}\label{eq:numerical-cap-gaussian-gap}
 \begin{aligned}
\Delta_n^{\mathrm{cap}}&:=\max_{P\ge0}\bigl[U_n(P)-D_{\mathrm G}(R,C,P)\bigr]\\
 &=U_n(0)-D_{\mathrm G}(R,C,0)
 =2(ab-h\ell)+\varepsilon_n.
 \end{aligned}
\end{equation}
The cap construction thus gives $D^{\mathrm{os}}_{n;M,N}(P)-D_{\mathrm G}(R,C,P)\le\Delta_n^{\mathrm{cap}}$ for every $P$. For the reverse difference, the inequalities $\ln M\le nR$ and $\ln N\le nC$ make each one-shot code admissible for block coding at rates $nR$ and $nC$.
The Gaussian comparison~\eqref{eq:gaussian-gap} then places the one-shot optimum at most $2/n$ below the Gaussian value. Combining these estimates gives
\begin{equation}\label{eq:numerical-uniform-certificate}
 \sup_{P\ge0}\left|D^{\mathrm{os}}_{n;M,N}(P)-D_{\mathrm G}(R,C,P)\right|
 \le E_n,
 \qquad E_n:=\max\left\{\frac2n,\,\Delta_n^{\mathrm{cap}}\right\}.
\end{equation}

\begin{figure}[t]
 \centering
 \includegraphics[width=\linewidth]{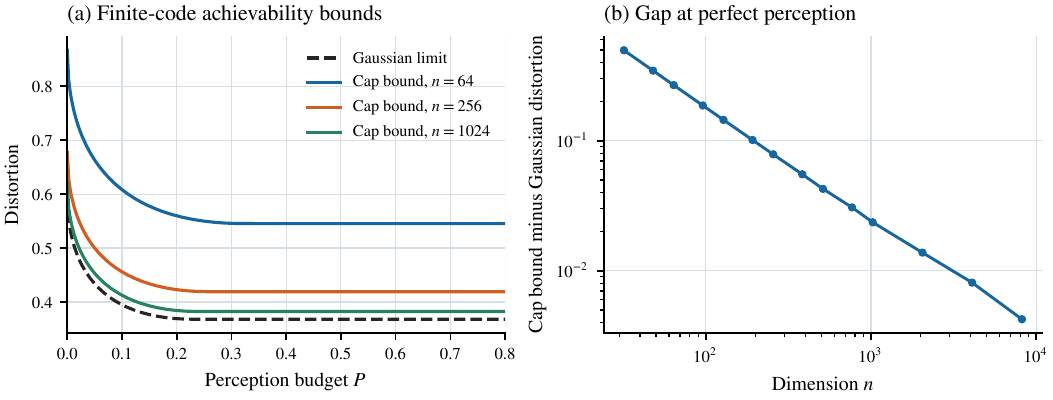}
 \caption{High-dimensional one-shot coding with $M=\lfloor e^{n/2}\rfloor$ and $N=\lfloor e^{n/4}\rfloor$. (a) Cap achievability bounds $U_n(P)$ selected independently of $P$, together with $D_{\mathrm G}(0.5,0.25,P)$. (b) The gap $U_n(0)-D_{\mathrm G}(0.5,0.25,0)$ between these two curves at perfect perception. This is also their largest gap over $P\ge0$. Exact marginal correction ensures feasibility also at $P=0$.}
 \label{fig:oneshot-uniform}
\end{figure}

In Fig.~\ref{fig:oneshot-uniform}, the communication and common-randomness
rates are $R=0.5$ and $C=0.25$ nats per coordinate, respectively.
Each feasible pair of cap thresholds gives a one-shot distortion bound
$U_n(P)$ for every perception budget $P$. At each dimension, we choose
one pair to minimize the largest gap between this bound and the Gaussian
curve. By~\eqref{eq:numerical-cap-gaussian-gap}, the largest gap occurs
at $P=0$. Since $D_{\mathrm G}(R,C,0)$ is fixed, it suffices to choose
the feasible candidate pair with the smallest $U_n(0)$.

For the source threshold $t_1$, we start with 501 equally spaced points
in $[0,a]$. For the reference threshold $t_2$, we use 501 equally spaced
points in $[0,b]$. To include thresholds that approach $a=g(R)$ and
$b=g(R+C)$ as the dimension grows, we also add
\[
 t_{1,k}=g(R-\delta_k),\qquad
 t_{2,k}=g(R+C-\delta_k),\qquad
 \delta_k=R2^{-k},
\]
to the respective grids for all integers $k\ge1$ with $2^k\le n$.
We evaluate $U_n(0)$ over all combinations satisfying
$t_1\le t_2$, $m_n(t_1)\le a$, and $m_n(t_2)\le b$.
In what follows, $U_n$ and $\Delta_n^{\mathrm{cap}}$ refer to the
selected pair.

Fig.~\ref{fig:oneshot-uniform}(a) plots the selected bounds $U_n(P)$
at $n=64,256,1024$ together with the Gaussian curve.
Panel~(b) plots the vertical distance between the cap bound and the
Gaussian curve at $P=0$ for 14 dimensions from 32 to 8192.
For example, at $n=256$ the two curves in panel~(a) start at
$0.67720$ and $0.59846$, respectively. Their difference, $0.07874$,
is the point plotted at $n=256$ in panel~(b)$.$
Table~\ref{tab:cap-bounds} gives the selected cap means $h,\ell$,
the correction term $\varepsilon_n$, and the bound $E_n$ on the
absolute difference between the optimal one-shot distortion and the
Gaussian distortion for every $P\ge0$.

The additional thresholds ensure that the selected gap
$\Delta_n^{\mathrm{cap}}$ tends to zero as $n\to\infty$.
To see why, fix $k$. The pair $(t_{1,k},t_{2,k})$ is included once
$n\ge2^k$. Since $t_{1,k}<a$ and $t_{2,k}<b$, the convergence
$m_n(t)\to t$ in~\eqref{eq:cap-asymptotics-main} makes this pair
feasible for all sufficiently large $n$. The cap probability limit
in the same equation gives
\[
 Mv_n(t_{1,k})=\exp\!\bigl(n\delta_k+o(n)\bigr),\qquad
 MNv_n(t_{2,k})=\exp\!\bigl(n\delta_k+o(n)\bigr).
\]
Both products tend to infinity, so both correction terms
in~\eqref{eq:cap-finite-bound} vanish. The selected gap is at most
the gap for this particular pair. Hence
\[
 0\le\limsup_{n\to\infty}\Delta_n^{\mathrm{cap}}
 \le 2\bigl[ab-g(R-\delta_k)g(R+C-\delta_k)\bigr].
\]
Letting $k\to\infty$ gives $\delta_k\to0$, so the right-hand side
tends to zero. Theorem~\ref{thm:oneshot-uniform} gives the corresponding
convergence of the optimal one-shot distortion, uniformly over $P$,
for every sequence of alphabet sizes satisfying
\eqref{eq:oneshot-rate-scaling}.

We checked the values in panel~(b) by an independent calculation.
At each of the 14 dimensions, we recomputed the cap probability and
conditional mean at both selected thresholds by numerical integration
of the spherical coordinate density and its first moment. The
recomputed gaps agreed with the plotted values to within $10^{-10}$
in absolute value. We also repeated the threshold search with 2001
equally spaced points on each grid, keeping the additional thresholds
unchanged. Relative to the 501-point grids, the finer grids reduced
$E_n$ by less than $0.14\%$ at $n=64$ and $256$, and by less than
$2\%$ at $n=1024$.
\begin{table}[t]
 \caption{Selected cap conditional means and error bounds at $R=0.5$ and $C=0.25$ nats per coordinate. Here $\varepsilon_n$ is the correction term in the cap bound, and $E_n$ bounds the maximum absolute difference between the one-shot optimum and the Gaussian curve over $P\ge0$.}
 \label{tab:cap-bounds}
 \centering
 \input{numerics/data/cap_table}
\end{table}

\FloatBarrier

%% file: numerics/data/cap_table.tex
\begin{tabular}{rrrrr}
\toprule
$n$ & $h$ & $\ell$ & $\varepsilon_n$ & $E_n$\\
\midrule
64 & 0.68929 & 0.82917 & 0.05682 & 0.31529\\
256 & 0.76537 & 0.86552 & 0.01100 & 0.08765\\
1024 & 0.78599 & 0.87637 & 0.00162 & 0.02551\\
\bottomrule
\end{tabular}

%% file: sections/05_conclusion.tex
\section{Conclusion}\label{sec:conclusion}

Our analysis shows how source geometry shapes the coordination
of estimation and distribution matching under limited
communication and common randomness.
For the spherical source, this coordination can be understood
both through asymptotic performance limits and through finite
code constructions.
Comparing these regimes reveals where symmetry makes the two
objectives compatible and where the geometry of finite
partitions imposes additional restrictions.
The Gaussian comparison provides a complementary perspective:
despite its curved support and fixed norm, the spherical source
recovers the Gaussian tradeoff under appropriate scaling of
dimension and coding resources.
The sphere thus provides an explicit non-Gaussian benchmark
for understanding how geometric structure and coding resources
jointly determine perceptual compression performance.

A natural next step is to study sources supported on other
compact manifolds, particularly those with different global
topological structures.
Tori and real projective spaces offer structured extensions
with periodic and antipodal identifications, respectively.
The Klein bottle provides a further connection to image
statistics through its role in modeling the geometry of
natural-image patches~\cite{carlsson2008local}.
These examples would allow us to investigate how local geometry
and global identifications interact with finite communication,
common randomness, and distributional constraints.
Extending the analysis to nonuniform source distributions on
such manifolds would also bring these models closer to
image data.
The broader goal is to develop tractable models of
pristine-image distributions that inform both the fundamental
limits of perceptual compression and the design of practical
coding architectures.

%% file: appendices/oneshot_geometry_v2.tex
\section{Finite-Cardinality Quantization and Strictness}\label{app:oneshot-geometry}\label{app:strictness}

This appendix supplies the quantization facts and equality conditions used in Section~\ref{sec:oneshot}. We first prove attainment, both for ordinary quantization and for the full finite-cardinality coding problem. We then establish optimality of equal arcs on the circle and characterize optimal binary encoders on $\bS^2$. The binary equality conditions reduce the finite-seed strictness argument to the transport geometry of two antipodal pairs.

\subsection{Existence of Optimal Quantizers and Codes}

We first establish the codebook characterization of the quantization
parameters in~\eqref{eq:quantization-error}--\eqref{eq:quantization-correlation}
and prove that their optima are attained by a deterministic encoder.
We then establish the existence of an optimal one-shot code for finite
message and seed alphabets under the perception constraint.

Let
\[
 B_n:=\{x\in\R^n:\|x\|\le1\},
\]
and let $\Pi_{B_n}$ denote projection onto $B_n$.
For every $x\in\bS^{n-1}$ and $y\in\R^n$,
\begin{equation}\label{os:ball-projection}
 \|x-\Pi_{B_n}y\|^2\le\|x-y\|^2.
\end{equation}

For a codebook $c=(c_1,\ldots,c_m)\in B_n^m$, define
\[
 F(c):=
 \int\min_{1\le j\le m}\|x-c_j\|^2\,\mu_n(\dd x).
\]
We compare this objective with the distortion obtained by conditional-mean
reconstruction.

Consider any stochastic encoder with output
$J\in\{1,\ldots,m\}$.
For each label with positive probability, set
\[
 t_j:=\E[X\mid J=j].
\]
For an unused label, set $t_j=0$.
The latter choice has no effect on the random vector $t_J$, and
\[
 t_J=\E[X\mid J]\qquad\text{almost surely}.
\]
Moreover, for every label of positive probability,
\[
 \|t_j\|
 \le\E[\|X\|\mid J=j]=1,
\]
so all the points $t_j$ belong to $B_n$.
For each realization of $(X,J)$, the distance to the selected point
$t_J$ is at least the distance to the closest point in the same codebook.
Consequently,
\begin{align}
 \E\|X-\E[X\mid J]\|^2
 &=\E\|X-t_J\|^2 \notag\\
 &\ge F(t_1,\ldots,t_m)
 \ge\inf_{c\in B_n^m}F(c).
 \label{os:quantization-first-comparison}
\end{align}

Conversely, fix any codebook $c\in B_n^m$.
Define $j_c(x)$ to be the smallest index attaining
$\min_j\|x-c_j\|^2$, and set $J_c=j_c(X)$.
The sets $\{x:j_c(x)=j\}$ are Borel because they are determined by
finitely many comparisons of continuous distance functions.
Thus $J_c$ is a valid deterministic encoder.
By its definition,
\begin{equation}\label{os:nearest-neighbor-cost}
 \E\|X-c_{J_c}\|^2=F(c).
\end{equation}

The prescribed reproduction point $c_j$ need not equal the conditional
mean of the corresponding cell.
To compare the two reconstructions, set
$T_c=\E[X\mid J_c]$.
Since $T_c-c_{J_c}$ is a function of $J_c$ and
$\E[X-T_c\mid J_c]=0$, we have
\[
 \E[(X-T_c)^\top(T_c-c_{J_c})]=0.
\]
Expanding the squared norm in~\eqref{os:nearest-neighbor-cost} therefore
gives
\begin{equation}\label{os:quantization-centroid-decomposition}
 F(c)
 =\E\|X-T_c\|^2+\E\|T_c-c_{J_c}\|^2
 \ge\E\|X-T_c\|^2.
\end{equation}
Hence every codebook gives a deterministic encoder whose
conditional-mean distortion is no larger than the codebook objective.
Together with~\eqref{os:quantization-first-comparison}, this proves
\[
 \inf_{P_{J\mid X}:\,J\in\{1,\ldots,m\}}
 \E\|X-\E[X\mid J]\|^2
 =
 \inf_{c\in B_n^m}F(c).
\]
The same equality holds when the infimum on the left is restricted to
deterministic encoders.

We next verify that the codebook infimum is attained.
For $x\in\bS^{n-1}$ and $c_j,\widetilde c_j\in B_n$,
\[
 \bigl|\|x-c_j\|^2-\|x-\widetilde c_j\|^2\bigr|
 \le4\|c_j-\widetilde c_j\|.
\]
It follows that
\[
 |F(c)-F(\widetilde c)|
 \le4\max_{1\le j\le m}\|c_j-\widetilde c_j\|.
\]
Thus $F$ is continuous on the compact set $B_n^m$ and attains its
minimum. We have therefore obtained the representation
\begin{equation}\label{os:quantization-codebook}
 e_{n,m}
 =
 \min_{c_1,\ldots,c_m\in B_n}
 \int\min_{1\le j\le m}\|x-c_j\|^2\,\mu_n(\dd x).
\end{equation}

Let $c^*$ be a minimizing codebook, and let $J^*=j_{c^*}(X)$ be its
closest-point encoder.
The preceding comparisons yield
\[
 e_{n,m}
 \le\E\|X-\E[X\mid J^*]\|^2
 \le F(c^*)
 =e_{n,m}.
\]
Thus $J^*$ attains the minimum conditional-mean distortion.
Finally, for every encoder $J$,
\[
 \E\|X-\E[X\mid J]\|^2
 =\E\|X\|^2-\E\|\E[X\mid J]\|^2
 =1-\E\|\E[X\mid J]\|^2.
\]
Taking the infimum over $J$ proves~\eqref{os:maximal-mean-energy}.
The maximum conditional-mean energy is attained by the same
deterministic encoder $J^*$.

We now consider the one-shot coding problem with a perception
constraint.
Recall that $X\sim\mu_n$, the seed $K$ is uniform on
$\{1,\ldots,N\}$ and independent of $X$, and the message $J$ takes
values in $\{1,\ldots,M\}$.
Write
\[
 p_{j,k}(x):=\Pr(J=j\mid X=x,K=k),
 \qquad
 \beta_{j,k}:=P_{Y\mid J=j,K=k}.
\]
Here $p_{j,k}$ are measurable encoder probabilities satisfying
$p_{j,k}(x)\ge0$ and $\sum_jp_{j,k}(x)=1$, while
$\beta_{j,k}$ are probability measures on $\R^n$ specifying the
decoder.
The resulting joint law is
\begin{equation}\label{os:attainment-code-law}
 P_{X,J,K,Y}(\dd x,j,k,\dd y)
 =
 \frac1N\mu_n(\dd x)\,
 p_{j,k}(x)\,\beta_{j,k}(\dd y).
\end{equation}
In particular, $X$ and $Y$ are conditionally independent given $(J,K)$.
The operational quantity is
\begin{equation}\label{os:attainment-problem}
 D^{\mathrm{os}}_{n;M,N}(P)
 =
 \inf_{\{p_{j,k},\beta_{j,k}\}}
 \left\{
 \E\|X-Y\|^2:
 W_2^2(\mu_n,P_Y)\le P
 \right\},
\end{equation}
where the joint distribution in the objective and the constraint is
determined by~\eqref{os:attainment-code-law}.

\begin{lemma}[Existence of an optimal one-shot code]
\label{lem:oneshot-attainment}
For every $n\ge2$, finite positive integers $M,N$, and $P\ge0$,
the infimum defining $D^{\mathrm{os}}_{n;M,N}(P)$ is attained.
\end{lemma}

\begin{proof}
We first restrict the decoder output to a compact set.
Given any feasible code, replace $Y$ by
$\overline Y=\Pi_{B_n}Y$.
This is a deterministic operation at the decoder and therefore
produces another code of the form~\eqref{os:attainment-code-law}.
By~\eqref{os:ball-projection},
\[
 \E\|X-\overline Y\|^2\le\E\|X-Y\|^2.
\]
For any coupling $\pi$ of $\mu_n$ and $P_Y$, projecting its second
coordinate gives a coupling of $\mu_n$ and $P_{\overline Y}$.
Consequently,
\[
 W_2^2(\mu_n,P_{\overline Y})
 \le
 \int\|x-\Pi_{B_n}y\|^2\,\pi(\dd x,\dd y)
 \le
 \int\|x-y\|^2\,\pi(\dd x,\dd y).
\]
Taking the infimum over $\pi$ shows that projection also preserves
the perception constraint.
It therefore suffices to consider decoder measures
$\beta_{j,k}$ supported on $B_n$.

The feasible set is nonempty: take $J=1$ and let the decoder generate
an independent sample from $\mu_n$.
This code has perception cost zero and distortion $2$, so
\[
 0\le D^{\mathrm{os}}_{n;M,N}(P)\le2.
\]

To describe a code in a form suitable for taking limits, associate
with its encoder the finite measures
\begin{equation}\label{os:encoder-source-measures}
 \nu_{j,k}(A)
 :=
 \Pr(X\in A,J=j\mid K=k)
 =
 \int_A p_{j,k}(x)\,\mu_n(\dd x),
 \qquad A\subseteq\bS^{n-1}\ \text{Borel}.
\end{equation}
The measure $\nu_{j,k}$ records the source probability mass assigned
to label $j$ when the seed is $k$.
Its total mass is
\[
 \nu_{j,k}(\bS^{n-1})=\Pr(J=j\mid K=k),
\]
and the encoder probabilities sum to one precisely when
\[
 \sum_{j=1}^M\nu_{j,k}=\mu_n
 \qquad(1\le k\le N).
\]
In terms of these measures and the decoder distributions, the joint
law becomes
\begin{equation}\label{os:code-measure-factorization}
 P_{X,J,K,Y}(\dd x,j,k,\dd y)
 =
 \frac1N\nu_{j,k}(\dd x)\beta_{j,k}(\dd y).
\end{equation}
Its output marginal is therefore
\[
 P_Y
 =
 \frac1N\sum_{j=1}^M\sum_{k=1}^N
 \nu_{j,k}(\bS^{n-1})\,\beta_{j,k}.
\]
Thus the source and perception constraints take the form
\begin{equation}\label{os:compact-code-constraints}
 \begin{gathered}
 \sum_{j=1}^M\nu_{j,k}=\mu_n
 \qquad(1\le k\le N),\\
 W_2^2\!\left(
 \mu_n,\frac1N\sum_{j=1}^M\sum_{k=1}^N
 \nu_{j,k}(\bS^{n-1})\,\beta_{j,k}
 \right)\le P.
 \end{gathered}
\end{equation}
The corresponding distortion is
\begin{equation}\label{os:compact-code-objective}
 \frac1N\sum_{j=1}^M\sum_{k=1}^N
 \int\|x-y\|^2\,
 \nu_{j,k}(\dd x)\beta_{j,k}(\dd y).
\end{equation}

Conversely, suppose that nonnegative measures $\nu_{j,k}$ on
$\bS^{n-1}$ and probability measures $\beta_{j,k}$ on $B_n$
satisfy~\eqref{os:compact-code-constraints}.
For every $j,k$ and every Borel set $A$,
\[
 0\le\nu_{j,k}(A)
 \le\sum_{i=1}^M\nu_{i,k}(A)
 =\mu_n(A).
\]
Hence $\nu_{j,k}$ has a Radon--Nikodym derivative with respect to
$\mu_n$. Define
\[
 p_{j,k}(x):=\frac{\dd\nu_{j,k}}{\dd\mu_n}(x).
\]
These derivatives satisfy
\[
 0\le p_{j,k}(x)\le1,
 \qquad
 \sum_{j=1}^Mp_{j,k}(x)=1
\]
for $\mu_n$-almost every $x$.
Since there are finitely many indices, a common null set can be
chosen for all these identities.
On that set, define $p_{1,k}=1$ and $p_{j,k}=0$ for $j>1$.

We can now construct a code by drawing $X\sim\mu_n$ and an independent
uniform seed $K$, selecting $J=j$ with probability $p_{j,K}(X)$,
and drawing $Y$ from $\beta_{j,K}$.
Its joint law is~\eqref{os:code-measure-factorization}, and its
distortion is~\eqref{os:compact-code-objective}.
Thus every array satisfying~\eqref{os:compact-code-constraints}
defines a feasible code.

Choose a sequence of feasible codes with distortions $d_\ell$
converging to $D^{\mathrm{os}}_{n;M,N}(P)$.
By the projection argument, their decoder distributions can be
taken to be supported on $B_n$.
Let
\[
 \bigl\{\nu_{j,k}^{(\ell)},\beta_{j,k}^{(\ell)}\bigr\}_{j,k}
\]
be the corresponding measures.
Each $\nu_{j,k}^{(\ell)}$ has total mass at most one on the compact
sphere, and each $\beta_{j,k}^{(\ell)}$ is a probability measure on
the compact ball.
These two classes of measures are compact in the weak topology.
Since the number of pairs $(j,k)$ is finite, a common subsequence
can be chosen such that
\[
 \nu_{j,k}^{(\ell)}\rightharpoonup\nu_{j,k},
 \qquad
 \beta_{j,k}^{(\ell)}\rightharpoonup\beta_{j,k}
 \qquad\text{for every }j,k,
\]
where $\rightharpoonup$ denotes the weak convergence of finite measures.
The source identities pass to the limit.
Indeed, for every continuous function $f$ on $\bS^{n-1}$ and every
$k$,
\[
 \sum_{j=1}^M\int f\,\dd\nu_{j,k}
 =
 \lim_{\ell\to\infty}
 \sum_{j=1}^M\int f\,\dd\nu_{j,k}^{(\ell)}
 =
 \int f\,\dd\mu_n.
\]
It follows that $\sum_j\nu_{j,k}=\mu_n$.
Moreover, weak convergence implies convergence of the total masses,
because the constant function $1$ is continuous.
Therefore the output distributions satisfy
\[
 \rho_\ell
 :=
 \frac1N\sum_{j,k}
 \nu_{j,k}^{(\ell)}(\bS^{n-1})\,
 \beta_{j,k}^{(\ell)}
 \rightharpoonup
 \frac1N\sum_{j,k}
 \nu_{j,k}(\bS^{n-1})\,\beta_{j,k}
 =:\rho.
\]

To verify the perception constraint for $\rho$, choose a coupling
$\pi_\ell$ of $\mu_n$ and $\rho_\ell$ such that
\[
 \int\|x-y\|^2\,\pi_\ell(\dd x,\dd y)
 \le P+\frac1\ell.
\]
Such a coupling exists because the $\ell$th code is feasible.
All these couplings are supported on the compact set
$\bS^{n-1}\times B_n$.
Passing to a further subsequence, we have
$\pi_\ell\rightharpoonup\pi$, where $\pi$ has marginals $\mu_n$ and
$\rho$.
The squared distance is continuous and bounded on this set, so
\[
 W_2^2(\mu_n,\rho)
 \le
 \int\|x-y\|^2\,\pi(\dd x,\dd y)
 =
 \lim_{\ell\to\infty}
 \int\|x-y\|^2\,\pi_\ell(\dd x,\dd y)
 \le P.
\]
Hence the limiting arrays satisfy all the constraints
in~\eqref{os:compact-code-constraints} and define a feasible code.

It remains to identify the distortion of this limiting code.
For each pair $(j,k)$, the quadratic cost can be written as
\begin{align*}
 \int\|x-y\|^2\,\nu_{j,k}(\dd x)\beta_{j,k}(\dd y)
 =
 \nu_{j,k}(\bS^{n-1})
 \left(1+\int\|y\|^2\,\beta_{j,k}(\dd y)\right)
 -2\left(\int x\,\nu_{j,k}(\dd x)\right)^\top
   \left(\int y\,\beta_{j,k}(\dd y)\right).
\end{align*}
Every term on the right is continuous under the weak convergences
above, since the coordinate functions and the squared norm are
continuous and bounded on the relevant compact sets.
Summing over the finitely many pairs $(j,k)$ shows that the
distortion in~\eqref{os:compact-code-objective} converges to that of
the limiting code.
Its distortion is therefore
\[
 \lim_{\ell\to\infty}d_\ell
 =
 D^{\mathrm{os}}_{n;M,N}(P),
\]
which proves attainment.
\end{proof}

Lemma~\ref{lem:oneshot-attainment} will be used in the proof of
Proposition~\ref{prop:strictness}, where the equality conditions for
the converse bound are applied to an optimal code.

\subsection{Optimal Quantization of the Circle}

Rosenblatt and Roychowdhury~\cite{rosenblatt2023uniform} obtained
the squared-error quantization formula $e_{2,m}=1-c_m^2$ for the uniform
circle. We give a direct proof of the equivalent identity
$\gamma_{2,m}=c_m$ by bounding the conditional-mean energy of every
stochastic encoder and constructing an equal-arc encoder that attains the bound.

\begin{lemma}[Circle quantization]\label{lem:circle-quantization}
For every positive integer $m$, $\gamma_{2,m}=c_m$.
\end{lemma}

\begin{proof}
For $m=1$, every encoder has a single output almost surely. Its
conditional mean is $\E[X]=0$, and hence
$\gamma_{2,1}=0=c_1$. We therefore assume $m\ge2$ below.

\textbf{Step 1: An upper bound for every stochastic encoder.}
Let $X=(\cos\Theta,\sin\Theta)$, where $\Theta$ is uniform on an
interval of length $2\pi$. Consider an arbitrary stochastic encoder with
at most $m$ labels. By adding labels of probability zero if necessary, we
may take its output alphabet to be $\{1,\ldots,m\}$. Define
\[
 w_j(\theta):=\Pr(J=j\mid\Theta=\theta),\qquad
 p_j:=\Pr(J=j),\qquad
 m_j:=\E[X\mathbf1_{\{J=j\}}].
\]
The encoder probabilities satisfy $0\le w_j\le1$ and
$\sum_jw_j=1$ almost everywhere. In particular,
\[
 p_j=\E[w_j(\Theta)],\qquad
 m_j=\E[Xw_j(\Theta)],\qquad
 \sum_{j=1}^mp_j=1.
\]

Fix a unit vector $v$ and a measurable weight $w$ with $0\le w\le1$ and
$\E[w(\Theta)]=p$. Let $A$ be the arc centered in direction $v$ with
angular width $2\pi p$. Then $\Pr(X\in A)=p$ and, up to boundary
points,
\[
 v^\top X\ge\cos(\pi p)\quad\text{on }A,
 \qquad
 v^\top X\le\cos(\pi p)\quad\text{on }A^c.
\]
On $A$ we have $w-1\le0$, whereas on $A^c$ we have $w\ge0$.
Consequently,
\[
 \bigl(v^\top X-\cos(\pi p)\bigr)
 \bigl(w(\Theta)-\mathbf1_A\bigr)\le0
 \qquad\text{almost surely}.
\]
Since $\E[w(\Theta)-\mathbf1_A]=0$, taking expectations removes the
constant term. Choosing the angular origin in direction $v$ gives
\[
 \E[(v^\top X)w(\Theta)]
 \le\E[(v^\top X)\mathbf1_A]
 =\frac1{2\pi}\int_{-\pi p}^{\pi p}\cos\theta\,\dd\theta
 =\frac{\sin(\pi p)}{\pi}.
\]
Applying this inequality to $w_j$ and maximizing $v^\top m_j$ over unit
vectors $v$ yields
\begin{equation}\label{os:circle-cell-mean}
 \|m_j\|\le\frac{\sin(\pi p_j)}{\pi}.
\end{equation}
For $p_j>0$, the conditional mean given $J=j$ is $m_j/p_j$. If
$p_j=0$, then $m_j=0$ and that label contributes nothing to the energy.
Therefore
\begin{equation}\label{os:circle-energy}
 \E\|\E[X\mid J]\|^2
 =\sum_{j:p_j>0}\frac{\|m_j\|^2}{p_j}
 \le\frac1{\pi^2}\sum_{j=1}^m f(p_j),
 \qquad
 f(p):=\frac{\sin^2(\pi p)}{p}\ (p>0),\quad f(0):=0.
\end{equation}
It remains to bound the sum for arbitrary cell probabilities.

Suppose first that $m=2$. Write $p_1=p$ and $p_2=1-p$. For
$0<p<1$,
\[
 f(p)+f(1-p)
 =\frac{\sin^2(\pi p)}{p(1-p)}.
\]
To bound the numerator, let $t=|p-1/2|$. Concavity of $\sin(\pi t)$ on $[0, 1/2]$ places its graph above the chord joining its endpoints, so $\sin(\pi t)\ge2t$, and
\[
 \sin^2(\pi p)=\cos^2(\pi t)
 \le1-4t^2=4p(1-p).
\]
It follows that $f(p)+f(1-p)\le4$ for $0<p<1$. At $p=0$ or $p=1$,
the sum is zero, so the same bound holds at the endpoints.

Now suppose that $m\ge3$. We seek an affine upper bound on $f$ that is
tight at the equal cell mass $1/m$. For $0<p\le1/2$, differentiation
gives
\[
 f''(p)=\frac{2H(\pi p)}{p^3},\qquad
 H(t):=t^2\cos(2t)-t\sin(2t)+\sin^2t.
\]
Here $H(0)=0$ and $H'(t)=-2t^2\sin(2t)\le0$ on $[0,\pi/2]$.
Thus $f''(p)\le0$ on $(0,1/2]$. Since $f$ is continuous at zero,
it is concave on $[0,1/2]$. Its derivative is nonincreasing on this
interval, and $1/m\le1/3$ implies
\[
 f'(1/m)\ge f'(1/3)
 =\frac{3\pi\sqrt3}{2}-\frac{27}{4}>0.
\]
Let
\[
 L(p):=f(1/m)+f'(1/m)(p-1/m)
\]
be the tangent line at $1/m$. Concavity gives $f(p)\le L(p)$ for
$0\le p\le1/2$. For $1/2<p\le1$, the same bound follows from
\[
 f(p)\le f(1-p)\le L(1-p)\le L(p).
\]
For $1/2 < p < 1$, the fractions $f(p)$ and $f(1-p)$ have the same numerator, and $p > 1-p$ gives $f(p) \le f(1-p)$. At $p = 1$, both values are zero. Since $1- p \in [0,1/2]$, concavity gives $f(1-p) \le L(1-p)$, and the positive slope of $L$ gives $L(1-p) \le L(p)$. This proves $f(p) \le L(p)$ on $[0,1]$. Summing this bound and using
$\sum_jp_j=1$ gives
\[
 \sum_{j=1}^mf(p_j)
 \le\sum_{j=1}^mL(p_j)
 =mf(1/m)=m^2\sin^2(\pi/m).
\]
The same conclusion holds for $m=2$ by the preceding bound, since
$m^2\sin^2(\pi/m)=4$ in that case. By~\eqref{os:circle-energy}, every
stochastic encoder with at most $m$ labels therefore satisfies
\[
 \E\|\E[X\mid J]\|^2
 \le\frac{m^2\sin^2(\pi/m)}{\pi^2}=c_m^2.
\]
Taking the maximum over such encoders in~\eqref{os:maximal-mean-energy}
proves $\gamma_{2,m}^2\le c_m^2$.

\textbf{Step 2: An equal-arc encoder attains the bound.}
Partition the circle into $m$ equal arcs and let $J$ be the index of the
arc containing $X$. Each arc has probability $1/m$. If $u_j$ is the
unit vector in the direction of the center of arc $j$, then
\eqref{eq:circle-coefficient} gives
\[
 \E[X\mid J=j]=c_m u_j,\qquad j=1,\ldots,m.
\]
Consequently, the conditional-mean energy of this deterministic encoder
is
\[
 \E\|\E[X\mid J]\|^2
 =\sum_{j=1}^m\frac1m\|c_mu_j\|^2=c_m^2.
\]
Since $\gamma_{2,m}^2$ is the maximum energy over all encoders with at
most $m$ labels, this construction proves the reverse inequality
$\gamma_{2,m}^2\ge c_m^2$. Combining the two inequalities and using
$\gamma_{2,m},c_m\ge0$ gives $\gamma_{2,m}=c_m$.
\end{proof}

\subsection{Binary Quantization on \texorpdfstring{$\bS^2$}{S2}}\label{app:binary-sphere}

The following lemma supplies the quantization identity used in~\eqref{eq:sphere-binary-nocr}--\eqref{eq:sphere-binary-unlimited} and the equality conditions needed for Proposition~\ref{prop:strictness}.

\begin{lemma}[Binary quantization on $\bS^2$]\label{lem:binary-sphere}
Let $X\sim\mu_3$, and let $J$ take at most two values. Then
\[
 \E\|\E[X\mid J]\|^2\le\frac14.
\]
Equality holds if and only if, up to relabeling, there is a unit vector $u$ such that
\[
 \Pr(J=1\mid X)=\mathbf1_{\{u^\top X\ge0\}}
 \quad\text{almost surely}.
\]
The two conditional means are then $\pm u/2$. Consequently, $\gamma_{3,2}=1/2$ and $e_{3,2}=3/4$.
\end{lemma}

\begin{proof}
We first bound the energy for an arbitrary stochastic binary encoder, then show that a hemisphere encoder attains the bound, and finally characterize equality.

\noindent\textbf{Step 1: Upper bound for an arbitrary encoder.}
Write
\[
 p=\Pr(J=1),\qquad m=\E[X\mathbf1_{\{J=1\}}].
\]
If $p=0$ or $p=1$, then $J$ is almost surely constant and $\E[X\mid J]=\E[X]=0$. We therefore assume $0<p<1$ for the calculation below.

Suppose that $m\ne0$, and let $u=m/\|m\|$, $Z=u^\top X$, and $w(x)=\Pr(J=1\mid X=x)$. Rotational invariance and~\eqref{cap:coordinate-density} with $n=3$ show that $Z$ is uniform on $[-1,1]$. Consequently, the cap $\{Z\ge t\}$ with $t=1-2p$ has probability $p$. For $Z\ge t$ we have $w(X)-1\le0$, while for $Z<t$ we have $w(X)\ge0$. Hence
\[
 (Z-t)\bigl(w(X)-\mathbf1_{\{Z\ge t\}}\bigr)\le0
\]
almost surely. Both weights have expectation $p$, so the terms involving $t$ cancel upon integration. Using $u^\top m=\|m\|$ gives
\begin{equation}\label{str:binary-cell-mean}
 \|m\|=\E[Zw(X)]
 \le\frac12\int_{1-2p}^1z\,\dd z=p(1-p).
\end{equation}
The bound also holds for $m = 0$. Since $\E[X] = 0$, the two cells have unnormalized means $m$ and $-m$ and conditional means $m /p$ and $-m/(1-p)$. Averaging the squared norms with weights $p$ and $1-p$ and applying \eqref{str:binary-cell-mean} gives
\begin{equation}\label{str:binary-energy}
 \E\|\E[X\mid J]\|^2
 =\frac{\|m\|^2}{p(1-p)}
 \le p(1-p)\le\frac14.
\end{equation}
For $p=0$ or $p=1$, the energy is zero, as noted above. Hence the upper bound $1/4$ holds for every stochastic binary encoder, including these endpoint cases.

\noindent\textbf{Step 2: Attainment by a hemisphere encoder.}
Fix a unit vector $u$ and let $J$ indicate which of the two hemispheres $\{u^\top X\ge0\}$ and $\{u^\top X<0\}$ contains $X$. Each hemisphere has probability $1/2$. Rotational symmetry about $u$ makes its conditional mean parallel to $u$. Conditional on $u^\top X\ge0$, the projection is uniform on $[0,1]$; on the opposite hemisphere it is uniform on $[-1,0]$. The two conditional means are therefore $\pm u/2$. Their weighted squared norms sum to $1/4$, so the upper bound is attained. It follows from the definitions and~\eqref{os:maximal-mean-energy} that $\gamma_{3,2}=1/2$ and $e_{3,2}=3/4$.

\noindent\textbf{Step 3: Equality conditions.}
Suppose the encoder attains conditional-mean energy $1/4$. Then $0<p<1$ and $m\ne0$, and equality in~\eqref{str:binary-energy} requires both $p(1-p)=1/4$ and equality in~\eqref{str:binary-cell-mean}. The first condition gives $p=1/2$ and hence $t=0$. The integrand $(Z-t)(w(X)-\mathbf1_{\{Z\ge t\}})$ is nonpositive, and equality in~\eqref{str:binary-cell-mean} makes its expectation zero. It must therefore vanish almost surely. As $\Pr(Z=t)=0$, this forces $w(X)=\mathbf1_{\{Z\ge t\}}$ almost surely. The encoder is thus a hemisphere encoder, up to relabeling, and has the conditional means found in Step 2. Conversely, Step 2 shows that every such hemisphere encoder attains equality.
\end{proof}

Equation~\eqref{eq:sphere-binary-nocr} now follows from Corollary~\ref{cor:oneshot-nocr} with $e_{3,2}=3/4$. For~\eqref{eq:sphere-binary-unlimited}, the hemisphere quantizer satisfies the common-radius hypothesis of Proposition~\ref{prop:constant-radius} with $a=1/2$, giving the stated formula with unrestricted common randomness.

The same cap estimate gives an upper bound for any number $m\ge 2$ of labels on $\bS^2$. Let $p_j=\Pr(J=j)$ and $r_j=\E[X\mathbf1_{\{J=j\}}]$ for $j=1,\ldots,m$, allowing unused labels. Apply~\eqref{str:binary-cell-mean} to the binary encoder $\mathbf1_{\{J=j\}}$ for each $0<p_j<1$. This gives $\|r_j\|\le p_j(1-p_j)$, which also holds at $p_j=0,1$ since $r_j=0$ there. Thus, with $f(p)=p(1-p)^2$,
\[
 \E\|\E[X\mid J]\|^2
 =\sum_{j:p_j>0}\frac{\|r_j\|^2}{p_j}
 \le\sum_{j=1}^m f(p_j).
\]
To bound the sum, set $a=1/m$. For $0\le p\le1$,
\[
 f(p)-f(a)-f'(a)(p-a)
 =(p-a)^2(p+2a-2)\le0
\]
since $a\le1/2$. Summing at $p=p_j$ cancels the linear term, since $\sum_j p_j=ma=1$. Consequently the energy is at most $mf(a)=(1-1/m)^2$. Maximizing over encoders gives $\gamma_{3,m}\le1-1/m$, and in particular $\gamma_{3,4}\le3/4$.

\subsection{A Strict Gap and an Exact Threshold on \texorpdfstring{$\bS^2$}{S2}}\label{os:strictness-proof}

\begin{proof}[Proof of Proposition~\ref{prop:strictness}]
We first identify the conditional-mean laws forced by optimal binary estimation and bound their transport correlation. A four-cell quantizer then shows that this restriction prevents equality in the converse at perfect perception. Finally, we use the same correlation bound and an explicit orthogonal construction to determine the threshold for distortion $3/4$ and the achievable curve.

\noindent\textbf{Step 1: Conditional-mean laws and their transport correlation.}
For a binary encoder with a uniform seed $K \in \{1,2\}$ independent of $X \sim \mu_3$, let $J$ denote its message, $T = \E[X\mid J,K]$, and $q = (\E\norm{T}^2)^{1/2}$. Since the conditional source law is $\mu_3$ for each seed value, we can apply Lemma \ref{lem:binary-sphere} to each of the two encoders and average over $K$ to obtain
\[
 q^2=\frac12\sum_{k=1}^2\E[\|T\|^2\mid K=k]\le\frac14.
\]
Thus $q\le1/2$. If $q=1/2$, both terms in this average must equal $1/4$. The equality characterization in the lemma then gives a hemisphere partition for each seed, with respective axes $u,v$. Conditional on either seed, the two messages have probability $1/2$ and their conditional means are the opposite half-unit vectors on that axis. Consequently,
\[
 P_T=\frac14\bigl(\delta_{u/2}+\delta_{-u/2}
                         +\delta_{v/2}+\delta_{-v/2}\bigr).
\]
Each label pair has probability $1/4$; coincident conditional-mean locations are included by combining their point masses.

To bound the transport correlation of this law with $\mu_3$, choose orthonormal vectors $e,f$ and numbers $c,s\ge0$ such that
\[
 u=ce+sf,\qquad v=ce-sf,\qquad c^2+s^2=1.
\]
Take $c=\|u+v\|/2$ and $s=\|u-v\|/2$, with $e$ and $f$ along the corresponding nonzero vectors. These vectors are orthogonal because $\|u\|=\|v\|$; if one is zero, complete the orthonormal pair arbitrarily. The identity $\max\{|a+b|,|a-b|\}=|a|+|b|$ then gives, for $Z\sim\mu_3$,
\begin{align}
 \E\max\{|u^\top Z|,|v^\top Z|\}
 &=c\E|e^\top Z|+s\E|f^\top Z|\notag\\
 &=\frac{c+s}{2}\le\frac1{\sqrt2}.
 \label{str:antipodal-correlation}
\end{align}
Here $\E|e^\top Z|=\E|f^\top Z|=1/2$, because each coordinate projection is uniform on $[-1,1]$. Also, $(c+s)^2\le2(c^2+s^2)=2$, with equality precisely when $c=s=1/\sqrt2$. Since $u^\top v=c^2-s^2$, this equality condition is equivalent to $u^\top v=0$. Moreover, every point in the support of $P_T$ satisfies the pointwise bound
$T^\top Z\le\tfrac12\max\{|u^\top Z|,|v^\top Z|\}$.
Consequently, if $q=1/2$, every coupling of the corresponding $T$ and a uniform sphere point $Z$ satisfies
\begin{equation}\label{str:transport-obstruction}
 \E[T^\top Z]
 \le\frac12\E\max\{|u^\top Z|,|v^\top Z|\}
 \le\frac1{2\sqrt2}.
\end{equation}

\noindent\textbf{Step 2: A four-cell quantizer with $b>1/\sqrt2$.}
We show that a regular tetrahedral quantizer attains conditional-mean energy greater than $1/2$, which gives $b=\gamma_{3,4}>1/\sqrt2$. Choose unit regular-tetrahedron vertices $v_1,\ldots,v_4$ satisfying
\[
 v_i^\top v_j=-\frac13\quad(i\ne j),\qquad
 \sum_{i=1}^4v_i=0,
\]
and define their spherical Voronoi cells by
\[
 A_i=\{x\in \bS^2:v_i^\top x\ge v_j^\top x\text{ for all }j\}.
\]
Fig.~\ref{fig:tetrahedral-geometry} illustrates the codebook and one of these cells.

\begin{figure}[htbp]
 \centering
 \includegraphics[width=0.92\linewidth]{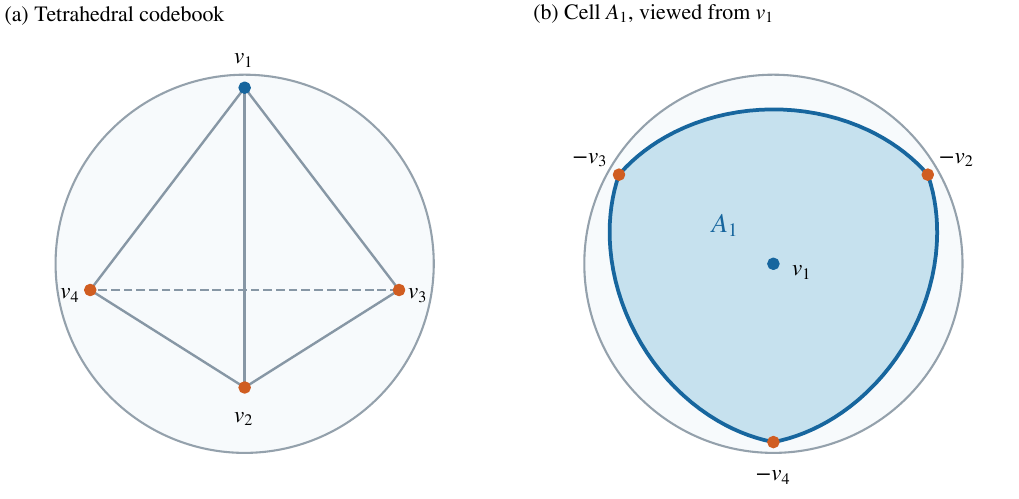}
 \caption{The tetrahedral codebook and one spherical Voronoi cell, shown in orthographic projection. (a) The four codepoints and their Euclidean chords. (b) The cell $A_1$, viewed along $v_1$; its vertices are $-v_2,-v_3,-v_4$, and its sides are arcs of great circles.}
 \label{fig:tetrahedral-geometry}
\end{figure}

The boundaries have surface measure zero and may be assigned by any fixed tie-breaking rule. Tetrahedral symmetry makes the four cells congruent. Since they partition a sphere of area $4\pi$ up to their boundaries, each has area $\pi$. Rotation by $2\pi/3$ about $v_i$ preserves $A_i$, which forces its conditional mean to lie along $v_i$.

The three vertices of $A_i$ are $-v_j$, $j\ne i$. Indeed, at $-v_j$ the three inner products with $v_k$, $k\ne j$, are equal to $1/3$, while the inner product with $v_j$ is $-1$. Thus $-v_j$ belongs to $A_i$ and lies on two of its boundary great circles. Conversely, the intersection of any two such boundary circles consists of a pair $\{v_j,-v_j\}$, and the inequalities defining $A_i$ select $-v_j$. The vertices have pairwise inner products $-1/3$, so each great-circle side has length
\[
 \theta=\arccos(-1/3).
\]
Set $L_0=\|v_i-v_j\|=\sqrt{8/3}$. We use the vector-area identity
\begin{equation}\label{str:vector-area}
 \int_{A_i}x\,\dd S=\frac12\oint_{\partial A_i}x\times\dd x.
\end{equation}
Here the boundary is oriented positively with respect to the outward normal of the sphere. More explicitly, if $x(s)$ is a piecewise smooth arc-length parametrization of $\partial A_i$ in this orientation, then
\[
 \oint_{\partial A_i}x\times\dd x
 :=\int_0^{3\theta}x(s)\times x'(s)\,\dd s.
\]
To prove~\eqref{str:vector-area}, fix $a\in\R^3$ and apply Stokes' theorem to the vector field $F(y)=a\times y$. Its curl is $2a$, and the outward unit normal to $\bS^2$ at $x$ is $x$. The scalar triple-product identity therefore gives
\[
 2a^\top\int_{A_i}x\,\dd S
 =\int_0^{3\theta}(a\times x(s))^\top x'(s)\,\dd s
 =a^\top\oint_{\partial A_i}x\times\dd x.
\]
Since this holds for every $a$, it proves~\eqref{str:vector-area}.

Let $x(s)$ be a positively oriented arc-length parametrization of the
side shared by $A_i$ and $A_j$, with $0\le s\le\theta$. Along this
side, the two codepoints have the same inner product with $x(s)$, so
\[
 (v_i-v_j)^\top x(s)=0.
\]
Since $x(s)$ is the outward unit normal to the sphere at $x(s)$,
this identity places $v_i-v_j$ in the tangent plane to the sphere.
Differentiating along the side gives
\[
 (v_i-v_j)^\top x'(s)=0,\qquad 0<s<\theta,
\]
so $v_i-v_j$ is also perpendicular to the tangent to the side.
Moreover, $A_i$ lies on the side of the separating plane where
$(v_i-v_j)^\top x\ge0$. Thus $(v_i-v_j)/L_0$ is the inward unit
conormal along this edge.

With the positive boundary orientation, $A_i$ lies to the left as
the edge is traversed with the sphere's outward normal pointing up.
Hence $x(s)\times x'(s)$ points into $A_i$. Both $x(s)$ and $x'(s)$
are unit vectors and they are perpendicular, so their cross product
is precisely the inward unit conormal. The contribution of this edge
to the boundary integral is therefore
\[
 \int_0^\theta x(s)\times x'(s)\,\dd s
 =\int_0^\theta \frac{v_i-v_j}{L_0}\,\dd s
 =\frac{\theta}{L_0}(v_i-v_j).
\]
Summing over the three edges in~\eqref{str:vector-area} and using
$\sum_{j\ne i}v_j=-v_i$ and $\operatorname{area}(A_i)=\pi$, we obtain
\begin{align}
 \int_{A_i}x\,\dd S
 &=\frac\theta{2L_0}\sum_{j\ne i}(v_i-v_j)
   =\frac{2\theta}{L_0}v_i,\notag\\
 \E[X\mid X\in A_i]
 &= \frac{\int_{A_i} x \dd S}{\mathrm{Area}(A_i)} = \frac{2 \theta}{\pi L_0} v_i:= a_{\mathrm{tet}}v_i,
 \qquad
 a_{\mathrm{tet}}=
 \frac{\sqrt6}{2\pi}\arccos(-1/3).
 \label{str:tetrahedral-centroid}
\end{align}
All four conditional means have norm $a_{\mathrm{tet}}$, so this quantizer has mean energy $a_{\mathrm{tet}}^2$ and yields $b=\gamma_{3,4}\ge a_{\mathrm{tet}}$. The identity $\cos(3\pi/5)=(1-\sqrt5)/4>-1/3$, together with the strict decrease of cosine on $[0,\pi]$, gives $\theta>3\pi/5$. Hence
\begin{equation}\label{str:tetrahedral-separation}
 b\ge a_{\mathrm{tet}}
 >\frac{3\sqrt6}{10}>\frac1{\sqrt2}.
\end{equation}

\noindent\textbf{Step 3: Strictness at perfect perception.}
At perfect perception, $Y$ has the same law $\mu_3$ as the source, so the quantization and transport bounds both apply to $Y$. Conditional independence in the code factorization gives $\E[X\mid J,K,Y]=T$, and thus $\E[X^\top Y]=\E[T^\top Y]$. The joint law of $(Y,T)$ defines a stochastic quantizer of $Y$ with at most four labels, since $T$ takes at most four values. Applying~\eqref{os:maximal-mean-energy} to this quantizer gives
\[
 \E\|\E[Y\mid T]\|^2\le b^2.
\]
Conditioning on $T$ and applying Cauchy--Schwarz now yields
\[
 \E[T^\top Y]
 =\E[T^\top\E[Y\mid T]]
 \le\bigl(\E\|T\|^2\bigr)^{1/2}
       \bigl(\E\|\E[Y\mid T]\|^2\bigr)^{1/2}
 \le qb.
\]
Since both $X$ and $Y$ lie on the unit sphere and $q\le1/2$, it follows that
\begin{equation}\label{str:perfect-converse}
 \E\|X-Y\|^2
 =2-2\E[T^\top Y]
 \ge2-2qb\ge2-b.
\end{equation}
If equality held at $2-b$, then $b>0$ would force $q=1/2$. Equations~\eqref{str:transport-obstruction} and~\eqref{str:tetrahedral-separation} would then imply
\[
 \E\|X-Y\|^2
 \ge2-\frac1{\sqrt2}>2-b,
\]
a contradiction. Lemma~\ref{lem:oneshot-attainment} supplies a minimizing code at $P=0$. Its distortion must therefore be strictly greater than $2-b$, proving~\eqref{eq:strictness-gap}.

\noindent\textbf{Step 4: The distortion floor and necessity of $P\ge P_*$.}
We now determine which perception budgets permit distortion $3/4$ in~\eqref{eq:strict-threshold-iff}. For every feasible code, the identity $\E[X-T\mid J,K,Y]=0$ gives
\begin{equation}\label{str:distortion-floor}
 \E\|X-Y\|^2
 =1-q^2+\E\|T-Y\|^2\ge\frac34.
\end{equation}
The excess over $3/4$ is the sum of the nonnegative terms $1/4-q^2$ and $\E\|T-Y\|^2$. If the optimum equals $3/4$, attainment thus forces $q=1/2$ and $Y=T$ almost surely. The law of $T$ has the antipodal-pair form established above, with $\E\|T\|^2=1/4$. Expanding the transport cost in any coupling of $T$ and a uniform sphere point, and then applying~\eqref{str:transport-obstruction}, gives
\[
 W_2^2(\mu_3,P_T)
 \ge1+\frac14-\frac1{\sqrt2}=P_*.
\]
Thus $P\ge P_*$ is necessary for equality in~\eqref{eq:strict-threshold-iff}.

\noindent\textbf{Step 5: An orthogonal construction attaining the threshold.}
For achievability, choose orthogonal unit vectors $e_1,e_2$. For seed $K=k$, encode the sign of $e_k^\top X$ and reconstruct
\begin{equation}\label{str:orthogonal-encoder}
 T=\frac12\operatorname{sgn}(e_K^\top X)e_K.
\end{equation}
This representation has conditional-mean energy $1/4$ and estimation error $3/4$. Its law is uniform on $\{\pm e_1/2,\pm e_2/2\}$.

To compute the transport cost, draw $U\sim\mu_3$ and assign it to the closest of the four points. If $i(U) \in \{1,2\}$ maximizes
$|e_i^\top U|$, the selected point is 
\[
 V=\frac12\operatorname{sgn}(e_{i(U)}^\top U)e_{i(U)}.
\]
Fig.~\ref{fig:orthogonal-coupling} shows the assignment regions of this transport coupling.

\begin{figure}[htbp]
 \centering
 \includegraphics[width=0.62\linewidth]{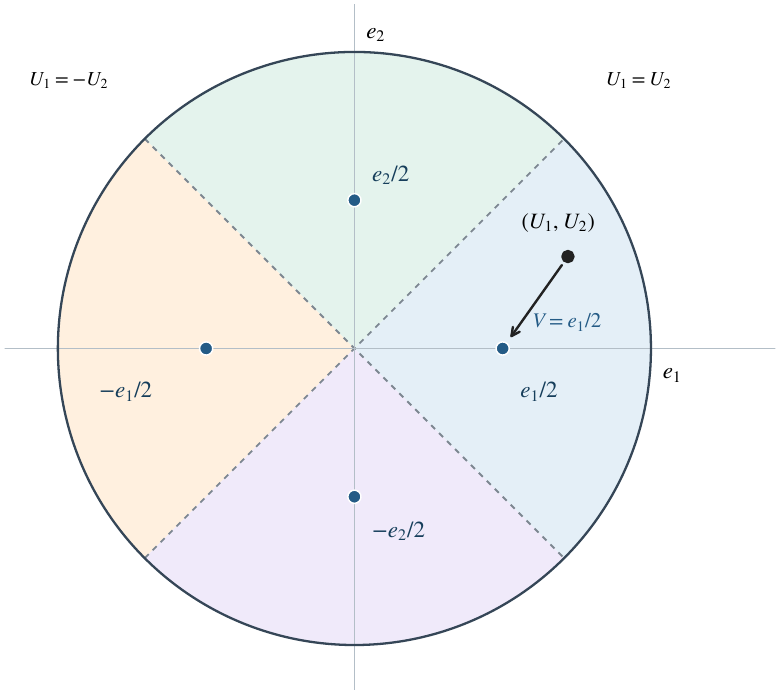}
 \caption{The coupling from $U\sim\mu_3$ to the four points $\{\pm e_1/2,\pm e_2/2\}$. The disk shows the orthogonal projection of $U$ onto $\operatorname{span}\{e_1,e_2\}$, with $U_i=e_i^\top U$. The dashed lines mark ties $|U_1|=|U_2|$; each colored region is assigned to the point indicated on its axis. The arrow shows one example of $U\mapsto V$. The projected density increases with distance from the origin. Coordinate sign changes and interchange of the two axes give each region probability $1/4$.}
 \label{fig:orthogonal-coupling}
\end{figure}

The tie set is contained in the two great circles $(e_1-e_2)^\top U=0$ and $(e_1+e_2)^\top U=0$, so it has measure zero. Coordinate sign changes and interchange of the two axes preserve $\mu_3$ and permute the four assignment regions. Each target point consequently has probability $1/4$, and $P_V=P_T$. Thus $(U,V)$ is a transport coupling with the required marginals. For these orthogonal axes, equality holds in~\eqref{str:antipodal-correlation}, giving
\[
 \E\max\{|e_1^\top U|,|e_2^\top U|\}=\frac1{\sqrt2}.
\]
Its inner product satisfies $2U^\top V=\max\{|e_1^\top U|,|e_2^\top U|\}$, so the resulting squared cost is
\[
 \E\|U-V\|^2
 =\frac54-\E\max\{|e_1^\top U|,|e_2^\top U|\}=P_*.
\]
Together with the transport lower bound, this proves $W_2^2(\mu_3,P_T)=P_*$. Taking $Y=T$ attains distortion $3/4$ for every $P\ge P_*$, completing~\eqref{eq:strict-threshold-iff}.

It remains to obtain the achievable curve for an arbitrary $P\ge0$. Let $Q(\dd u\mid t)$ be a conditional distribution of $U$ given $V=t$ under the coupling just constructed. Given the encoder's labels $(J,K)$, the decoder computes $T$ from \eqref{str:orthogonal-encoder} and uses fresh private randomness to draw $U'$ from $Q(\cdot \mid T)$. The draw uses $X$ only through the labels, so $U'$ and $X$ are conditionally independent given $(J,K)$. Since $P_T = P_V$, the resulting pair $(U', T)$ has the same law as $(U,V)$. Thus $U' \sim \mu_3$ and $\E\norm{U' - T}^2 = P_*$.


Define
\[
 \lambda_P:=\left(1-\sqrt{P/P_*}\right)_+,
 \qquad Y_P:=(1-\lambda_P)T+\lambda_P U'.
\]
The coupling $(U',Y_P)$ gives
\[
 W_2^2(\mu_3,P_{Y_P})
 \le\E\|U'-Y_P\|^2
 =(1-\lambda_P)^2P_*\le P.
\]
The last inequality is an equality when $P<P_*$ and follows from $\lambda_P=0$ when $P\ge P_*$. Thus the decoder meets the perception constraint. By the conditional independence, the conditional expectation of $(X- T)^\top(U' - T)$ given $(J,K)$ is 
\[
\E[X-T\mid J,K]^\top \E[U' - T \mid J,K]=0.
\]
Consequently,
\[
 \E\|X-Y_P\|^2
 =\E\|X-T\|^2+\lambda_P^2\E\|U'-T\|^2
 =\frac34+\left(\sqrt{P_*}-\sqrt P\right)_+^2.
\]
This proves the achievable bound~\eqref{eq:orthogonal-upper}. Lemma~\ref{lem:decoder-interpolation} shows that the displayed distortion is optimal among decoders for this fixed orthogonal representation.
\end{proof}
\FloatBarrier

%% file: appendices/spherical_analysis.tex
\section{Spherical Exponential Families and Conditional Means}
\label{app:spherical}

We prove Lemma~\ref{sph:conditional-mean}, which supplies both the bound and the attaining couplings used in the exact block-coding formula. The proof first relates the mean of an exponential tilt to its concentration parameter. It then identifies the least relative-entropy cost of a mean and proves that this cost is convex in the squared mean norm. This convexity permits averaging over arbitrary posterior laws; a uniform mixture of tilts attains the resulting conditional-mean bound.

Throughout this appendix, $n\ge2$, and $\mu_n$ is the uniform probability measure on $\bS^{n-1}\subset\R^n$. Mutual information and relative entropy are measured in nats.

\subsection{The Normalized Spherical Exponential Family}

For $u\in \bS^{n-1}$ and $\kappa\geq 0$, define the probability measure
\begin{equation}
 \frac{\dd\mu_{n,\kappa,u}}{\dd\mu_n}(x)
 =\frac{\exp(\kappa u^{\top}x)}{Z_n(\kappa)}.
 \label{sph:tilted-law}
\end{equation}
Rotational invariance of $\mu_n$ makes the normalizing constant
independent of $u$. Since $|x_1|\leq 1$, differentiation under the
integral is valid on every bounded interval of $\kappa$, obtaining
\begin{align}
 A_n(\kappa)
 &=\E_{\mu_{n,\kappa,e_1}}[X_1], \label{sph:tilted-mean}\\
 A_n'(\kappa)
 &=\operatorname{Var}_{\mu_{n,\kappa,e_1}}(X_1)>0.
 \label{sph:tilted-variance}
\end{align}
At $\kappa=0$, the law in~\eqref{sph:tilted-law} reduces to the
uniform law on the sphere. Under this law, $X_1$ and $-X_1$ have
the same distribution, so $A_n(0)=\E_{\mu_n}[X_1]=0$.
For every finite $\kappa$, the weight $e^{\kappa x_1}$ is strictly
positive on the entire sphere. The two hemispheres $\{x_1>0\}$ and
$\{x_1<0\}$ therefore both have positive probability under
$\mu_{n,\kappa,e_1}$. It follows that $X_1$ has positive variance,
and~\eqref{sph:tilted-variance} shows that $A_n$ is strictly increasing.
Since $X_1\le1$ everywhere and $X_1<0$ with positive probability,
its mean $A_n(\kappa)$ is strictly less than one.

To determine the range of $A_n$, fix $0<\varepsilon<1$ and
let $p_\varepsilon=\mu_n\{x:x_1\geq 1-\varepsilon/2\}>0$. Under the
tilted law in \eqref{sph:tilted-mean},
\begin{equation}
 \Pr\{X_1\leq 1-\varepsilon\}
 \leq
 \frac{e^{\kappa(1-\varepsilon)}}
 {p_\varepsilon e^{\kappa(1-\varepsilon/2)}}
 =p_\varepsilon^{-1}e^{-\kappa\varepsilon/2}.
 \label{sph:cap-concentration}
\end{equation}
Consequently,
\[
 0\leq 1-A_n(\kappa)
 \leq \varepsilon+
 2p_\varepsilon^{-1}e^{-\kappa\varepsilon/2}.
\]
Letting first $\kappa\to\infty$ and then $\varepsilon\downarrow 0$
proves $A_n(\kappa)\to1$. Thus $A_n$ is a continuous, strictly increasing
bijection from $[0,\infty)$ onto $[0,1)$.

The power series for $Z_n$ gives the Bessel formulas in Section~\ref{sec:asymptotic} and provides a direct proof of the convexity needed below. If $V\sim\mu_n$, its first
coordinate has density
\[
 \frac{\Gamma(n/2)}{\sqrt{\pi}\,\Gamma((n-1)/2)}
 (1-v^2)^{(n-3)/2},\qquad -1<v<1.
\]
The substitution $s=v^2$ and the beta integral yield
\[
 \E[V_1^{2j}]=\frac{(1/2)_j}{(n/2)_j},\qquad
 \E[V_1^{2j+1}]=0,
\]
where $(\beta)_0=1$ and
$(\beta)_j=\beta(\beta+1)\cdots(\beta+j-1)$ for $j\geq 1$.
Expanding the exponential and using
$(2j)!=4^j j!(1/2)_j$ therefore gives
\begin{equation}
 Z_n(\kappa)
 =\sum_{j=0}^{\infty}
 \frac{(\kappa^2/4)^j}{j!(n/2)_j}.
 \label{sph:partition-series}
\end{equation}
The series and all of its derivatives converge uniformly on compact
intervals, so the termwise differentiations below are justified.

To connect this series with \eqref{eq:bessel}, recall the defining
series, with $\alpha=n/2-1$,
\[
 I_\alpha(\kappa)
 =\sum_{j=0}^{\infty}
 \frac{(\kappa/2)^{2j+\alpha}}{j!\,\Gamma(j+\alpha+1)}.
\]
Multiplying by $\Gamma(n/2)(2/\kappa)^\alpha$ and using
$\Gamma(j+n/2)=\Gamma(n/2)(n/2)_j$ gives
\eqref{sph:partition-series} term by term.
The same series, after differentiation and reindexing, gives
\[
 \frac{\dd}{\dd\kappa}\bigl(\kappa^{-\alpha}I_\alpha(\kappa)\bigr)
 =\kappa^{-\alpha}I_{\alpha+1}(\kappa).
\]
Taking the logarithmic derivative of the formula for $Z_n$ proves
the ratio formula for $A_n$ in \eqref{eq:bessel}.

\subsection{Convexity in the Squared Mean Norm}

Define the extended-valued functions
\begin{equation}
 H_n(t)=\sup_{\kappa\geq 0}
 \{\kappa t-\ln Z_n(\kappa)\},\qquad
 G_n(z)=H_n(\sqrt z),\qquad 0\leq t,z\leq 1.
 \label{sph:mean-cost-definition}
\end{equation}
For a posterior law with mean $m$, we will bound its relative entropy with respect to $\mu_n$ from below by $H_n(\|m\|)=G_n(\|m\|^2)$. Convexity of $G_n$ will then let us average this inequality over the posteriors of $X$ given $V$, yielding a bound in terms of $\E\|\E[X\mid V]\|^2$.

\begin{lemma}[Convexity of the mean-cost function]
\label{sph:mean-cost-convexity}
The function $G_n$ is finite, continuous, and strictly increasing on
$[0,1)$, and is convex as an extended-valued function on $[0,1]$, with
$G_n(0)=0$ and $G_n(1)=+\infty$. For every $\kappa\geq 0$,
\begin{equation}
 H_n(A_n(\kappa))
 =\kappa A_n(\kappa)-\ln Z_n(\kappa).
 \label{sph:legendre-identity}
\end{equation}
For $\kappa>0$, the derivative at $z=A_n(\kappa)^2$ is
\begin{equation}
 G_n'(z)=\frac{\kappa}{2A_n(\kappa)},
 \qquad
 \lim_{z\downarrow 0}G_n'(z)=\frac n2.
 \label{sph:mean-cost-derivative}
\end{equation}
\end{lemma}

\begin{proof}
Let $k = A_n^{-1}$. For $0<t<1$, $k(t)$ is the
unique positive solution of $A_n(k(t))=t$.
For
$F_t(\kappa)=\kappa t-\ln Z_n(\kappa)$, we have
\[
 F_t'(\kappa)=t-A_n(\kappa),\qquad
 F_t''(\kappa)=-A_n'(\kappa)<0.
\]
Hence $F_t$ increases up to $k(t)$ and decreases thereafter, so its
supremum is attained uniquely at $k(t)$. In particular,
\begin{equation}
 H_n(t)=t k(t)-\ln Z_n(k(t)).
 \label{sph:optimizer-expression}
\end{equation}
Since $A_n'>0$, the inverse function theorem permits differentiation
of $k(t)$. Differentiating \eqref{sph:optimizer-expression} explicitly
yields
\begin{align}
 H_n'(t)
 &=k(t)+t k'(t)-A_n(k(t))k'(t)\notag\\
 &=k(t).
 \label{sph:envelope-calculation}
\end{align}
The cancellation follows from the maximizing equation
$A_n(k(t))=t$. Applying the ordinary chain rule to
$G_n(z)=H_n(\sqrt z)$ now yields
\[
 G_n'(z)=\frac{k(\sqrt z)}{2\sqrt z},\qquad 0<z<1.
\]
Setting $\sqrt z=A_n(\kappa)$ proves the first formula in
\eqref{sph:mean-cost-derivative} and also proves
\eqref{sph:legendre-identity} for $\kappa>0$.

Since $A_n$ is strictly increasing, convexity of $G_n$ follows if $\kappa/A_n(\kappa)$ is increasing. We prove the equivalent decrease of $A_n(\kappa)/\kappa$ by expressing this ratio as an expectation with respect to weights from the partition-function series. With
$\beta=n/2$ and $x=\kappa^2/4$, the normalizing sum for these weights is
\[
 S(x)=\sum_{j=0}^{\infty}\frac{x^j}{j!(\beta)_j}.
\]
Termwise differentiation and $(\beta)_{j+1}=(\beta)_j(\beta+j)$ give
\[
 S'(x)=\sum_{j=0}^{\infty}
 \frac{x^j}{j!(\beta)_j(\beta+j)}.
\]
As $Z_n(\kappa)=S(x)$, it follows that
\begin{equation}
 \frac{A_n(\kappa)}{\kappa}
 =\frac12\frac{S'(x)}{S(x)}
 =\frac12\E\left[\frac1{\beta+J}\right],
 \label{sph:ratio-as-expectation}
\end{equation}
where $J$ is an auxiliary nonnegative integer with probabilities
\[
 p_j(x)=\frac{x^j}{j!(\beta)_j S(x)},\qquad j\geq 0.
\]
For $x>0$, $J$ has finite moments of every order. The partition series and its derivatives converge uniformly on compact intervals, so we may differentiate the normalized weights to obtain
\[
 \frac{\dd p_j(x)}{\dd\ln x}
 = p_j(x) \left(j-\frac{x S'(x)}{S(x)}\right)=p_j(x)(j-\E[J]),
\]
where
\[
  \frac{x S'(x)}{S(x)} = \sum_{j=0}^\infty \frac{x^{j+1}}{j!(\beta)_{j+1} S(x)}
  = \sum_{j=1}^\infty \frac{jx^{j}}{j!(\beta)_{j} S(x)}=\E[J].
\]
Thus the derivative of \eqref{sph:ratio-as-expectation} with respect
to $\ln x$ equals
\begin{align}
 \frac{\dd}{\dd\ln x}\left(\frac{A_n(\kappa)}{\kappa}\right)
 &=\frac{\dd}{\dd\ln x}\left(\frac{1}{2}\sum_{j=0}^\infty \frac{p_j(x)}{\beta+j}\right)
 =\frac{1}{2}\sum_{j=0}^\infty \frac{p_j(x)(j- \E[J])}{\beta+j}\notag\\
 &=\frac12\operatorname{Cov}
 \left(J,\frac1{\beta+J}\right)\notag\\
 &=-\frac14\E\left[
 \frac{(J-J')^2}{(\beta+J)(\beta+J')}\right]<0,
 \label{sph:covariance-calculation}
\end{align}
where the last equality uses an independent copy $J'$ of $J$ and the identity $2\operatorname{Cov}(J,f(J))
=\E[(J-J')(f(J)-f(J'))]$ with $f(j)=1/(\beta+j)$. Since $p_0(x) p_1(x)>0$ for $x>0$, the event $J \neq J'$ has positive probability, giving the strict inequality.

Since $z=A_n(\kappa)^2$ increases strictly with $\kappa$, the
decrease of $A_n(\kappa)/\kappa$ implies that the positive derivative
$G_n'(z)=\kappa/(2A_n(\kappa))$ increases strictly with $z$.
Therefore $G_n$ is strictly increasing and strictly convex on
$(0,1)$.

We next check the endpoints. Jensen's inequality gives
$Z_n(\kappa)\geq e^{\kappa\E[V_1]}=1$, and hence $H_n(0)=0$.
Moreover, \eqref{sph:optimizer-expression} implies
$0\leq H_n(t)\leq t k(t)$. Since $k(t)\to 0$ as $t\downarrow 0$,
$H_n$, and therefore $G_n$, is continuous at zero. The series
\eqref{sph:partition-series} gives
\[
 Z_n(\kappa)=1+\frac{\kappa^2}{2n}+O(\kappa^4),\qquad
 A_n(\kappa)=\frac{\kappa}{n}+O(\kappa^3).
\]
This proves the derivative limit in
\eqref{sph:mean-cost-derivative}. Continuity at zero extends
convexity to $[0,1)$, and \eqref{sph:legendre-identity} also holds
at $\kappa=0$.

At the other endpoint, $\mu_n\{V_1=1\}=0$ because $n\ge2$. The integrand below is bounded by one and tends to zero almost surely, so dominated convergence gives
\[
 e^{-\kappa}Z_n(\kappa)
 =\E[e^{-\kappa(1-V_1)}]\longrightarrow 0.
\]
Consequently,
$\kappa-\ln Z_n(\kappa)\to +\infty$, so $H_n(1)=+\infty$.
For each fixed $\kappa$, the defining inequality
$H_n(t)\geq\kappa t-\ln Z_n(\kappa)$ then implies
$H_n(t)\to\infty$ as $t\uparrow 1$. The extension
$G_n(1)=+\infty$ is therefore lower semicontinuous and convex.
\end{proof}

To show that~\eqref{eq:rate-param} has a unique solution for
every finite rate, write the rate of the tilted law as a function of its concentration parameter
\[
 r_n(\kappa):=\kappa A_n(\kappa)-\ln Z_n(\kappa).
\]
Then
\[
 r_n(0)=0,\qquad
 r_n'(\kappa)=\kappa A_n'(\kappa)>0
 \quad(\kappa>0).
\]
Also, \eqref{sph:legendre-identity}, $A_n(\kappa)\to1$, and
$H_n(t)\to\infty$ show that $r_n(\kappa)\to\infty$.
Thus $r_n$ is a continuous, strictly increasing bijection of
$[0,\infty)$ onto itself, with inverse $\kappa_n$ as used in
\eqref{eq:rate-param}. The Legendre identity gives
\begin{equation}
 G_n\bigl(A_n(\kappa_n(r))^2\bigr)
 =H_n(A_n(\kappa_n(r)))=r.
 \label{sph:rate-entropy}
\end{equation}
Thus a rate budget $r$ corresponds to squared mean norm $A_n(\kappa_n(r))^2$ through the increasing function $G_n$. We now apply this scalar relation to posterior distributions and verify attainment with the required source marginal.

\subsection{Proof of Lemma~\ref{sph:conditional-mean}}

\begin{proof}
Consider any probability measure $\eta$ on $\bS^{n-1}$ with mean
$m=\int x\,\eta(\dd x)$. Suppose first that $\KL{\eta}{\mu_n}<\infty$. For any unit vector $u$ and finite $\kappa\ge0$, subtracting the log density in~\eqref{sph:tilted-law} gives
\begin{equation}
 \KL{\eta}{\mu_n}
 =\KL{\eta}{\mu_{n,\kappa, u}}+\kappa u^{\top}m-\ln Z_n(\kappa)  \ge \kappa u^{\top}m-\ln Z_n(\kappa) .
 \label{sph:entropy-tilt-bound}
\end{equation}
The inequality uses nonnegativity of $\KL{\eta}{\mu_{n,\kappa,u}}$; the density of the tilt is positive and bounded above and below for fixed $\kappa$. If $\KL{\eta}{\mu_n}=\infty$, the lower bound is automatic. If $m\ne0$, choose
$u=m/\|m\|$ and take the supremum over $\kappa$. If $m=0$, use
nonnegativity of relative entropy and $H_n(0)=0$. In both cases,
\begin{equation}
 \KL{\eta}{\mu_n}\geq H_n(\|m\|).
 \label{sph:entropy-mean-bound}
\end{equation}
This also covers $\|m\|=1$, since the supremum on the right is then
$+\infty$.

Apply \eqref{sph:entropy-mean-bound} to the regular conditional
distributions of $X$ given $V$. The identity between mutual
information and average posterior relative entropy, followed by
Jensen's inequality for the convex function in
Lemma~\ref{sph:mean-cost-convexity}, yields
\begin{align}
 I(X;V)
 &=\E\bigl[\KL{P_{X\mid V}}{\mu_n}\bigr]\notag\\
 &\geq\E\bigl[G_n(\|\E[X\mid V]\|^2)\bigr]\notag\\
 &\geq G_n\bigl(\E[\|\E[X\mid V]\|^2]\bigr).
 \label{sph:conditional-jensen}
\end{align}
Since $G_n(1)=+\infty$, finite mutual information in~\eqref{sph:conditional-jensen} implies $\E\|\E[X\mid V]\|^2<1$. By~\eqref{sph:rate-entropy} and strict monotonicity of $G_n$, the
assumption $I(X;V)\leq r$ gives
\[
 \E\|\E[X\mid V]\|^2\le A_n(\kappa_n(r))^2.
\]
Taking the supremum over the feasible representations in
\eqref{eq:mean-energy-definition} therefore gives
$a_n(r)\le A_n(\kappa_n(r))$.

For attainment, fix the concentration $\kappa=\kappa_n(r)$ and draw the direction $U\sim\mu_n$. Given $U=u$, draw $X$ from the tilt $\mu_{n,\kappa,u}$ in~\eqref{sph:tilted-law}. Averaging the density of this tilt over $u$ gives the density of $X$ with respect to $\mu_n$. For each $x\in\bS^{n-1}$, rotational invariance gives
\[
 \int_{\bS^{n-1}}
 \frac{e^{\kappa u^{\top}x}}{Z_n(\kappa)}\,\mu_n(\dd u)=1.
\]
Hence the marginal of $X$ is exactly $\mu_n$. 
Fix $u\in \bS^{n-1}$ and choose an orthogonal matrix $Q$ such that
$Qe_1=u$. The change of variables $x=Qz$ and the rotational
invariance of $\mu_n$ give
\begin{equation}\label{sph:rotated-mean}
\begin{aligned}
 \E[X\mid U=u]
 &=\frac{1}{Z_n(\kappa)}
   \int_{\bS^{n-1}}x e^{\kappa u^{\top}x}\,\mu_n(\dd x)\\
 &=Q\left[
   \frac{1}{Z_n(\kappa)}
   \int_{\bS^{n-1}}z e^{\kappa z_1}\,\mu_n(\dd z)
   \right]\\
 &=Q\bigl(A_n(\kappa)e_1\bigr)
 =A_n(\kappa)u.
\end{aligned}
\end{equation}

The first coordinate of the vector in brackets equals $A_n(\kappa)$
by~\eqref{sph:tilted-mean}. For each $j\ge2$, the $j$th coordinate
is zero, since the reflection $z_j\mapsto-z_j$ preserves both
$\mu_n$ and the weight $e^{\kappa z_1}$ while reversing the sign
of $z_j$.
Finally, direct integration of the log density yields
\[
 I(X;U)
 =\kappa\E[U^{\top}X]-\ln Z_n(\kappa)
 =\kappa A_n(\kappa)-\ln Z_n(\kappa)
 =r.
\]
By \eqref{sph:rotated-mean}, this feasible representation has conditional-mean energy
$A_n(\kappa_n(r))^2$, proving the reverse bound on $a_n(r)$ and
establishing~\eqref{eq:mean-param}. 
At $r = 0$, the tilt reduces to $\mu_n$ for every direction, so $X$ and $U$ are independent. Since $a_n = A_n \circ \kappa_n$, it is continuous and strictly increasing, with $a_n(0) = 0$ and $\lim\limits_{r\to \infty} a_n(r) =1$, as in the convention $a_n(\infty) = 1$.
\end{proof}

%% file: appendices/cap_achievability.tex
\section{Spherical-Cap Construction and Cap Asymptotics}\label{app:cap-achievability}


To prove Theorem \ref{prop:cap-achievability}, we estimate the
expected total variation distances between the random cap mixtures and $\mu_n$. We then correct the source law for each seed and
the reference law across all labels, keeping every message–seed label fixed. Interpolation with the corrected reference sample
gives a feasible decoder for each perception budget, and the two total variation bounds control its distortion uniformly over
those budgets. The final subsection establishes the cap asymptotics~\eqref{eq:cap-asymptotics-main} used in Theorem~\ref{thm:oneshot-uniform}.

Qu et al.~\cite[Appendix~C-A]{qu2025wasserstein} use Wasserstein-optimal couplings to correct a source mixture for each seed and a reference mixture over all message--seed labels. Here we use maximal couplings~\cite{thorisson2000coupling} of spherical-cap mixtures, so the total variation distance determines the probability of replacing a sample. The kernel acts on the sample coordinate and keeps the label fixed. This coordinatewise construction is related to the shadow coupling of Eckstein and Nutz~\cite[Definition~3.1 and Lemma~3.2]{eckstein2022stability}.

\subsection{Cap Mixtures and Exact Marginal Correction}

Let
\begin{equation}\label{cap:coordinate-density}
 f_n(z)=c_n(1-z^2)^{(n-3)/2},\qquad
 c_n=\frac{\Gamma(n/2)}{\sqrt\pi\,\Gamma((n-1)/2)},
 \qquad -1<z<1,
\end{equation}
be the density of the first coordinate under $\mu_n$. The definitions in~\eqref{eq:cap-parameters} give
\begin{equation}\label{cap:volume-and-mean}
 v_n(t)=\int_t^1 f_n(z)\,\dd z,\qquad
 m_n(t)=\frac{c_n(1-t^2)^{(n-1)/2}}{(n-1)v_n(t)}.
\end{equation}
The second identity follows by integrating $zf_n(z)$. As the conditional mean of the first coordinate on $[t,1]$, $m_n(t)$ lies in $[t,1)$ and is nondecreasing in $t$.

For each Borel set $B \subseteq \bS^{n-1}$, the cap kernel in~\eqref{eq:cap-kernel} gives
\begin{equation}\label{cap:kernel-sets}
 Q_{n,t}(B\mid u)
 =\Pr\{Z\in B\mid u^\top Z\ge t\}
 =\frac{\mu_n(B\cap\{x:u^\top x\ge t\})}{v_n(t)},
 \qquad Z\sim\mu_n.
\end{equation}
We use the convention $\|Q-\mu_n\|_{\mathrm{TV}}=\tfrac12\int|\dd Q/\dd\mu_n-1|\,\dd\mu_n$ for $Q\ll\mu_n$. For a fixed $x\in \bS^{n-1}$ and an independent direction $U\sim\mu_n$, the random density
\[
 L_t(x,U):=\frac{\mathbf1_{\{U^\top x\ge t\}}}{v_n(t)}
\]
has mean one and variance $v_n(t)^{-1}-1$. Therefore, for independent $U_1,\ldots,U_m\sim\mu_n$,
\begin{align}
 \E\left\|\frac1m\sum_{i=1}^mQ_{n,t}(\cdot\mid U_i)-\mu_n\right\|_{\mathrm{TV}}
 &=\frac12\int\E\left|\frac1m\sum_{i=1}^mL_t(x,U_i)-1\right|\,\mu_n(\dd x)\notag\\
 &\le\frac12\sqrt{\frac{v_n(t)^{-1}-1}{m}}.
 \label{cap:mixture-estimate}
\end{align}
The equality follows from Tonelli's theorem, and the inequality follows from Cauchy--Schwarz and independence.

We now correct a cap mixture to $\mu_n$ while keeping its label. The correction replaces a sample with probability equal to the total variation distance. If $q$ is the mixture density with respect to $\mu_n$, the common mass has density $\min\{1,q\}$, and the remaining mass needed to recover $\mu_n$ is
\[
 \eta=\|q\mu_n-\mu_n\|_{\mathrm{TV}}
      =\int(1-q)_+\,\dd\mu_n.
\]
If $\eta=0$, retain the sample. If $\eta>0$, define
\[
 a_q(x)=
 \begin{cases}
  \min\{1,q(x)^{-1}\},&q(x)>0,\\
  1,&q(x)=0,
 \end{cases}
 \qquad
 r_q(x)=\frac{(1-q(x))_+}{\eta}.
\]
Given $X_0\sim q\mu_n$, retain $X_0$ with probability $a_q(X_0)$; on replacement, draw a new point with density $r_q$ using fresh randomness. If $X_0$ carries a label, this kernel acts only on the sample and keeps the label unchanged. The replacement probability equals
\[
 \int q(1-a_q)\,\dd\mu_n
 =\int(q-1)_+\,\dd\mu_n=\eta.
\]
The corrected variable $X$ has density
\[
 qa_q+\eta r_q=\min\{q,1\}+(1-q)_+=1.
\]
Hence $X\sim\mu_n$ and $\Pr\{X\ne X_0\}\le\eta$. We will apply this correction separately within each seed for the source, and once across all labels for the reference vector.

\subsection{Construction of a Finite-Cardinality Code}

\begin{proof}[Proof of Theorem~\ref{prop:cap-achievability}]
Draw independent $U_{j,k}\sim\mu_n$, $1\le j\le M$, $1\le k\le N$. For each realization of these directions, form the two types of mixtures
\begin{equation}\label{cap:two-mixtures}
 Q_k=\frac1M\sum_{j=1}^M Q_{n,t_1}(\cdot\mid U_{j,k}),\qquad
 Q_{\mathrm{all}}=\frac1{MN}\sum_{j=1}^M\sum_{k=1}^NQ_{n,t_2}(\cdot\mid U_{j,k}),
\end{equation}
and define
\begin{equation}\label{cap:mixture-errors}
 \delta=\frac1N\sum_{k=1}^N\|Q_k-\mu_n\|_{\mathrm{TV}},\qquad
 \varepsilon=\|Q_{\mathrm{all}}-\mu_n\|_{\mathrm{TV}}.
 \end{equation}

Taking expectations over the random codebook and applying \eqref{cap:mixture-estimate} to the $M$-component mixtures $Q_k$ and the $MN$-component mixture $Q_{\mathrm{all}}$ yields
\begin{equation}\label{cap:expected-errors}
 \E\delta\le\frac12\sqrt{\frac{v_n(t_1)^{-1}-1}{M}},\qquad
 \E\varepsilon\le\frac12\sqrt{\frac{v_n(t_2)^{-1}-1}{MN}}.
\end{equation}

Fix a realization and denote its directions by $u_{j,k}$. We first specify a joint source--label law by sampling the label before the source. Once its source marginal is corrected, conditioning this law on $(X,K)$ will give an operational encoder for the prescribed source.

Sample $W=(J,K)$ uniformly from the $MN$ label pairs and then sample
$X_0\sim Q_{n,t_1}(\cdot\mid u_W)$.
Conditional on $K=k$, the message $J$ is uniform on $\{1,\ldots,M\}$,
so averaging the cap law of $X_0$ over $J$ gives the mixture $Q_k$
in~\eqref{cap:two-mixtures}. Applying the preceding correction to
$X_0$ within each seed group gives a sample $X$ with conditional law
$\mu_n$ while preserving the label $W=(J,K)$. Since the correction
replaces $X_0$ with probability $\|Q_k-\mu_n\|_{\mathrm{TV}}$ when
$K=k$, averaging over the uniform seed yields
\begin{equation}\label{cap:encoder-marginals}
 P_{X\mid K=k}=\mu_n,\qquad
 P_W(j,k)=\frac{1}{MN},\qquad
 \Pr\{X\ne X_0\}
 \le \frac{1}{N}\sum_{k=1}^N\|Q_k-\mu_n\|_{\mathrm{TV}}
 =\delta.
\end{equation}
Thus $K$ is uniform and independent of $X$. The conditional law $P_{J\mid X,K}$ induced by this construction is a stochastic encoder with $M$ possible messages. In operational order, the source is drawn from $\mu_n$, the terminals receive an independent uniform seed, and the encoder samples $J$ from this conditional law.

For the reference decoder, sample a uniform label $W$ and then
$X'_0\sim Q_{n,t_2}(\cdot\mid u_W)$.
Apply the marginal correction to the unconditional mixture $Q_{\mathrm{all}}$ over all labels, keeping each sampled $W$ fixed. The corrected sample $X'$ satisfies
\begin{equation}\label{cap:decoder-marginals}
 P_{X'}=\mu_n,\qquad
 P_W(j,k)=\frac1{MN},\qquad
 \Pr\{X'\ne X'_0\}\le\varepsilon.
\end{equation}
Since the two constructions give $W$ the same uniform law, we can sample their two pairs independently given $W$, obtaining
\begin{equation}\label{cap:joint-law}
 P_{W,X,X_0,X',X'_0}
 =P_W P_{X,X_0\mid W}P_{X',X'_0\mid W}.
\end{equation}
Regular conditional distributions exist because all spaces are standard Borel. This joint law preserves~\eqref{cap:encoder-marginals} and~\eqref{cap:decoder-marginals} and makes $X$ and $X'$ conditionally independent given $W$. Given the actual message and seed, the decoder can therefore sample $X'$ from $P_{X'\mid W}$ using private randomness.

With $T_0$ denoting the conditional mean of $X_0$ given $W$, the mean squared distances from $T_0$ to the reference samples before and after correction are $z_0$ and $w^2$, respectively, where
\begin{equation}\label{cap:cost-definitions}
 T_0=hu_W,\qquad
 z_0=1+h^2-2h\ell,\qquad
 w^2=\E\|X'-T_0\|^2.
\end{equation}
The uncorrected cap distributions satisfy
\[
 \E[X_0\mid W]=T_0,\qquad
 \E[X'_0\mid W]=\ell u_W,
\]
and hence
\[
 \E\|X_0-T_0\|^2=1-h^2,\qquad
 \E\|X'_0-T_0\|^2=z_0.
\]
Since both reference samples have unit norm and $\|T_0\|=h$, expanding their squared distances to $T_0$ bounds the effect of the reference correction by
\begin{equation}\label{cap:cost-perturbations}
|w^2-z_0|=2\big|\E[(X'-X'_0)^\top T_0]\big|
 \le2h\,\E\|X'-X'_0\|\le4h\varepsilon.
\end{equation}
For the source correction, compare the same output $Z$ with $X$ and $X_0$. If $\|Z\|\le1$ almost surely, then $\|X\|=\|X_0\|=1$ gives
\begin{equation}\label{cap:mean-perturbation}
 \big|\E\|X-Z\|^2-\E\|X_0-Z\|^2\big|
 =2\big|\E[(X-X_0)^\top Z]\big|\le2\E\|X-X_0\|\le4\delta.
\end{equation}
The final inequality in each estimate uses the fact that the two samples coincide off the replacement event and are at distance at most two on that event. To evaluate distortion before the source correction, take any bounded vector $Z$ that is a function of $(W,X')$. Under~\eqref{cap:joint-law}, $X_0$ and $Z$ are conditionally independent given $W$, so
\begin{align}
 \E[(X_0-T_0)^\top(Z-T_0)] & =\E\left[\E[X_0-T_0\mid W]^\top\E[Z-T_0\mid W]\right]\\
 & = 0.
 \label{cap:cross-term}
\end{align}

The reference law is now exact, so interpolation can enforce any perception budget. Since $\|X'\|=1$ and $h<1$, the reverse triangle inequality gives $w\ge1-h>0$. For $P\ge0$, choose
\begin{equation}\label{cap:interpolating-decoder}
 \alpha_P=\min\{\sqrt P/w,1\},\qquad
 Y_P=(1-\alpha_P)X'+\alpha_PT_0.
\end{equation}
This decoder satisfies $X-W-Y_P$. The coupling of $X'$ and $Y_P$ gives
\begin{equation}\label{cap:perception-feasibility}
 W_2^2(\mu_n,P_{Y_P})
 \le\E\|X'-Y_P\|^2=\alpha_P^2w^2\le P.
\end{equation}
In particular, $Y_0=X'$ has law $\mu_n$.

For $P\ge0$, set $F_P(q)=(\sqrt q-\sqrt P)_+^2$, $q\ge0$. This function is nondecreasing and $1$-Lipschitz. For $P>0$, its derivative equals zero for $q<P$ and $1-\sqrt{P/q}\in[0,1]$ for $q>P$, with matching derivatives at $q=P$; for $P=0$, $F_0(q)=q$.
The decoder output $Y_P$ is a function of $(W,X')$ and lies in the unit ball. Applying~\eqref{cap:cross-term} with $Z=Y_P$ removes the cross term in the squared distance from $X_0$, giving
\begin{equation}\label{cap:distortion-expansion}
 \E\|X_0-Y_P\|^2
 =1-h^2+(1-\alpha_P)^2w^2=1-h^2+F_P(w^2).
\end{equation}
To compare the distortion of $Y_P$ with $\Phi(h,\ell;P)$,
we first evaluate the effect of replacing the source sample $X_0$ by
$X$ while keeping the decoder output $Y_P$ fixed. Since $\|Y_P\|\le1$,
the source estimate~\eqref{cap:mean-perturbation} gives
\[
 \left|\E\|X-Y_P\|^2-\E\|X_0-Y_P\|^2\right|\le 4\delta.
\]

It remains to compare the distortion for $X_0$ with $\Phi(h,\ell;P)$.
By~\eqref{cap:distortion-expansion}, the former is
$1-h^2+F_P(w^2)$, while the latter is $1-h^2+F_P(z_0)$.
The common term $1-h^2$ cancels, so
\[
 \left|\E\|X_0-Y_P\|^2-\Phi(h,\ell;P)\right|
 =|F_P(w^2)-F_P(z_0)|
 \le |w^2-z_0|
 \le 4h\varepsilon,
\]
where the first inequality uses the $1$-Lipschitz property of $F_P$
and the second uses the reference estimate~\eqref{cap:cost-perturbations}.

The triangle inequality now gives
\begin{align*}
 \left|\E\|X-Y_P\|^2-\Phi(h,\ell;P)\right|
 &\le \left|\E\|X-Y_P\|^2-\E\|X_0-Y_P\|^2\right| \\
 &\quad +\left|\E\|X_0-Y_P\|^2-\Phi(h,\ell;P)\right| \\
 &\le 4\delta+4h\varepsilon.
\end{align*}
For the fixed codebook and corrected kernels, $h$, $\delta$, and
$\varepsilon$ are independent of the choice of $P$. Taking the
supremum over $P$ therefore yields
\begin{equation}\label{cap:uniform-code-error}
 \sup_{P\ge0}
 \left|\E\|X-Y_P\|^2-\Phi(h,\ell;P)\right|
 \le 4\delta+4h\varepsilon.
\end{equation}
By~\eqref{cap:expected-errors}, the mean of
$4\delta+4h\varepsilon$ over the random cap centers is at most
\[
 2\sqrt{\frac{v_n(t_1)^{-1}-1}{M}}
 +2h\sqrt{\frac{v_n(t_2)^{-1}-1}{MN}}.
\]
We may therefore fix a realization of the centers for which
$4\delta+4h\varepsilon$ is at most this bound.
For this choice of centers, \eqref{cap:uniform-code-error}
yields~\eqref{eq:cap-finite-bound} simultaneously for all $P\ge0$.
\end{proof}

\subsection{Cap Asymptotics}

We establish~\eqref{eq:cap-asymptotics-main} directly from~\eqref{cap:coordinate-density}. The normalizing integral of $(1-z^2)^{(n-3)/2}$ is at most $2$ for $n\ge3$. Restricting it to $|z|\le n^{-1/2}$ also bounds it below by a positive constant times $n^{-1/2}$. Consequently,
\[
 \frac12\le c_n\le C_0\sqrt n
\]
for a numerical constant $C_0$ and all sufficiently large $n$, so $\ln c_n=O(\ln n)$.

For fixed $0<t<1$ and $0<\eta<1-t$, the density factor is nonincreasing on $[t,1]$ when $n\ge3$, giving
\begin{equation}\label{cap:volume-exponent-bracket}
 c_n\eta\bigl(1-(t+\eta)^2\bigr)^{(n-3)/2}
 \le v_n(t)
 \le c_n(1-t)(1-t^2)^{(n-3)/2}.
\end{equation}
Taking logarithms, sending $n\to\infty$, and then sending $\eta\downarrow0$ proves
\begin{equation}\label{cap:volume-exponent}
 -\frac1n\ln v_n(t)\longrightarrow
 r(t):=-\frac12\ln (1-t^2).
\end{equation}
At $t=0$, the same limit follows from $v_n(0)=1/2$.
For fixed $0\le t<1$ and $0<\eta<1-t$, equation~\eqref{cap:volume-exponent} implies that $v_n(t+\eta)/v_n(t)$ tends to zero exponentially, since $r(t+\eta)>r(t)$. Splitting the integral for the conditional mean at $t +\eta$ obtains
\[
 0\le m_n(t)-t
 \le\eta+(1-t)\frac{v_n(t+\eta)}{v_n(t)}.
\]
For each fixed $0<\eta<1-t$, the ratio $v_n(t+\eta)/v_n(t)$ tends
to zero as $n\to\infty$, so the bound above gives
\[
 0\le \limsup_{n\to\infty}\bigl(m_n(t)-t\bigr)\le\eta.
\]
Since $\eta$ can be arbitrarily small and $m_n(t)\ge t$, it follows
that $m_n(t)\to t$, which together with~\eqref{cap:volume-exponent}
proves~\eqref{eq:cap-asymptotics-main}.
